\documentclass[pra,superscriptaddress,twocolumn, showpacs,nofootinbib,longbibliography,notitlepage]{revtex4-2}

\usepackage{etex}
\usepackage{physics}
\usepackage{amsmath,amssymb,amsthm,amstext,mathrsfs}
\usepackage[pdftex]{graphicx}
\usepackage{multirow}
\usepackage{enumitem}
\usepackage{times,txfonts}
\usepackage{braket}
\usepackage{color}
\usepackage{natbib}
\usepackage{comment}
\usepackage{amsmath,blkarray}
\usepackage{mathtools}
\usepackage{latexsym}
\usepackage{tabularx, booktabs}
\usepackage{graphics,epstopdf}
\usepackage{graphicx}
\usepackage{float}
\usepackage{graphicx}
\usepackage{amsfonts}
\usepackage{subcaption}
\usepackage{color,soul}
\usepackage[inkscapelatex=true]{svg}
\usepackage{hyperref}
\usepackage{tikz}
\hypersetup{
	colorlinks=true,
	linkcolor=red,
	filecolor=blue,      
	urlcolor=blue,
	citecolor=purple,
}

\newtheorem{cor}{Corollary}

\newtheorem{proposition}{Proposition}

\newtheorem{thm}{Theorem}
\newtheorem{Lemma}{Lemma}
\newtheorem{remark}{Remark}

\begin{document}

\title{Maximal Randomness and Perfect Key in the Minimal Bell Scenario: Primal and Dual Geometry}

\author{Ritesh K. Singh\textsuperscript{\#}}
\email{riteshcsm1@gmail.com}
\affiliation{Department of Physics, Indian Institute of Technology Hyderabad, Kandi, Sangareddy, Telangana 502285, India}
\affiliation{Centre for Quantum Science and Technology, 
International Institute of Information Technology Hyderabad,
Gachibowli, Hyderabad – 500032, Telangana, India}

\author{Souradeep Sasmal\textsuperscript{\#}}
\email{souradeep.007@gmail.com}
\affiliation{Institute of Fundamental and Frontier Sciences, University of Electronic Science and Technology of China, Chengdu 611731, China}
\affiliation{Key Laboratory of Quantum Physics and Photonic Quantum Information, Ministry of Education, University of Electronic Science and Technology of China, Chengdu 611731, China}

\author{A. K. Pan}
\email{akp@phy.iith.ac.in}
\affiliation{Department of Physics, Indian Institute of Technology Hyderabad, Kandi, Sangareddy, Telangana 502285, India}

%%%%%%%%%%%%%%%%%%%%%%%%%%%%%%%%%%%%%%%%%%%%%%%%%%%%%%%%%%%%%%%%%%%%%%%%%%%%%%%%%%%%%%%%%%%%%%%%%%%%%%%%%%%%%%%%%%%%%%%%%%%%%%%%%%%%%%%%%%%%%%%%%%%%%%%%%%%%%%%%%%%%%%%%%%%%%%%%%%%%%%%%%%%%%%%%%%%%%%%%%%%%%%%%%%%%%%%%%%%%%%%%%%%%%%%%%%%%%%%%%%%%%%%%%%%%%%%%%%%%%%%%%%%%%%%%%%%%%%%%%%%%%%%%%%%%%%%%%%%%%%%%%%%%%%%%%%%%%%%%%%%%%%%%%%%%%%%%%%%%%%%%%%%%%%%%%%%%%%%%%%%%%%%%%%%%%%%%%%%%%%%%%%%%%%%%%%%%%%%%%%%%%%%%%%%%%%%%%%%%%%%%%%%%%

\begin{abstract}
How does the geometry of any nosignalling correlations determine the ultimate limits of device-independent (DI) cryptographic tasks and the possibilities for their certification? We address this question by investigating the primal and dual geometries of correlations enabling maximal randomness, perfect secret-key generation, and their coexistence in the minimal Bell scenario. We fully characterise the nosignalling polytopes defined by the corresponding operational constraints and the associated families of nonlocal extremal quantum behaviours. Our results reveal that whilst maximal randomness is incompatible with the maximal nonlocality within a nosignalling theory, perfect-key generation remains compatible with it. Furthermore, we characterise the families of Bell functionals supporting all exposed quantum behaviours enabling maximal randomness and identify those with optimal robustness against white noise for witnessing nonlocality. In contrast, we establish that nonlocal extremal quantum behaviours enabling perfect-key generation admit no supporting Bell functional with a positive quantum-to-local separation, despite being self-testable from their full statistics. Our framework provides a systematic approach to identifying the most noise-robust maximally random quantum behaviours and their optimal certifying Bell functionals.
\end{abstract}

\maketitle

\begingroup
\renewcommand{\thefootnote}{\#}
\footnotetext{These authors contributed equally to this work.}
\endgroup

%%%%%%%%%%%%%%%%%%%%%%%%%%%%%%%%%%%%%%%%%%%%%%%%%%%%%%%%%%%%%%%%%%%%%%%%%%%%%%%%%%%%%%%%%%%%%%%%%%%%%%%%%%%%%%%%%%%%%%%%%%%%%%%%%%%%%%%%%%%%%%%%%%%%%%%%%%%%%%%%%%%%%%%%%%%%%%%%%%%%%%%%%%%%%%%%%%%%%%%%%%%%%%%%%%%%%%%%%%%%%%%%%%%%%%%%%%%%%%%%%%%%%%%%%%%%%%%%%%%%%%%%%%%%%%%%%%%%%%%%%%%%%%%%%%%%%%%%%%%%%%%

\section{Introduction}\label{sec:intro}

Bell nonlocality \cite{Brunner2014rev}, besides revealing a fundamental departure from classical notion of nature, constitutes an essential resource for DI quantum information processing. In particular, nonlocal correlations enable the certification of private randomness and the distribution of secret keys without requiring a detailed characterisation of the underlying quantum states and measurement devices \cite{Acin2007, Pironio2010, Masanes2011, Colbeck2012, Acin2016, Supic2020}. Although both tasks exploit the unpredictability of measurement outcomes to an adversary \cite{Renner2009, Liu2021}, they impose distinct operational constraints. Maximal global randomness requires uniformly distributed joint outcomes, which we henceforth refer to as \textit{MR constraint}. On the other hand, perfect secret-key generation requires perfectly correlated and individually uniform outcomes, which we refer to as the \textit{K constraint}. Understanding how the structure of physically admissible correlations determines the attainable limits of these tasks is therefore a fundamental problem in DI quantum information theory.

The relationship between Bell nonlocality and the operational requirements of these cryptographic tasks is, however, nontrivial. Whilst maximally nonlocal correlations in nosignalling (NS) theory cannot enable MR \cite{Popescu1994,Torre2015}, they can enable perfect secret-key generation. Within quantum theory, neither MR nor K constraints is compatible with the maximal violation of the Clauser-Horne-Shimony-Holt (CHSH) inequality \cite{CHSH1970}. Indeed, in the minimal (two parties, two measurement settings per party, and two outcomes per measurement) Bell scenario, MR can be certified with arbitrarily small CHSH violations \cite{Acin2012, Wooltorton2022}. Analogous results have subsequently been demonstrated for perfect secret-key generation \cite{Wooltorton2024}. 

These observations raise two complementary questions. First, what is the complete extremal structure of the correlation sets satisfying the MR, K and joint MR-K constraints within NS and quantum theories, and how do these constraints restrict the attainable Bell nonlocality? Secondly, which Bell functionals support the corresponding extremal quantum behaviours, and can these behaviours be uniquely certified through the maximal value of a single Bell functional? The geometrical characterisation of quantum correlators \cite{Le2023}, the analytical characterisation of extremal quantum behaviours \cite{Barizien2025}, and the dual-geometrical analysis of the Tsirelson behaviour \cite{Barizien2024} provide the mathematical foundations for addressing these questions.

In this work, we investigate the primal and dual geometries of correlations satisfying the MR, K and MR-K constraints in the minimal Bell scenario. By interpreting the corresponding operational constraints as affine constraints on the NS set, we fully characterise the extremal structures of the resulting polytopes and determine the maximum CHSH values compatible with each constraint. Our characterisation reveals that the geometry of the jointly constrained NS set depends on the choice of randomness- and key-generation settings, even when the amount of nonlocality, as quantified by the CHSH value, remains unchanged. Within quantum theory, we characterise all nonlocal extremal behaviours satisfying these requirements, obtaining two-parameter families for MR and K, and one-parameter family for MR-K constraints. In contrast to the NS case, quantum extremality necessitates the vanishing of all marginal expectations, independently of the choice of generation settings. These behaviours admit maximally entangled two-qubit realisations that can be self-tested from their full statistics \cite{Wang2016}. Our characterisation thus extends previous constructions of correlations enabling MR and K to a systematic description of their nonlocal extremal families.

We subsequently investigate the dual faces associated with these extremal quantum behaviours. For the exposed MR family, we analytically derive dual faces in the form of two-dimensional centrally symmetric polygons (zonogons), whose identification with the corresponding quantum dual faces is supported by extensive numerical sum-of-squares (SOS) certification \cite{Bamps2015}. By optimising the quantum-to-local bound ratio, we identify families of those Bell functionals providing optimal robustness against white noise for witnessing nonlocality, which include the previously considered marginal-free constructions \cite{Wooltorton2022,Wooltorton2024}. This characterisation provides a systematic framework for further optimisation of DI randomness certification under noise. In contrast, we analytically establish that all nonlocal extremal K and MR-K behaviours with a fixed key-generation setting share a common one-dimensional dual face, every member of which has identical optimal local and quantum bounds.

%%%%%%%%%%%%%%%%%%%%%%%%%%%%%%%%%%%%%%%%%%%%%%%%%%%%%%%%%%%%%%%%%%%%%%%%%%%%%%%%%%%%%%%%%%%%%%%%%%%%%%%%%%%%%%%%%%%%%%%%%%%%%%%%%%%%%%%%%%%%%%%%%%%%%%%%%%%%%%%%%%%%%%%%%%%%%%%%%%%%%%%%%%%%%%%

\section{Theoretical framework and operational constraints} \label{sec_tfocs}

\subsection{Bell scenario and correlation sets} 

We consider a minimal Bell scenario, wherein two spatially separated parties, Alice and Bob, perform binary measurements labelled by ($i,j\in\{1,2\}$), obtaining outcomes ($a,b\in\{0,1\}$), respectively. The resulting conditional probability distribution, $\vec P=\{p(a,b|i,j)\}_{a,b,i,j}$, is referred to as a \textit{behaviour}. Subject to normalisation and NS \cite{Masanes2006}, a behaviour is completely specified by the eight-dimensional correlation vector \cite{Brunner2014rev, Barizien2025}
\begin{equation} \label{genbehcor}
\mathbf C:=\qty(\langle A_1\rangle,\langle A_2\rangle,\langle B_1\rangle,\langle B_2\rangle,C_{11},C_{12},C_{21},C_{22}),
\end{equation}
with $p(a,b|i,j)=[1+(-1)^a\langle A_i\rangle+(-1)^b\langle B_j\rangle+(-1)^{a+b} C_{ij}]/4$. For behaviours with vanishing marginal expectations, we adopt the shorthand notation $\mathbf C=(C_{11},C_{12},C_{21},C_{22})$.

We denote the local, quantum and NS correlation sets by $\mathcal L$, $\mathcal Q$ and $\mathcal{NS}$, respectively, satisfying the strict inclusions $\mathcal{L} \subsetneq \mathcal{Q} \subsetneq \mathcal{NS}$ \cite{Brunner2014rev}.

In the minimal Bell scenario, $\mathcal{NS}$ is an eight-dimensional polytope comprising $24$ vertices: $16$ local deterministic (LD) and $8$ Popescu-Rohrlich (PR) nonlocal behaviours \cite{Popescu1994}. The former constitute the vertices of the local polytope, whereas the latter attain the algebraic maximum of a CHSH functional, up to appropriate relabellings \cite{Popescu1994, Brunner2014rev}.

The quantum set $\mathcal Q$ consists of behaviours admitting a realisation of the form
\begin{equation}
    p(a,b|i,j)=\Tr[\qty(A_{a|i}\otimes B_{b|j})\rho_{AB}], 
\end{equation}
where $\rho_{AB}\in \mathscr{L}(\mathcal{H}_A \otimes \mathcal{H}_B)$ is a bipartite quantum state and $\{A_{a|i}\}$, $\{B_{b|j}\}$ are the respective local POVMs. Unlike $\mathcal L$ and $\mathcal{NS}$, the quantum set is not a polytope.

%%%%%%%%%%%%%%%%%%%%%%%%%%%%%%%%%%%%%%%%%%%%%%%%%%%%%%%%%%%%%%%%%%%%%%%%%%%%%%%%%%%%%%%%%%%%%%%%%%%%%%%%%%%%%%%%%%%%%%%%%%%%%%%%%%%%%%%%%%%%%%%%%%%%%%%%%%%%%%%%%%%%%%%%%

\subsection{Operational constraints}

\paragraph*{MR constraint:} In a DI framework, randomness is quantified relative to an adversary, Eve, who may possess side information correlated with the measurement devices. For a given behaviour $\vec P$, the amount of global randomness certified from the outcome pair $(a,b)$ associated with inputs $(i,j)$ is quantified by the conditional min-entropy \cite{Pironio2010, Colbeck2012}
\begin{equation}
    H_{\rm min}(A,B|E,i,j)=-\log_2 p_{\rm g}(AB|E,i,j),
\end{equation}
where $p_{\rm g}(AB|E,i,j)$ denotes Eve's optimal guessing probability, obtained by optimising over all admissible extensions of the observed behaviour and guessing strategies compatible with the underlying physical theory.

If the observed behaviour is extremal in the underlying correlation set, every conditional behaviour in an admissible decomposition induced by Eve coincides with the observed behaviour. Consequently, Eve cannot gain any predictive advantage from her side information, yielding
\begin{equation}
  p_{\rm g}(AB|E,i,j)=\max_{a,b} p(a,b|i,j) 
\end{equation}
For the nonlocal extremal quantum behaviours considered in this work, the underlying state and measurements can additionally be certified through self-testing \cite{Coladangelo2017, Supic2020}.

A measurement pair certifies two bits of global randomness when $ p_{\rm g}(AB|E,i,j)= 1/4$. A necessary operational condition is that the joint outcome distribution is uniform. Fixing $(i,j)=(1,1)$ as the randomness-generation setting, the MR constraint is expressed as 
\begin{equation}\label{mrconst_cor}
   p(a,b|i,j) = 1/4 \ \forall a,b, \implies \expval{A_{1}}=\expval{B_{1}}=C_{11}=0.
\end{equation}

\paragraph*{K constraint:} We consider $(i,j)=(1,2)$ as the key-generation setting. Under one-way reconciliation from Alice to Bob, the asymptotic Devetak-Winter rate is given by \cite{Devetak2005}
\begin{equation}\label{dwkrdef}
K_{\rightarrow}=H(A_1|E)-H(A_1|B_2),
\end{equation}
The maximum rate of one secret bit per key-generation round is attained when Alice's outcome is uniformly distributed, perfectly correlated with Bob's outcome and independent of Eve's side information. The corresponding K constraint is
\begin{equation}\label{perfectkeycorr}
p(a,b|1,2)=\frac12\delta_{a,b}, \quad \expval{A_1}=\expval{B_2}=0, \quad C_{12}=1.
\end{equation}

The MR and K constraints specify properties of the observed statistics and do not, by themselves, guarantee DI certified randomness or secrecy against an adversary. However, for behaviours that are extremal in the underlying correlation set, independence from Eve follows from extremality. In the present work, this independence will be established through the extremality and self-testing properties of the quantum behaviours under consideration.

\paragraph*{Constrained correlation sets:} For a correlation set $\mathcal C\in \{\mathcal{NS},\mathcal Q\}$, we define the subsets satisfying the MR and K constraints as
\begin{eqnarray}\label{conscorset}
    \mathcal{MR-C}&:=&\qty{\vec{P} \in \mathcal{C} : \expval{A_{1}}=\expval{B_{1}}=C_{11}=0}; \label{def_mrns} \\
    \mathcal{K-C}&:=&\qty{\vec{P} \in \mathcal{C} : \expval{A_{1}}=\expval{B_{2}}=0, C_{12}=1}; \ \ \ \label{def_kns}
\end{eqnarray}
Their intersection comprises behaviours satisfying joint constraints of MR and K
\begin{equation}\label{def_mrkns}
    \mathcal{MR-K-C}:= \mathcal{MR-C} \cap \mathcal{K-C}
\end{equation}
To distinguish extremality within a constrained correlation set from extremality in the underlying correlation set, we define 
\begin{equation}\label{extsetdef}
\mathcal E_{\xi}^{\mathcal C}:=\operatorname{Ext}(\mathcal C) \cap(\xi-\mathcal C),
\end{equation}
where $\operatorname{Ext}(\mathcal C)$ denotes the set of extremal points of $\mathcal C$, and $\xi\in\{\rm{MR},\rm K,\rm{MR-K}\}$. Thus, $\mathcal E_{\xi}^{\mathcal C}$ comprises extremal behaviours that are extremal in the underlying correlation set and satisfy three distinct operational constraints.

%%%%%%%%%%%%%%%%%%%%%%%%%%%%%%%%%%%%%%%%%%%%%%%%%%%%%%%%%%%%%%%%%%%%%%%%%%%%%%%%%%%%%%%%%%%%%%%%%%%%%%%%%%%%%%%%%%%%%%%%%%%%%%%%%%%%%%%%%%%%%%%%%%%%%%%%%%%%%%%%%%%%%%%%%

\subsection{Bell functionals and dual geometry}

A Bell functional in the minimal Bell scenario is specified by eight real coefficients $\vec{\mathcal S}=(s_1,\ldots,s_8)$. The Bell value associated with a behaviour $\vec P$ is $\vec{\mathcal S}\cdot\vec P$, and its optimal bound over a correlation set $\mathcal C$ is defined as
\begin{equation}\label{bellfuncdef}
    \beta_{\mathcal{C}}^{\rm opt}(\vec{\mathcal{S}}):= \max_{\vec{P} \in \mathcal{C}}  \vec{\mathcal{S}} \cdot \vec{P}.
\end{equation}
A Bell inequality corresponds to the constraint
\begin{equation}\label{bellinq}
\vec{\mathcal S}\cdot\vec P\leq \beta_{\mathcal L}^{\mathrm{opt}}(\vec{\mathcal S})
\end{equation}
satisfied by all local behaviours. Following Ref. \cite{Barizien2024}, the dual of $\mathcal{Q}$ is defined as
\begin{equation}\label{dualq}
\mathcal Q^* :=\qty{\vec{\mathcal S}: \vec{\mathcal S}\cdot\vec P\leq1 \ \forall\vec P\in\mathcal Q}.
\end{equation}
For a fixed extremal quantum behaviour $\vec P^\star$, the associated dual face is
\begin{equation}\label{dualfacedef}
    \mathcal{D}(\vec P^\star):=\qty{\vec{\mathcal S} \in \mathcal Q^*:\vec{\mathcal S}\cdot \vec{P}^{\star}=1}.
\end{equation}
Thus, $\mathcal D(\vec P^\star)$ comprises all supporting Bell functionals whose optimal quantum bound, normalised to \textit{unity}, is attained by the target behaviour $\vec P^\star$. Equivalently, it is a normalised section of the normal cone of $\mathcal Q$ at $\vec P^\star$.

\begin{figure}
    \centering
    \includegraphics[width=\linewidth]{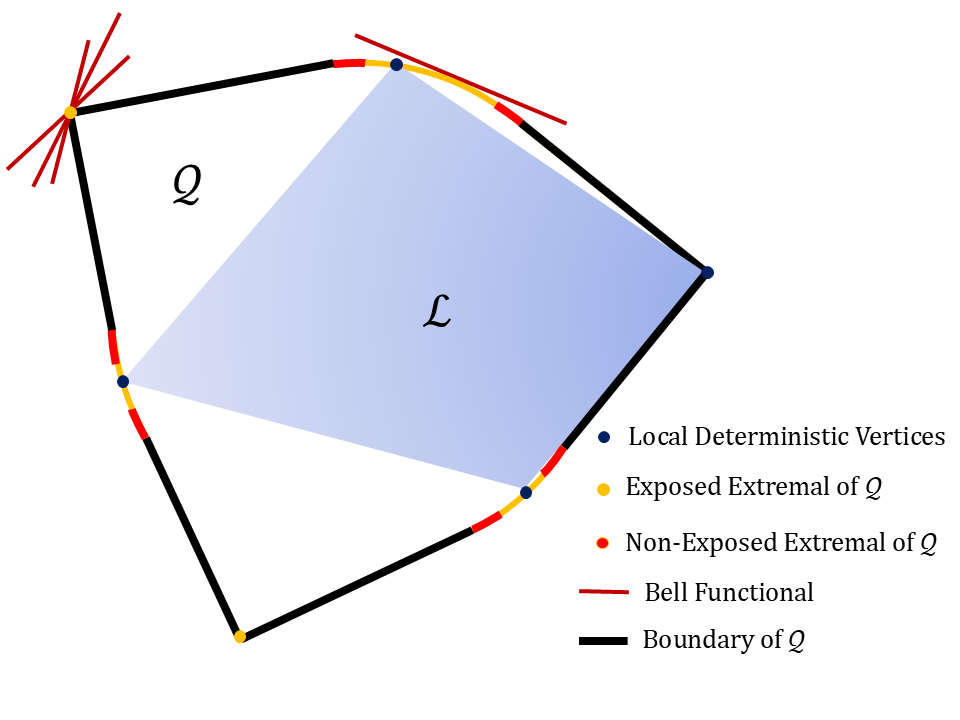}
    \caption{Schematic representation of the quantum correlation set $\mathcal{Q}$, containing the LD set of correlation set $\mathcal{L}$. Each nonlocal exposed behaviour of $\mathcal{Q}$ uniquely maximises at least one Bell functional whose local bound is strictly smaller than its quantum bound. Non-exposed extremal behaviours, although extremal in $\mathcal{Q}$, do not uniquely maximise any Bell functional. The vertices of $\mathcal{L}$ are also exposed extremal points of $\mathcal{Q}$.}
    \label{fig:Q_set}
\end{figure}

The distinction between exposed and non-exposed extremal behaviours has a direct interpretation in this dual picture. A behaviour $\vec P^\star$ is exposed if there exists a supporting Bell functional satisfying
\begin{equation}
    \arg \max_{\vec P \in \mathcal{Q}} \vec{\mathcal{S}} \cdot \vec P = \qty{\vec{P}^\star}.
\end{equation}
In contrast, if $\vec{P}^\star$ is non-exposed, then no element of its dual face has $\vec{P}^\star$ as its unique quantum maximiser, i.e.
\begin{equation}
\arg \max_{\vec{P} \in \mathcal{C}} \vec{\mathcal S}\cdot \vec{P}  \supsetneq \qty{\vec{P}^\star},  \ \forall \vec{\mathcal S} \in \mathcal{D}(\vec{P}^\star).
\end{equation}
Exposedness therefore determines whether a single maximal Bell value suffices to identify the target behaviour (see Fig.~\ref{fig:Q_set}).

In the following, we first characterise the extremal structures of the constrained NS polytopes, $\operatorname{Ext}(\xi-\mathcal{NS})$, and the corresponding families of constrained extremal quantum behaviours, $\mathcal E_{\xi}^{\mathcal Q}$. We subsequently investigate the dual faces associated with the latter, establishing their certification properties and identifying optimal Bell functionals with respect to quantum-to-local separation.

%%%%%%%%%%%%%%%%%%%%%%%%%%%%%%%%%%%%%%%%%%%%%%%%%%%%%%%%%%%%%%%%%%%%%%%%%%%%%%%%%%%%%%%%%%%%%%%%%%%%%%%%%%%%%%%%%%%%%%%%%%%%%%%%%%%%%%%%%%%%%%%%%%%%%%%%%%%%%%%%%%%%%%%%%%%%%%%%%%%%%%%%%%%%%%%%%%%%%%%%%%%%%%%%%%%%%%%%%%%%%%%%%%%%%%%%%%%%%%%%%%%%%%%%%%%

\section{Geometry of constrained NS correlations} \label{sec_gcnsc}

Within NS theory, maximal Bell nonlocality does not corresponds to MR, as exemplified by the PR behaviours, which attain the algebraic CHSH bound of $4$ but generate only $1$ bit of global randomness. This observation motivates the converse question: how much nonlocality is compatible with the MR requirement? Furthermore, does imposing K constraint, either independently or in conjunction with MR, lead to similar restriction on amount of nonlocality, as quantified by CHSH values? 

To address these questions, we investigate the geometrical structure of the NS correlation set subject to the operational constraints MR and K introduced in Sec.~\ref{sec_tfocs}. Since, these constraints are linear, their intersection with the NS polytope yields lower-dimensional polytopes whose vertices completely determine the corresponding constrained correlation sets. We consider the CHSH functional \cite{CHSH1970} 
\begin{equation}
    \mathcal{I}:=C_{11}+C_{12}+C_{21}-C_{22},
\end{equation}
and its equivalent forms under input and outcome relabelling.
\begin{thm}\label{thm_NS_Ext}
The constrained correlation sets $\mathcal{MR}-\mathcal{NS}$, $\mathcal K-\mathcal{NS}$ are affinely isomorphic five-dimensional polytopes, each comprising 20 vertices. In contrast, $\mathcal{MR}-\mathcal K-\mathcal{NS}$ forms a three-dimensional square-bipyramid with six vertices when the MR and K constraints share a common local measurement setting, and a two-dimensional square with four vertices otherwise. The maximum attainable CHSH values are
\begin{equation}
    \mathcal I_{\mathrm{MR-NS}}^{\max}=3,\quad \mathcal I_{\mathrm{K-NS}}^{\max}=4,\quad \mathcal I_{\mathrm{MR-K-NS}}^{\max}=3.
\end{equation}
\end{thm}
\emph{Proof sketch.} The complete analytical characterisation of the constrained polytopes, including their dimensions, vertex enumerations and locality classifications, is provided in Appendix~\ref{ap_nsmrkpol}. 

For any behaviour satisfying the MR constraint, we have $C_{11}=0$ (cf. Eq.~\ref{mrconst_cor}). Since the remaining correlators have absolute values not exceeding unity, $\mathcal I\leq 3$. This bound is saturated by the behaviour $\vec P^\star$ with vanishing marginals and correlators $(C_{11},C_{12},C_{21},C_{22})=(0,1,1,-1)$, which belongs to both $\mathcal{MR}-\mathcal{NS}$ and $\mathcal{MR}-\mathcal K-\mathcal{NS}$ with a shared measurement setting. The same bound is attained for the disjoint configuration, as shown in Appendix~\ref{ap_nsmrkpol}. In contrast, the K constraint alone admits PR behaviours and, hence, allows the algebraic CHSH value of $4$. $\square$

A qualitative distinction arises between the two configurations of the simultaneous MR and K constraints. When the randomness- and key-generation settings share a local measurement, one marginal expectation value ($\langle A_2 \rangle$) remains unconstrained by the operational requirements, whereas for disjoint settings, all four marginal expectation values ($\langle A_i \rangle=\langle B_j \rangle=0$) necessarily vanish. In the latter case, all four vertices of the resulting polytope are supraquantum, although the polytope itself contains local behaviours. Thus, despite yielding identical maximal CHSH values, the two configurations exhibit qualitatively distinct extremal structures.

The extremal structures of the constrained NS polytopes are summarised in Table~\ref{tab_nsrs}. Notably, despite their affine isomorphism, the MR-NS and K-NS polytopes exhibit distinct nonlocality properties, arising from their respective embeddings within the full correlation space relative to the local polytope.

%\begin{widetext}
%\begin{center}
\begin{table*}[!t]
\centering
\renewcommand{\arraystretch}{1.7}  
\setlength{\tabcolsep}{10pt}      
\begin{tabular}{ |c|c|c|c|c|c|c| } 
	\hline
	\multirow{2}{*}{\textbf{Set}} & \multirow{2}{*}{\textbf{MR setting}} & \multirow{2}{*}{\textbf{Key setting}} & \multirow{2}{*}{\textbf{Polytope Dimension}} & \multicolumn{2}{c|}{\textbf{Vertices}} & \multirow{2}{*}{\textbf{CHSH value}} \\
	\cline{5-6}
	& & & & \textbf{Nonlocal} & \textbf{Local} & \\
	\hline\hline
	$\mathcal{NS}$ & $\cdots$ & $\cdots$ & $8$ & $8$ & $16$ & $4$ \\ \hline
	$\mathcal{MR-NS}$ & $(1,1)$ & $\cdots$ & $5$ &$8$& $12$& $3$ \\ \hline
	$\mathcal{K-NS}$ & $\cdots$ & $(1,2)$ & $5$ & $4$ & $16$ & $4$ \\ \hline
	$\mathcal{MR-K-NS}$ & $(1,1)$ & $(1,2)$ & $3$ & $4$ & $2$ & $3$ \\ \hline
	$\mathcal{MR-K-NS}$ & $(1,1)$ & $(2,2)$ & $2$ & $4$ & $0$ & $3$ \\ \hline
\end{tabular}
\caption{Extremal structures and CHSH bounds of the constrained NS polytopes.}
\label{tab_nsrs}
\end{table*}
%\end{center}
%\end{widetext}

Our complete characterisation of the MR-NS polytope also provides an explicit geometrical perspective on the theory dependence of DI randomness certification. In particular, the behaviour $\vec P^\star_{MR-NS}$ uniquely maximises the CHSH functional over the supraquantum convex set $\mathcal{S^*}:=\operatorname{conv}(\mathcal Q\cup{\vec P^\star})$, thereby enabling the certification of $2$ bits of global randomness at a CHSH value of $3$ against an adversary whose conditional behaviours are restricted to $\mathcal{S^*}$.

Our characterisation further extends this investigation to perfect-key generation and its coexistence with MR. Whilst the K constraint alone admits maximally nonlocal NS behaviours, the extremality of $\vec P^\star \in \mathcal S^\star$ demonstrates that both cryptographic capabilities can coexist within a supraquantum correlation.

%%%%%%%%%%%%%%%%%%%%%%%%%%%%%%%%%%%%%%%%%%%%%%%%%%%%%%%%%%%%%%%%%%%%%%%%%%%%%%%%%%%%%%%%%%%%%%%%%%%%%%%%%%%%%%%%%%%%%%%%%%%%%%%%%%%%%%%%%%%%%%%%%%%%%%%%%%%%%%%%%%%%%%%%%%%%%%%%%%%%%%%%%%%%%%%%%%%%%%%%%%%%%%%%%%%%%%%%%%%%%%%%%%%%%%%%%%%%%%%%%%%%%%%%%%%%%%%%%%%%%%%%%%%%%%%%%%%%%%%%%%%%%%%%%%%%%%%%%%%%%%%

\section{Geometry and realisations of quantum correlations for MR and perfect key} \label{sec_grqcmrpk}

Within quantum theory, the behaviour attaining Tsirelson's bound of $2\sqrt{2}$ certifies approximately $1.23$ bits of global randomness \cite{Pironio2010}. This naturally raises question of which extremal quantum behaviours are compatible with the MR requirement. Unlike the NS set, whose constrained geometry can be completely described by a finite set of vertices, $\mathcal{Q}$ admits continuously parametrised families of extremal behaviours, making their complete recategorisation a non-trivial geometric problem. Similar questions arise for the K requirement and its coexistence with MR. Such a characterisation would, in particular, enable us to systematically determine their maximum attainable CHSH values under the respective operational constraints.

To address these questions, we employ the necessary and sufficient conditions for quantum extremality in the minimal Bell scenario \cite{Barizien2025}. We subsequently identify the underlying quantum realisations of the characterised extremal families and establish their self-testability from the observed statistics.

\subsection{Characterisation of extremal quantum behaviours}

A behaviour is extremal in $\mathcal Q$ if and only if there exists a sign configuration $\eta_{ij}\in\{-1,1\}$, with $\prod_{i,j}\eta_{ij}=-1$, such that \cite{Barizien2025} for all $i,j\in\{1,2\}$
\begin{equation}\label{bextrel}
\sum_{i,j}\eta_{ij}\sin^{-1}\qty(\Tilde{C}_{ij}^{s_i}) = \pi \ \ \forall s_i \in \{\pm1\},
\end{equation}
where the modified correlators are
\begin{equation}\label{modcordef}
    \Tilde{C}_{ij}^{s_i} = \expval{\Tilde{A}_i^{s_i}B_j} = \frac{C_{ij}+s_i \expval{B_j}}{1+s_i\expval{A_i}} \ \ \forall s_i \in \{\pm 1\}. 
\end{equation}

\begin{thm} \label{thm_extmrk}
Every behaviour belonging to $\mathcal E_{\mathrm{MR}}^{\mathcal Q}$ or $\mathcal E_{\mathrm K}^{\mathcal Q}$ (cf. Eq.~\ref{extsetdef}) has vanishing marginal expectations. The corresponding extremal families are completely characterised by the joint correlators $\mathbf C=(C_{11},C_{12},C_{21},C_{22})$ as follows.
\paragraph*{(i) MR family:} The behaviours belonging to $\mathcal E_{\mathrm{MR}}^{\mathcal Q}$ are parametrised by
    \begin{equation} \label{mrkallparammr}
\mathbf C=\qty(0,x,y,-x\sqrt{1-y^2}-y\sqrt{1-x^2}),
\end{equation}
where $x,y\in[0,1]$ and $x^2+y^2\geq1$, excluding the three local points $(1,0)$, $(0,1)$ and $(1,1)$. The maximum CHSH value is $\mathcal I_{\mathrm{MR-Q}}^{\max}=3\sqrt3/2$.

\paragraph*{(ii) K family:} The behaviours belonging to $\mathcal E_{\mathrm{K}}^{\mathcal Q}$ are parametrised by
    \begin{equation} \label{mrkallparamk}
\mathbf C= \qty(x,1,y,xy-\sqrt{(1-x^2)(1-y^2)}),
\end{equation}
where $x,y\in(-1,1)$ and $x+y>0$. The maximum CHSH value is $\mathcal I_{\mathrm{K-Q}}^{\max}=5/2$.

\paragraph*{(iii) MR-K family:} The behaviours belonging to $\mathcal E_{\mathrm{MR-K}}^{\mathcal Q}$ are parametrised by
\begin{equation} \label{mrkallparammrk}
\begin{aligned}
\mathcal E_{\mathrm{MR-K}}^{\mathcal Q}: & \quad \mathbf C= \qty(0,1,y,-\sqrt{1-y^2}),\\ 
\mathcal E_{\mathrm{MR-K}}^{\mathcal Q}(2,2): & \quad \mathbf C= \qty(0,y,\sqrt{1-y^2},1).
\end{aligned}
\end{equation}
where $y\in(0,1)$ for both families. Here, $\mathcal E_{\mathrm{MR-K}}^{\mathcal Q}(2,2)$ corresponds to imposing the K constraint on $(2,2)$ instead of $(1,2)$. The maximum CHSH value for both configurations is $\mathcal I_{\mathrm{MR-K-Q}}^{\max}=1+\sqrt{2}$.
\end{thm}

\emph{Proof sketch.} We first establish that, for any nonlocal extremal quantum behaviour, the vanishing of both marginal expectations associated with a measurement pair necessarily implies the vanishing of all marginal expectations. This follows from Eq.~\eqref{bextrel} by exploiting the independence of the sign parameters and the injectivity of the arcsine function. Since both MR and K satisfy this premise, the modified correlators coincide with the ordinary correlators $\tilde C_{ij}^{s}=C_{ij}$, and the extremality criterion reduces to the saturation of a Tsirelson-Landau-Masanes arcsine relation \cite{Cirelson1980,masanes2003,Nuszkiewicz2023}.

Solving the resulting relations under the respective operational constraints and subject to nonlocality yields the extremal families in Eqs.~(\ref{mrkallparammr}-\ref{mrkallparammrk}). Maximising the CHSH functional over the corresponding parameter domains establishes the stated bounds. The complete proof, including the necessity and sufficiency of the obtained characterisations, is provided in Appendix~\ref{ap_MR-Q-Ext}. $\square$

%\begin{widetext}
%\begin{center}
\begin{table*}[!t]
\centering
\renewcommand{\arraystretch}{1.8}  % Increases vertical gap/height inside cells
\setlength{\tabcolsep}{14pt}       % Increases horizontal gap/width between columns
\begin{tabular}{ |c|c|c|c|c| } 
	\hline
\textbf{Extremal family} & \textbf{MR setting} & \textbf{K setting} & \textbf{Free parameters}   & \textbf{Maximum CHSH} \\
\hline\hline
Nonlocal $\operatorname{Ext}(\mathcal Q)$& $\cdots$ & $\cdots$ & $5$ \cite{Masanes2005}  & $2\sqrt{2}\approx 2.828$ \\ \hline
$\mathcal E_{\mathrm{MR}}^{\mathcal Q}$ & $(1,1)$ & $\cdots$ & $2$  & $3\sqrt{3}/2\approx 2.598$ \\ \hline
$\mathcal E_{\mathrm K}^{\mathcal Q}$ & $\cdots$ & $(1,2)$ & $2$ & $5/2 = 2.500$ \\ \hline
$\mathcal E_{\mathrm{MR-K}}^{\mathcal Q}$ & $(1,1)$ & $(1,2)$ & $1$  & $1+\sqrt{2} \approx 2.414$ \\ \hline
$\mathcal E_{\mathrm{MR-K}}^{\mathcal Q}(2,2)$ & $(1,1)$ & $(2,2)$ & $1$ & $1+\sqrt{2}$ \\ \hline
	\end{tabular}
    \caption{Extremal quantum families and their maximum CHSH values.}
\label{tab_extqchsh}
\end{table*}
%\end{center}
%\end{widetext}

In contrast to the NS case, the structural distinction between the two configurations of the simultaneous MR and K constraints disappears at the level of parameter counting for nonlocal extremal quantum behaviours. Although imposing MR on $(1,1)$ and K on $(1,2)$ leaves $\langle A_2 \rangle$ unconstrained, quantum extremality necessitates $\langle A_2 \rangle=0$. Consequently, both the shared and disjoint configurations yield one-parameter families with equivalent parameter-space geometries and identical maximal CHSH values.

\begin{figure*}[t]
    \centering
    \begin{subfigure}{0.48\textwidth}
        \centering
        \includegraphics[width=\linewidth]{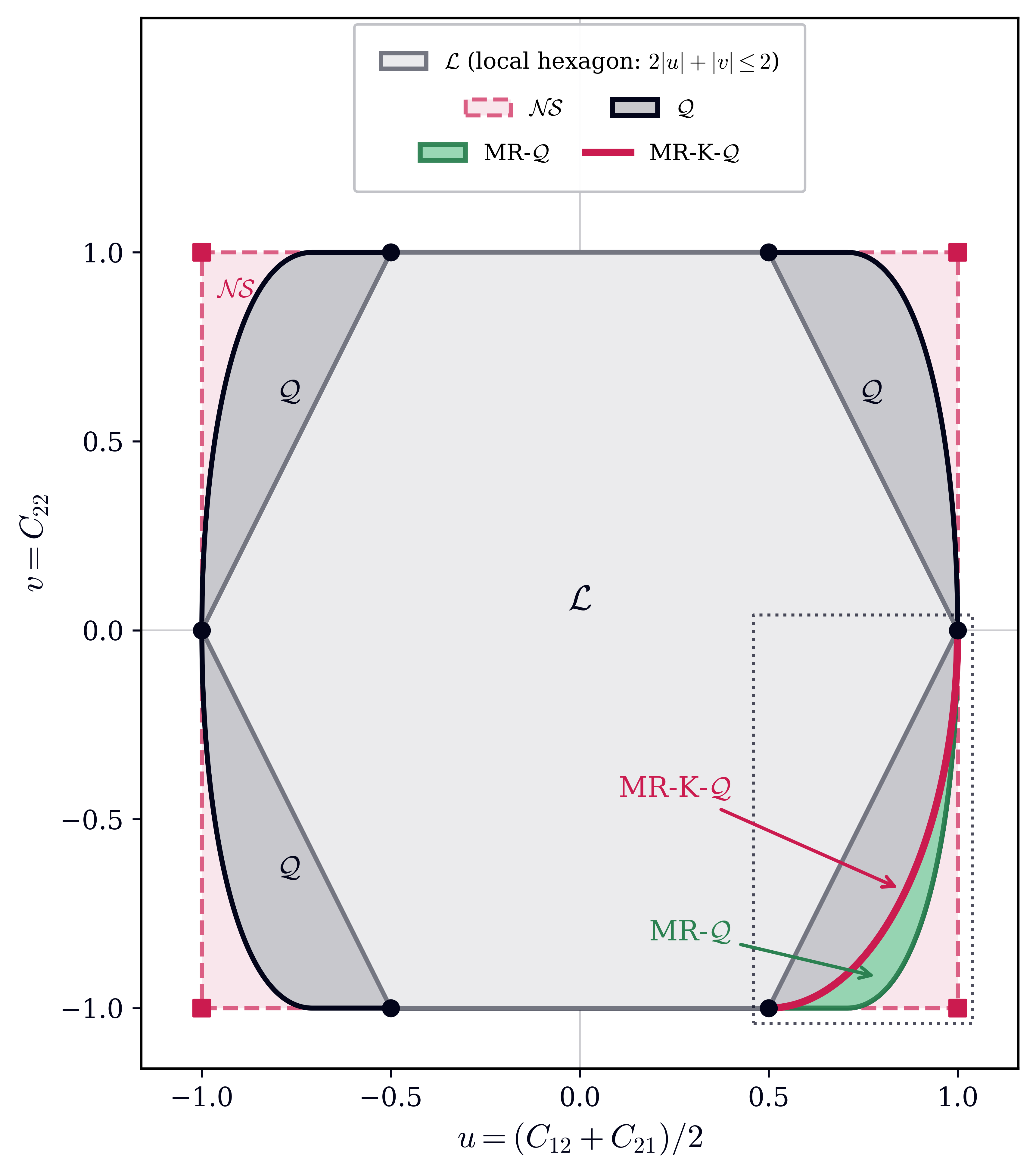}
        \caption{Full slice of the projected correlation space.}
        \label{fig:hex_cross}
    \end{subfigure}
    \hfill
    \begin{subfigure}{0.48\textwidth}
        \centering
        \includegraphics[width=\linewidth]{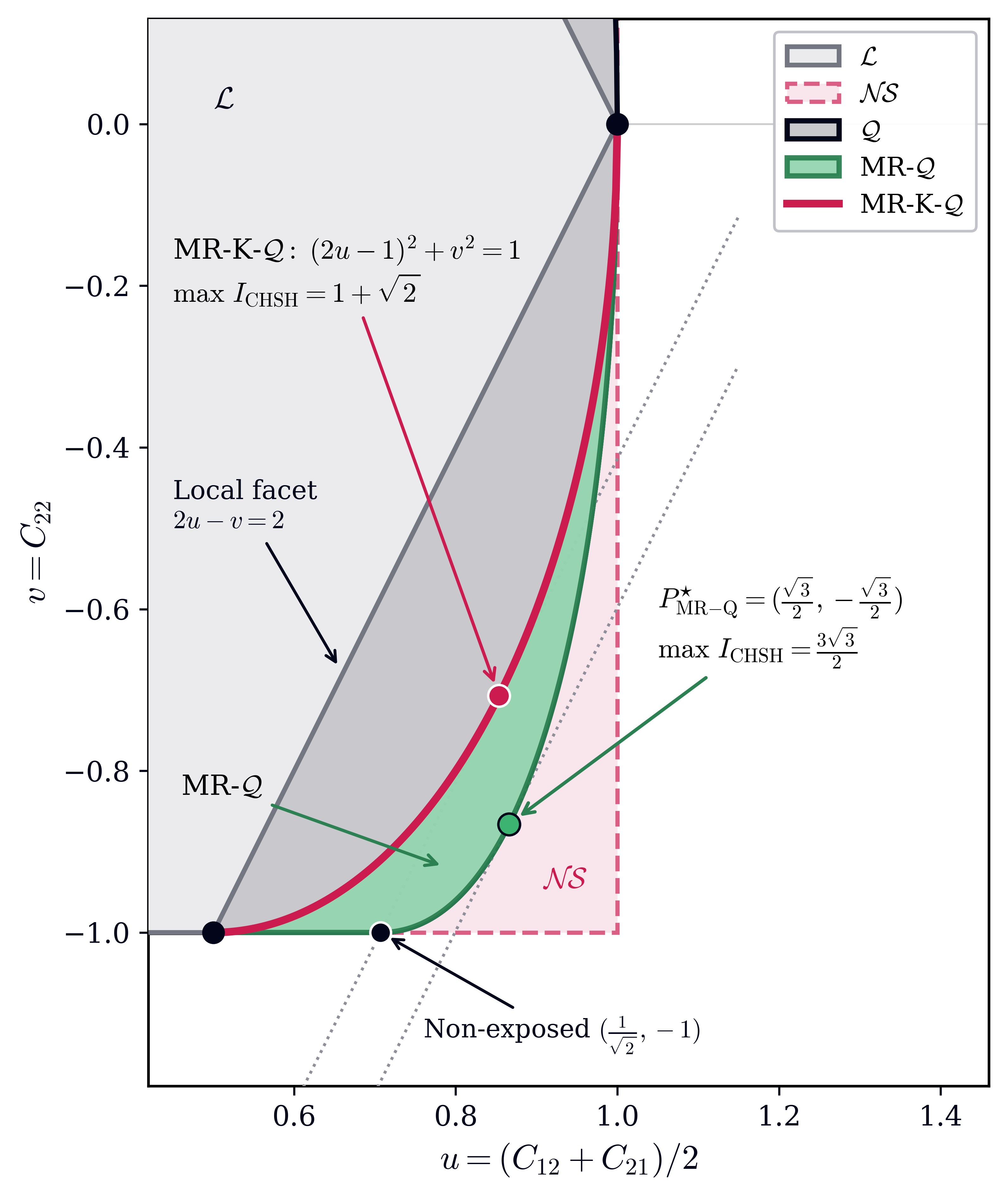}
        \caption{Inset of a projection of the correlation sets containing $\mathcal{MR-Q}$ and $\mathcal{MR-K-Q}$ families of extreme points.}
        \label{fig:Zoomed_hex_cross}
    \end{subfigure}
    
    \caption{A projection of the correlation sets illustrating the extremal MR-Q and MR-K-Q families. The green and magenta curves represent the projections of $\mathcal E_{\mathrm{MR}}^{\mathcal Q}$ and the non-exposed extremal family $\mathcal E_{\mathrm{MR-K} }^{\mathcal Q}$, respectively. Note that the vertices of the projected NS and local polytopes, denoted as $\mathcal{NS}$ and $\mathcal{L}$, do not represent individual PR and LD behaviours, respectively.}
    \label{fig:MRQ_plots}
\end{figure*}

\begin{figure*}[!t]
    \centering
    \begin{subfigure}{0.48\textwidth}
        \centering
        \includegraphics[width=\linewidth]{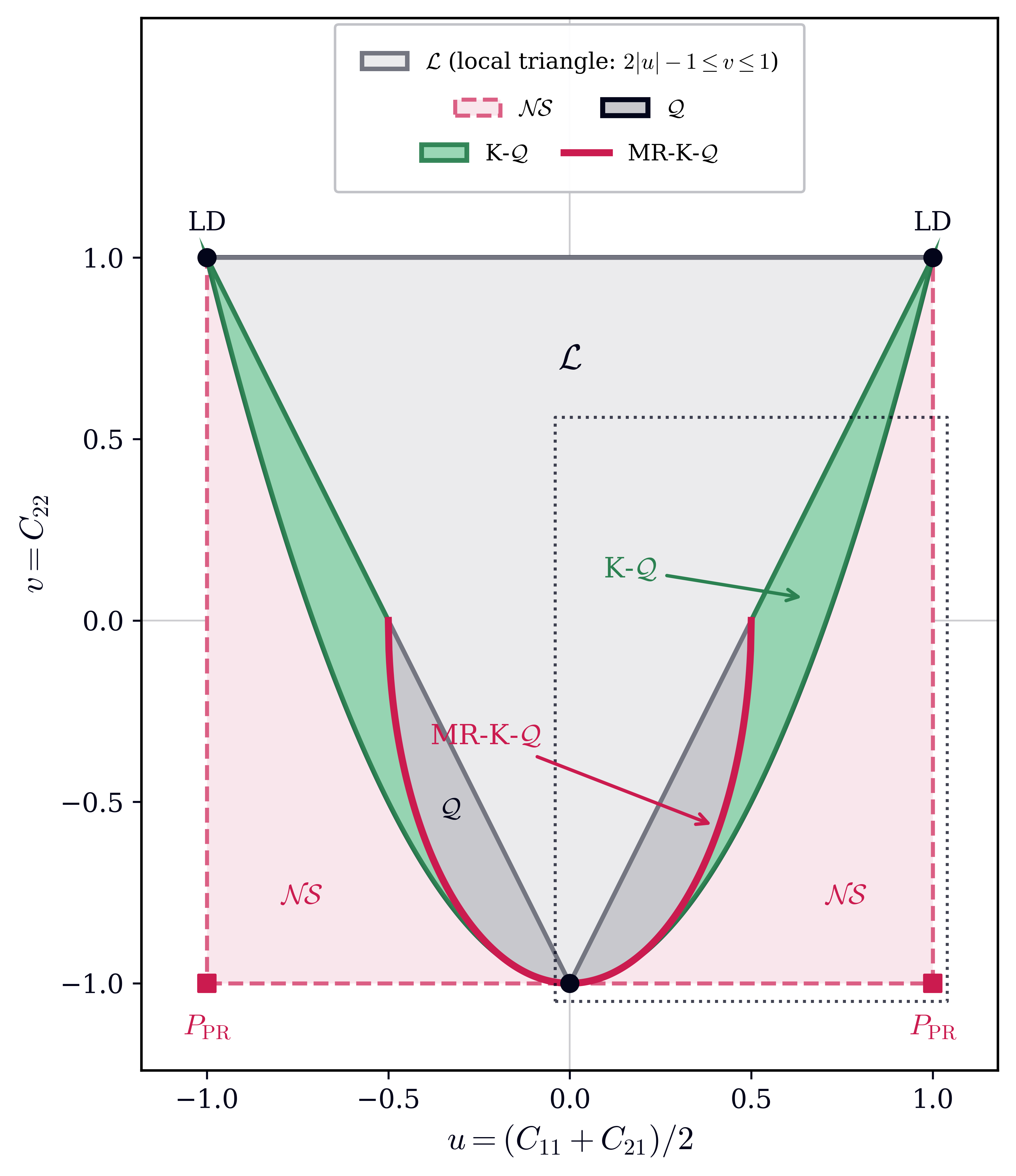}
        \caption{Full slice of the projected correlation space.}
        \label{fig:kq_cross}
    \end{subfigure}
    \hfill
    \begin{subfigure}{0.48\textwidth}
        \centering
        \includegraphics[width=\linewidth]{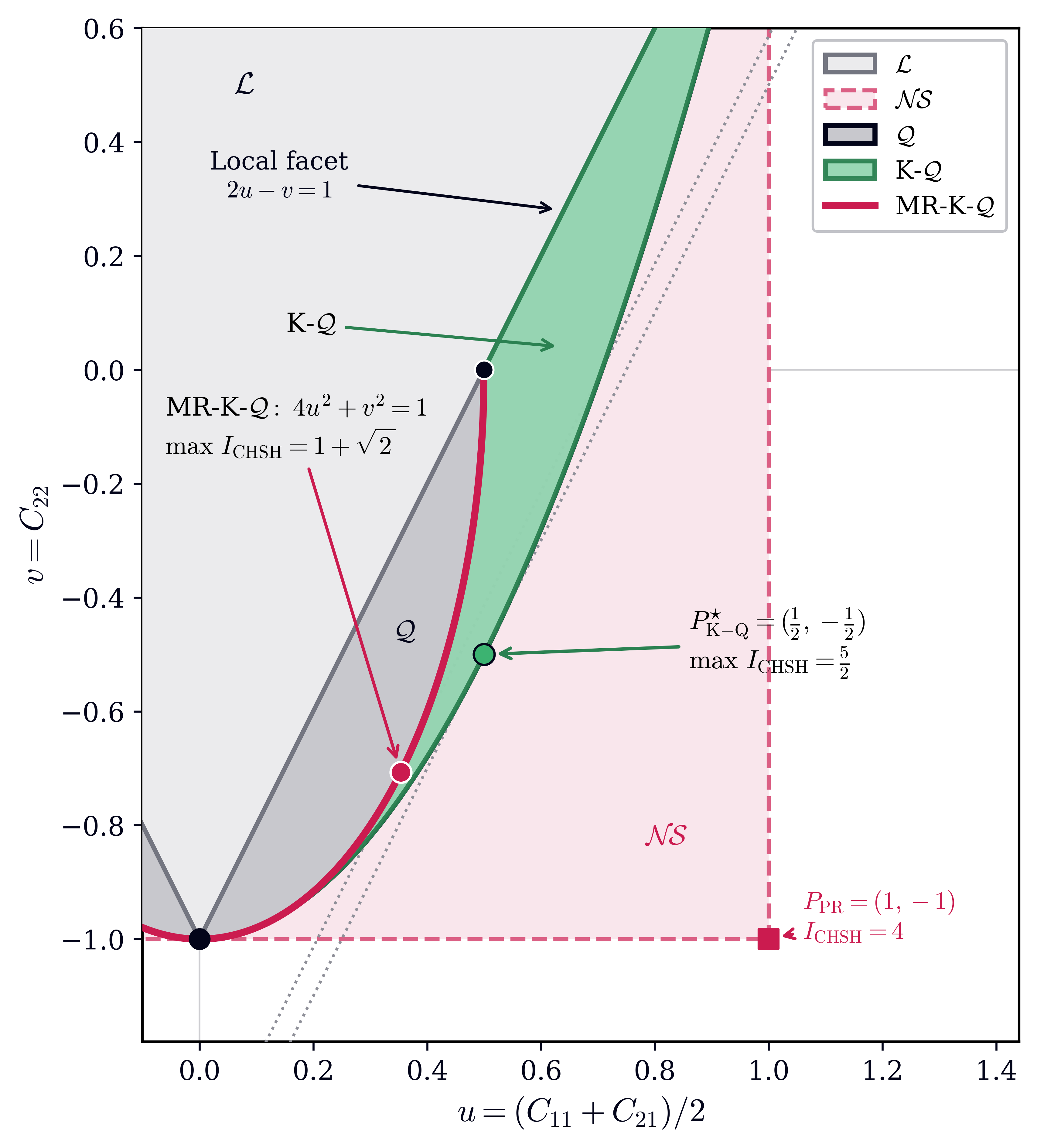}
        \caption{Inset of a projection of the correlation sets containing $\mathcal{K-Q}$ and $\mathcal{MR-K-Q}$ families of extreme points.}
        \label{fig:Zoomed_kq_cross}
    \end{subfigure}
    
    \caption{A projection of the correlation sets illustrating the extremal $\mathcal{K-Q}$ and $\mathcal{MR-K-Q}$ families. The green and magenta curves represent the non-exposed extremal families $\mathcal E_{\mathrm{K}}^{\mathcal Q}$ and $\mathcal E_{\mathrm{MR-K}}^{\mathcal Q}$, respectively. The corresponding slice of the correlation space contains two LD and two PR correlations as, indicated in the Fig.~\ref{fig:kq_cross}.}
    \label{fig:KQ_plots}
\end{figure*}

The resulting extremal quantum families, together with their number of free parameters and maximal attainable CHSH values, are summarised in Table~\ref{tab_extqchsh}. A representative two-dimensional projection of the correlation sets, illustrating the corresponding extremal quantum families, is shown in Figures~\ref{fig:MRQ_plots} and \ref{fig:KQ_plots}.

%%%%%%%%%%%%%%%%%%%%%%%%%%%%%%%%%%%%%%%%%%%%%%%%%%%%%%%%%%%%%%%%%%%%%%%%%%%%%%%%%%%%%%%%%%%%%%%%%%%%%%%%%%%%%%%%%%%%%%%%%%%%%%%%%%%%%%%%%%%%%%%%%%%%%%%%%%%%%%%%%%%%%%%%%%%%%%%%%%%%%%%%%%%%%%%%%%%%%%%%%%%%%%%%

\subsection{Quantum realisations and self-testing}

Having characterised the extremal families in correlation space, we now identify their underlying quantum realisations. In particular, the vanishing marginal expectations established in Theorem~\ref{thm_extmrk} impose a restriction on the entanglement of the underlying state.
\begin{cor}\label{cor_reqmax}
The pure two-qubit realisation of every behaviour belonging to $\mathcal E_{\mathrm{MR}}^{\mathcal Q}\cup\mathcal E_{\mathrm K}^{\mathcal Q}$ necessarily requires a maximally entangled state.
\end{cor}
\begin{proof}
    Every nonlocal extremal quantum behaviour in the minimal Bell scenario admits a real two-qubit realisation \cite{Barizien2025}, comprising the state $\ket{\psi} = \cos\theta \ket{00} + \sin\theta \ket{11}$, with $\theta \in \qty[0, \pi/2]$, together with binary observables lying in a common plane of the Bloch sphere, $A_i=M(\alpha_i)$, $B_j=M(\beta_j)$, where $M(\varphi):=\cos\varphi \sigma_x+\sin\varphi \sigma_z$. By Theorem~\ref{thm_extmrk}, the corresponding marginal expectations satisfy
    \begin{equation}
\langle A_i\rangle =\cos(2\theta)\sin\alpha_i=0,\quad \langle B_j\rangle = \cos(2\theta)\sin\beta_j = 0,
    \end{equation}
for all $i,j \in \{1,2\}$. Unless $\theta\neq\pi/4$, these conditions require all local observables to be proportional to $\sigma_x$, rendering them mutually compatible on each party and hence precluding nonlocality. Thus, $\theta=\pi/4$.
\end{proof}
The necessity of maximal entanglement thus emerges directly from the prescribed cryptographic constraints and quantum extremality, without any prior assumption concerning the entanglement of the underlying state.

For the maximally entangled state $\ket{\phi^+}=(\ket{00}+\ket{11})/\sqrt2$, the correlators reduce to $C_{ij}=\cos(\beta_j-\alpha_i)$. Introducing the relative measurement angles
\begin{equation}\label{angle_relabeling}
    \delta_k:=\beta_k-\alpha_k \ \forall k \in \{1,2\}, \quad \delta_3:=\beta_1-\alpha_2,
\end{equation}
we obtain the common parametrisation
\begin{equation} \label{paramgenquant}
\mathbf C=\qty(\cos\delta_1,\cos\delta_2,\cos\delta_3,\cos(\delta_2+\delta_3-\delta_1)).
\end{equation}
Exploiting the rotational freedom of the maximally entangled state, the corresponding observables can be chosen as 
\begin{equation}\label{finconqumrk0}
   A_1=\sigma_x, \ A_2=M(\delta_1-\delta_3), \ B_j=M(\delta_j) \ \forall j \in \{1,2\} 
\end{equation}
Comparison of Eqs.~\eqref{mrkallparammr}-\eqref{mrkallparammrk} with Eq.~\eqref{paramgenquant} yields the angular domains of the respective extremal families. Up to relabellings and reflection of the measurement directions, these domains are given by (see Appendix~\ref{ap_MR-Q-Ext})
\begin{equation}\label{finconqumrk}
    \begin{aligned}
\mathcal E_{\mathrm{MR}}^{\mathcal Q}:\quad & \delta_1=\frac{3\pi}{2},\quad
0 \leq \delta_2,\delta_3\leq\frac{\pi}{2},\quad \delta_2+\delta_3\leq\frac{\pi}{2}; \\
\mathcal E_{\mathrm K}^{\mathcal Q}:\quad & \delta_2=0,\quad 0<\delta_1<\pi,\quad \delta_1-\pi<\delta_3<0; \\
\mathcal E_{\mathrm{MR-K}}^{\mathcal Q}: \quad & \delta_1=\frac{\pi}{2},\quad \delta_2,\delta_3\in(0,\pi/2),\quad \delta_2+\delta_3=\frac{\pi}{2}.
\end{aligned}
\end{equation}

\begin{cor}\label{cor_stmaxobs}
 Every behaviour belonging to $\mathcal E_{\mathrm{MR}}^{\mathcal Q}\cup\mathcal E_{\mathrm K}^{\mathcal Q}$ self-tests the maximally entangled two-qubit state $\ket{\phi^+}$ and the corresponding local observables in Eq.~\eqref{finconqumrk0}, with the relative angles specified by Eq.~\eqref{finconqumrk}.     
\end{cor}

\begin{proof}
    By Theorem~\ref{thm_extmrk}, every behaviour in these families saturates an arcsine extremality relation and contains at most one correlator satisfying $\abs{C_{ij}}=1$. These conditions constitute the necessary and sufficient criterion for singlet self-testing established in \cite{Wang2016}. Consequently, the corresponding state and measurements are uniquely certified, up to local isometries and auxiliary systems.
\end{proof}
While the existence of quantum behaviours achieving MR and perfect-key generation was demonstrated in \cite{Wooltorton2022,Wooltorton2024}, our analysis characterises the complete families of extremal behaviours possessing these capabilities, together with their self-tested quantum realisations, without assuming maximal entanglement \textit{a priori}.
\begin{remark}
The angular domain of the MR family in Eq.~\eqref{finconqumrk} forms a triangle in the plane $\delta_1=3\pi/2$ of the three-dimensional parameter space. Its relative interior consists of exposed extremal behaviours, whereas its three edges, excluding the local corner points, consist of non-exposed extremal behaviours satisfying $C_{12}=1$, $C_{21}=1$ and $C_{22}=-1$, respectively. These boundary behaviours additionally enable perfect-key generation on the corresponding measurement pair, up to outcome relabelling. More generally, every member of $\mathcal E_{\mathrm K}^{\mathcal Q}$ is non-exposed \cite{Le2023,Barizien2025}.
\end{remark}

Thus, within the MR family, the emergence of perfect-key generation coincides with the loss of exposedness. Whilst all these behaviours are self-testable from their full statistics, only the exposed members can be uniquely certified through the maximal quantum value of a single Bell functional. This distinction motivates our subsequent investigation of their associated dual faces.

%%%%%%%%%%%%%%%%%%%%%%%%%%%%%%%%%%%%%%%%%%%%%%%%%%%%%%%%%%%%%%%%%%%%%%%%%%%%%%%%%%%%%%%%%%%%%%%%%%%%%%%%%%%%%%%%%%%%%%%%%%%%%%%%%%%%%%%%%%%%%%%%%%%%%%%%%%%%%%%%%%%%%%%%%%%%%%%%%%%%%%%%%%%%%%%%%%%%%%%%%%%%%%%%%%%%%%%%%%%%%%%%%%%%%%%%%%%%%%%%%%%%%%%%%%%%%%%%%%

\section{Dual geometry and optimal Bell functionals}\label{sec_dgobf}

Having characterised the extremal quantum behaviours satisfying the MR, K and MR-K constraints in the primal correlation space, we now investigate their dual geometry in terms of Bell functionals. This perspective was developed in \cite{Barizien2024} to characterise the complete family of Bell functionals maximised by the Tsirelson behaviour. Here, we generalised this investigation to continuously parametrised families of extremal quantum behaviours satisfying operational cryptographic constraints, examining the geometry of their associated dual faces, their certification properties and the optimisation of their supporting Bell functionals with respect to quantum-to-local separation. The Bell operator corresponding to the Bell functional $\vec{\mathcal{S}}$ is given by
\begin{equation}\label{bellop}
\begin{aligned}
    \widehat{\mathcal{S}}&=s_1 A_1+s_2 A_2+s_3 B_1+s_4 B_2+s_5 A_1B_1 \\
    &+ s_6 A_1B_2+s_7A_2B_1+s_8A_2B_2,
    \end{aligned}
\end{equation}
where tensor-product symbols are suppressed.

%%%%%%%%%%%%%%%%%%%%%%%%%%%%%%%%%%%%%%%%%%%%%%%%%%%%%%%%%%%%%%%%%%%%%%%%%%%%%%%%%%%%%%%%%%%%%%%%%%%%%%%%%%%%%%%%%%%%%%%%%%%%%%%%%%%%%%%%%%%%%%%%%%%%%%%%%%%%%%%%%%%%%%%%%%%%%%%%%%%%%%%%%%%%%%%%%%%%%%%%%%%%%%%%%%%%%%%%%%%%%

\subsection{Geometry of the MR dual faces}

We begin with the exposed members of $\mathcal E_{\mathrm{MR}}^{\mathcal Q}$, corresponding to the interior of the triangular angular domain characterised in Eq.~\eqref{finconqumrk}. For a fixed target behaviour $\vec P^\star \in \mathcal E_{\mathrm{MR}}^{\mathcal Q}$, the necessary eigenvalue and first-order stationarity conditions derived in Appendix~\ref{ap_subsec_bellfmr} restrict the $8$ Bell coefficients to a two-dimensional affine space. Specifically, every member of $\mathcal D(\vec P^\star)$ admits the representation
\begin{equation}\label{dualfmrex}
\begin{aligned}
\widehat{\mathcal S}(\vec s) &=  \widehat{\mathcal S}_{f} +s_1\qty(A_1-\tan\delta_2 B_1-\sec\delta_2 B_2) \\
& + s_2\qty[A_2-\frac{\cos(\delta_2+\delta_3)}{\cos\delta_2}B_1 +\frac{\sin\delta_3}{\cos\delta_2}B_2 ],
\end{aligned}
\end{equation}
where $\vec s:=(s_1,s_2)^T$ and the marginal-free Bell operator $\widehat{\mathcal S}_{f}$ is given by
\begin{equation}\label{dualfmrexbellop}
\widehat{\mathcal S}_{f}=\frac{1}{N} \qty(A_1B_1+\frac{A_1B_2}{\sin\delta_2}+\frac{A_2B_1}{\sin\delta_3}-\frac{A_2B_2}{\cos(\delta_2+\delta_3)}),
\end{equation}
with $N=\cot\delta_2+\cot\delta_3 +\tan(\delta_2+\delta_3)$. The marginal-free Bell functional $\vec{\mathcal S}_f=\vec{\mathcal S}(\vec 0)$ is henceforth referred to as the \textit{central functional}. By construction, every member of this affine family attains unity at the target behaviour. The admissible region of $\vec s$ for which unity is also the global quantum bound determines the associated dual face.

To characterise this region, let $\vec L_\lambda$ denote the LD behaviour, indexed by $\lambda=(i,j,k,l)\in\{-1,1\}^4$, specifying the deterministic values assigned to $(A_1,A_2,B_1,B_2)$, respectively. In the correlation representation of Eq.~\eqref{genbehcor}, $\vec L_\lambda=(i,j,k,l,ik,il,jk,jl)$. The coefficient vector $\vec s$ of corresponding to the Bell operator in Eq.~\eqref{dualfmrexbellop} is explicitly given by    
\begin{equation}\label{svecSdetexp}
\begin{aligned}
    \vec{\mathcal S}(\vec s) &= \Big(s_1,s_2,-\tan(\delta_2),-s_1\sec(\delta_2),1/N,\csc(\delta_2)/N, \\
    & \qquad \csc(\delta_3)/N, -\sec(\delta_2+\delta_3)/N\Big).
\end{aligned}
\end{equation}
Evaluating this Bell functional on $\vec L_\lambda$ yields $\mathcal S_\lambda(\vec s)=\vec{\mathcal S}(\vec s)\cdot\vec L_\lambda$. The requirement that the local bound does not exceed unity consequently imposes the local-bound constraints
\begin{equation}\label{eqzonogon}
    \vec n_\lambda \cdot \vec s \leq c_\lambda, \ \ \forall \lambda \in \qty{-1,1}^4.
\end{equation} 
where
\begin{eqnarray}\label{nlamb}
&\vec n_\lambda:=
\begin{pmatrix}
i-l\sec\delta_2-k\tan\delta_2 \\
j+l\sin\delta_3\sec\delta_2
-k\cos(\delta_2+\delta_3)\sec\delta_2
\end{pmatrix}; \nonumber \\
&c_\lambda :=1-\vec{\mathcal S}(\vec s)\cdot\vec L_\lambda,
\end{eqnarray}
The local-bound constraints therefore define a candidate polytope region containing the coordinate representation of the dual face $\mathcal D(\vec P^\star)$. The question is whether these constraints are also sufficient to ensure that the quantum bound does not exceed unity. The following theorem characterises the geometry of this region and establishes its relation to the quantum dual face.

\begin{thm}\label{thm_mrdzo}
 For every exposed extremal MR quantum behaviour $\vec P^\star\in\mathcal E_{\mathrm{MR}}^{\mathcal Q}$, the associated dual face satisfies
 \begin{equation}\label{zonothm}
\mathcal D(\vec P^\star) \simeq \mathcal P_{\mathrm{MR}}(\delta_2,\delta_3):=\qty{\vec s\in\mathbb R^2:\abs{\vec n_\lambda\cdot\vec s} \leq c_\lambda \ \forall\lambda}.
 \end{equation}
and the dual face is identified with its coordinate representation in the affine space defined by Eq.~\eqref{dualfmrex}. The candidate region $\mathcal P_{\mathrm{MR}}(\delta_2,\delta_3)$ is a zonogon centred at the origin, with either four, six or eight vertices.
\end{thm}

\emph{Proof sketch.} The proof proceeds in two parts. (I) Under simultaneous reversal of all four outcomes in Eq.~\eqref{eqzonogon}, $\vec n_{-\lambda}=-\vec n_\lambda$ and $c_{-\lambda}=c_\lambda$. This symmetry, together with the strict positivity of $c_\lambda$ and the spanning property of the normal vectors, this establishes that the region defined by the local-bound constraints is a zonogon centred at the origin. We further show that four of the eight pairs of inequalities suffice to characterise this region, restricting its possible numbers of vertices to four, six or eight.

(II) To investigate global quantum optimality, we first derive an analytical SOS certificate for $\vec{\mathcal{S}}_f$. For arbitrary members of the candidate region, we reduce the quantum-bound condition to a fourth-degree polynomial positivity problem, whose verification at the vertices suffices by concavity. We subsequently formulate the certification problem as a semidefinite feasibility problem based on noncommutative SOS decompositions. Using the third-level polynomial space of the NPA hierarchy \cite{Navascues2007, Navascues2008}, numerical SOS certificates are obtained at every vertex of the candidate polygons associated with $10^6$ sampled target behaviours by uniformly varying $\delta_2$ and $\delta_3$, within the adopted numerical tolerances. The calculations are implemented in Mathematica using the NCAlgebra package \cite{NCAlgebra}, with the numerical implementation available in \cite{riteshcode2026}.

The detailed analytical derivations and numerical certification methodology are presented in Appendix~\ref{ap:proofthm3}. $\square$

\begin{figure}
    \centering
    \includegraphics[width=\linewidth]{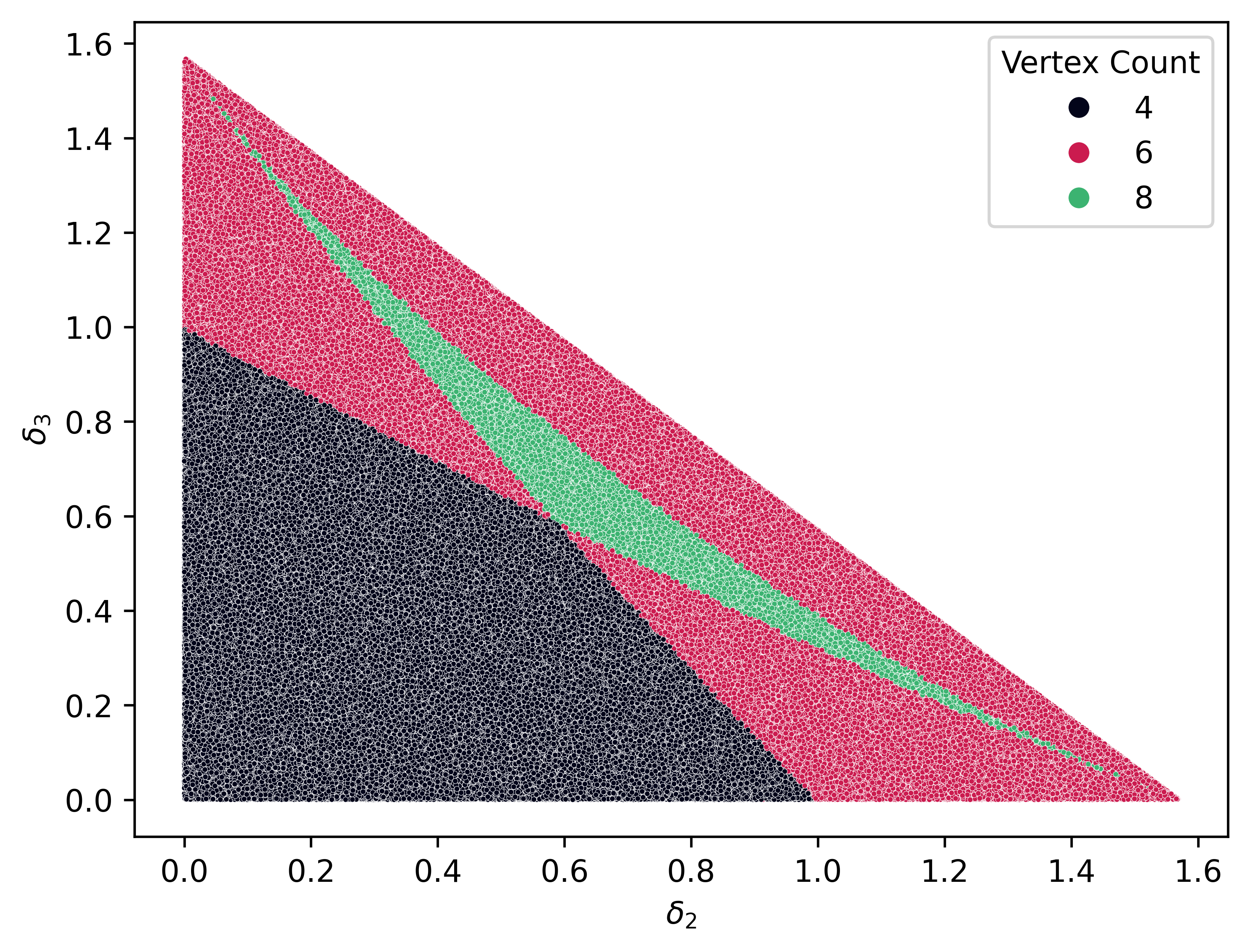}
    \caption{Combinatorial structure of the candidate dual faces associated with exposed MR extremal quantum behaviours. The triangular angular domain is classified according to the number of vertices of the corresponding polygons. Representative parallelograms, hexagons and octagons are shown, with their central functionals indicated at the origin. Among $10^6$ uniformly sampled behaviours, the three structures occur with relative frequencies of approximately $~32.1\%$, $~58.66\%$ and $~9.24\%$, respectively.}
    \label{fig_vcGraph}
\end{figure}

Although the dual faces have a common affine dimension and central symmetry, their combinatorial structures vary across the MR parameter domain. In our numerical investigation of $10^6$ sampled behaviours, we identify three types of zonogons: parallelograms, hexagons and octagons. Their respective frequencies are approximately $32.10\%$, $58.66\%$ and $9.24\%$, as illustrated in Fig.~\ref{fig_vcGraph}.

Thus, even within a continuously parametrised family of exposed extremal behaviours, the number of extremal supporting Bell functionals varies with the underlying quantum realisation.

We next optimise the quantum-to-local bound ratio within each dual face. Since the quantum bound is normalised to unity, this is equivalent to minimising the corresponding local bound.

\begin{Lemma}\label{lem_optwmr}
For every exposed extremal MR quantum behaviour, the central functional $\vec{\mathcal S}_f$ minimises the optimal local bound over the associated dual face, with
\begin{equation}\label{opteqwmr}
\min_{\vec{\mathcal{S}}\in\mathcal{D}(\vec P^\star)}\beta_{\mathcal{L}}^{\rm opt}(\vec{\mathcal{S}})= \frac{\csc\delta_2+\csc\delta_3+\sec(\delta_2+\delta_3)-1}
{\cot\delta_2+\cot\delta_3+\tan(\delta_2+\delta_3)}.
\end{equation}
Within the candidate region, the complete set of minimisers is given by
\begin{equation}\label{opteqwmr1}
\qty{ \vec s\in\mathbb R^2:\abs{\vec n_\lambda\cdot\vec s} \leq c_\lambda-\min_{\lambda'}c_{\lambda'}, \ \forall\lambda}.
\end{equation}
This set constitutes a non-degenerate line segment centred at the origin and contained entirely within the interior of the candidate zonogon. Whenever $\mathcal D(\vec P^\star)=\mathcal P_{\mathrm{MR}}(\delta_2,\delta_3)$, it coincides with the complete set of optimal Bell functionals in the quantum dual face.
\end{Lemma}

\emph{Proof sketch.} The inversion symmetry of the local-bound constraints in Eq.~\eqref{eqzonogon} yields
\begin{equation}\label{qlsep}
1-\beta_{\mathcal L}^{\mathrm{opt}}(\vec{\mathcal S}(\vec s))=\min_\lambda
\qty(c_\lambda-\abs{\vec n_\lambda\cdot\vec s}) \leq\min_\lambda c_\lambda,
\end{equation}
with equality attained by the central functional. Since the latter belongs to the quantum dual face by virtue of its analytical SOS certificate, its optimality follows. Moreover, it admits precisely one pair of opposite maximising deterministic assignments, restricting the equality conditions in Eq.~\eqref{opteqwmr1} to a one-dimensional subspace, along with the remaining inequalities determine a non-degenerate line segment. The detailed proof is provided in Appendix~\ref{ap_subsec_opnwmr}.

Note that different Bell functionals exposing the same quantum behaviour may exhibit different degrees of robustness against noise. In particular, maximising the quantum-to-local bound ratio minimises the critical visibility required for witnessing nonlocality under uniform white noise. Having identified the optimal Bell functionals for a considered exposed MR behaviour, we now extend the optimisation over the entire exposed MR family.

\begin{thm}\label{thm_nrbfallmr}
Among all Bell functionals exposing extremal MR quantum behaviours, the maximal quantum-to-local bound ratio is $3\sqrt{3}/5$, attained for the specific target behaviour corresponding to $\delta_2=\delta_3=\pi/6$. Every normalised Bell functional attaining this ratio necessarily belongs to the one parameter family
\begin{equation}\label{allbfmrnb}
\begin{aligned}
\mathcal S_{\mathrm{opt}}(s_1)&=\frac{1}{3\sqrt3}\qty(A_1B_1+2A_1B_2+2A_2B_1-2A_2B_2) \\
&+s_1\qty[A_1+B_1-\qty(1+\sqrt3)\qty(A_2+B_2)],
\end{aligned}
\end{equation}
where $s_1\in[-1/9,1/9]$. In particular, the marginal-free member attains the global optimum.
\end{thm}

\emph{Proof sketch.} By the preceding lemma~\ref{lem_optwmr} and the strict convexity of the function $\csc x-[5/(3\sqrt3)]\cot x$ over $x\in(0,\pi/2)$, the optimal local bound in Eq.~\eqref{opteqwmr} is minimised uniquely at $\delta_2=\delta_3=\pi/6$. The corresponding family in Eq.~\eqref{allbfmrnb} follows from the equality conditions in Eq.~\eqref{opteqwmr1} (see Appendix~\ref{ap_subsec_opnwmr}). $\square$

Theorem~\ref{thm_nrbfallmr} establishes that optimal quantum-to-local separation does not require the Bell functional to be marginal-free. Eq.~\eqref{allbfmrnb} identifies a continuous family of candidate optimal Bell functionals with nonzero marginal coefficients, providing additional freedom to optimise randomness certification under noise without compromising the optimal quantum-to-local bound ratio.

\begin{cor}\label{cor_wn}
Among all Bell functionals exposing extremal MR quantum behaviours, the minimum critical visibility for witnessing nonlocality under uniform white noise is $v_{\mathrm{crit}}^{\mathrm{opt}}=5/3\sqrt3$. 
\end{cor}
\emph{Proof sketch.} For a target behaviour subjected to uniform white noise with visibility $v$, every normalised supporting Bell functional yields $\vec{\mathcal S}\cdot\vec P_v=v$. Hence, the critical visibility coincides with the optimal local bound, and the result follows directly from the Theorem~\ref{thm_nrbfallmr} (see Appendix~\ref{ap_subsec_opnwmr}). $\square$

\begin{remark}
The central functionals $\vec{\mathcal{S}}_f$ recover, up to normalisation and measurement relabelling, the two-parameter family of MR certifying Bell functionals introduced in \cite{Wooltorton2024}. Theorem~\ref{thm_nrbfallmr} establish their optimality with respect to the quantum-to-local bound ratio within their respective dual faces. However, this optimality is not unique, Eq.~\eqref{opteqwmr1} identifies a non-degenerate line segment of candidate functional sharing the same optimum. 
\end{remark}

%%%%%%%%%%%%%%%%%%%%%%%%%%%%%%%%%%%%%%%%%%%%%%%%%%%%%%%%%%%%%%%%%%%%%%%%%%%%%%%%%%%%%%%%%%%%%%%%%%%%%%%%%%%%%%%%%%%%%%%%%%%%%%%%%%%%%%%%%%%%%%%%%%%%%%%%%%%%%%%%%%%%%%%%%%%%%%%%%%%%%%%%%%%%%%%%%%%%%%%%%%%%%%%%%%%%%%%%%%%%%%%%%%%%%%%%%%%%%%%%%%%%%%%%%%%%

\subsection{Geometry of the K dual faces}\label{sec_geokface}
We now consider the nonlocal members of $\mathcal E_{\mathrm K}^{\mathcal Q}$. In contrast to the MR case, the associated dual faces are independent of the angular parameters characterising the target behaviour, as established by the following theorem.
\begin{thm}\label{thm_extkdual}
For every nonlocal extremal K quantum behaviour $\vec P^\star\in\mathcal E_{\mathrm K}^{\mathcal Q}$, the associated dual face is the one-dimensional line segment
\begin{equation}
 \mathcal{D}\qty(\vec{P}^\star)= \qty{\vec{\mathcal S}(s_1): s_1\in[-1,1]},
\end{equation}
where the corresponding Bell operator is $\widehat{\mathcal S}(s_1)=A_1B_2+s_1\qty(A_1-B_2)$. Furthermore, every member of the dual face satisfies $\beta_{\mathcal L}^{\mathrm{opt}}(\vec{\mathcal S}(s_1))=\beta_{\mathcal Q}^{\mathrm{opt}}(\vec{\mathcal S}(s_1))=1$. Hence, every nonlocal extremal K behaviour is non-exposed.
\end{thm}

\emph{Proof sketch.} Applying the general eigenvalue and stationarity conditions, derived in Eq.~\eqref{siastar2} and \eqref{anocond} of Appendix~\ref{ap_ss_gfcdf}, to the K family initially yields a two-dimensional affine space of candidate Bell functionals parametrised by $\vec s=(s_1,s_2)^T$. However, unlike the MR case, the coefficients $c_\lambda$ vanish for LD behaviours satisfying $i=l$. The corresponding local-bound constraints force $s_2=0$, whilst the remaining inequalities impose $|s_1|\leq1$, reducing the candidate region to a line segment. An analytical SOS decomposition subsequently establishes the global quantum validity of every member of this segment. Moreover, every deterministic assignment satisfying $i=l$ attains unity, establishing $\beta_{\mathcal L}^{\mathrm{opt}}(\vec{\mathcal S}(s_1))=\beta_{\mathcal Q}^{\mathrm{opt}}(\vec{\mathcal S}(s_1))=1$ and the non-exposedness of the target behaviour. The detailed proof is provided in Appendix~\ref{ap_subsec_bellfk}. $\square$

The above result reveals a fundamental distinction between the MR and K dual structures. Whilst the candidate MR dual faces are two-dimensional zonogons whose combinatorial structures depend on the target behaviour, all nonlocal extremal K behaviours share a common one-dimensional dual face. Furthermore, none of its constituent Bell functionals exhibits a positive quantum-to-local separation, despite the nonlocality of the target behaviours.

The non-exposedness of the K family is consistent with the geometrical characterisation of the quantum correlator body established in \cite{Le2023}. Our result complements this characterisation by explicitly determining the associated dual faces in the full eight-dimensional dual space, including the admissible marginal contributions.

%%%%%%%%%%%%%%%%%%%%%%%%%%%%%%%%%%%%%%%%%%%%%%%%%%%%%%%%%%%%%%%%%%%%%%%%%%%%%%%%%%%%%%%%%%%%%%%%%%%%%%%%%%%%%%%%%%%%%%%%%%%%%%%%%%%%%%%%%%%%%%%%%%%%%%%%%%%%%%%%%%%%%%%%%%%%%%%%%%%%%%%%%%%%%%%%%%%%%%%%%%%%%%%%%%%%%%%%%%%%%%%%%%%%%%%%%%%%%%%%%%%%%%%%%%%%

\subsection{Geometry of the MR-K dual faces}\label{sec_geokface}

Since every member of $\mathcal E_{\mathrm{MR-K}}^{\mathcal Q} \subseteq \mathcal E_{\mathrm K}^{\mathcal Q}$ (refer to Eq.~\ref{def_mrkns}), the preceding theorem directly yields the dual-face characterisation of the nonlocal extremal MR-K family.

\begin{cor}\label{cor_dualfacemrk}
For every nonlocal extremal MR-K quantum behaviour $\vec P^\star\in\mathcal E_{\mathrm{MR-K}}^{\mathcal Q}$, the associated dual face is a one-dimensional line segment parametrised by $\widehat{\mathcal S}(s_1) =A_1B_2+s_1(A_1-B_2)$,  $s_1\in[-1,1]$. Every member of this dual face satisfies $\beta_{\mathcal L}^{\mathrm{opt}}(\vec{\mathcal S}(s_1))=\beta_{\mathcal Q}^{\mathrm{opt}}(\vec{\mathcal S}(s_1))=1$. Consequently, no nonlocal extremal MR-K behaviour is exposed.
\end{cor} 
\begin{proof}
Following Eq.~\eqref{def_mrkns}, every member of the MR-K family satisfies the hypotheses of the preceding Theorem~\ref{thm_extkdual}. The additional MR constraint restricts the target behaviour but does not alter its associated dual face. The result therefore follows directly from the dual-face characterisation of the K family. 
\end{proof}

The same argument applies when the randomness-generation and key-generation settings do not share a local measurement. In particular, choosing $(1,1)$ as the randomness-generation setting and $(2,2)$ as the key-generation setting, the corresponding dual face is obtained by interchanging Alice's measurement labels in the K dual-face characterisation. The resulting family of Bell operators is
\begin{equation}\label{belopmrk22}
\widehat{\mathcal S}(s_2) =A_2B_2+s_2(A_2-B_2),\quad s_2\in[-1,1].
\end{equation}
Thus, irrespective of whether the randomness-generation and key-generation settings share a local measurement, the associated dual faces have the same one-dimensional geometry and contain no exposing Bell functionals.

%These results highlight the distinction between the cryptographic properties of an extremal behaviour and its certification through a supporting Bell functional. Although nonlocal extremal K and MR-K behaviours possess ideal cryptographic properties, their associated supporting Bell functionals do not exhibit any quantum-to-local separation. Thus, their cryptographic properties cannot be certified solely from the maximal value of a single supporting Bell functional, in contrast to the exposed MR family.

%%%%%%%%%%%%%%%%%%%%%%%%%%%%%%%%%%%%%%%%%%%%%%%%%%%%%%%%%%%%%%%%%%%%%%%%%%%%%%%%%%%%%%%%%%%%%%%%%%%%%%%%%%%%%%%%%%%%%%%%%%%%%%%%%%%%%%%%%%%%%%%%%%%%%%%%%%%%%%%%%%%%%%%%%%%%%%%%%%%%%%%%%%%%%%%%%%%%%%%%%%%%%%%%%%%%%%%%%%%%%%%%%%%%%%%%%%%%%%

\section{Outlook}

The operational constraints underlying MR, K and their coexistence define affine sections of the physically admissible correlation sets. Within NS theory, our complete characterisation of the resulting polytopes establishes that MR restricts the attainable CHSH value to $3$, whereas K remains compatible with maximal NS nonlocality (CHSH value $4$), complementing earlier investigations of the relationship between maximal nonlocality and randomness \cite{Torre2015}. Within quantum theory, we completely characterise the nonlocal extremal behaviours satisfying the MR, K and MR-K constraints. Optimisation over these complete families establishes the maximum attainable CHSH values under the respective constraints, demonstrating that the optimal values attained by the constructions in \cite{Wooltorton2022,Wooltorton2024} coincide with the limits obtained from our general geometrical characterisation.

Furthermore, the choice of randomness- and key-generation settings gives rise to qualitatively distinct MR-K polytopes, despite yielding identical maximal CHSH values. In particular, when these settings share no local measurement, all vertices of the resulting polytope are supraquantum, although the polytope itself contains local behaviours. This distinction between extremality within a constrained correlation set and extremality within the underlying correlation set is particularly relevant to DI certification, since the latter depends on the admissible extensions of the observed behaviour.

Our dual analysis further enables the systematic optimisation of Bell functionals supporting a prescribed exposed MR behaviour with respect to their critical visibility for witnessing nonlocality under white noise. For each such behaviour, we identify a family of candidate Bell functionals maximising the quantum-to-local bound ratio, with the marginal-free constructions of \cite{Wooltorton2024}. Remarkably, the MR behaviour attaining the largest CHSH value also admits a supporting Bell functional attaining the globally optimal quantum-to-local bound ratio of  $3\sqrt3/5$. In contrast, the common one-dimensional dual face associated with the nonlocal extremal K and MR-K behaviours establishes that none of their supporting Bell functionals exhibits a positive quantum-to-local separation, despite the self-testability of these behaviours from their full statistics.

Beyond the specific operational requirements considered here, our combined primal and dual characterisations provide a geometrical framework for identifying correlations that are optimal for a prescribed DI task and investigating the possibilities and limitations of their certification. From a resource-theoretic perspective, this approach opens avenues for studying the task-dependent usefulness and interconvertibility of nonlocal correlations. From an experimental perspective, the freedom in selecting Bell functionals associated with a given quantum behaviour motivates their optimisation with respect to certified randomness and secret-key rates under realistic imperfections. Extending this framework to more general operational requirements, multipartite scenarios and higher-dimensional systems may further advance our understanding of nonlocality as a resource for DI quantum information processing.

%%%%%%%%%%%%%%%%%%%%%%%%%%%%%%%%%%%%%%%%%%%%%%%%%%%%%%%%%%%%%%%%%%%%%%%%%%%%%%%%%%%%%%%%%%%%%%%%%%%%%%%%%%%%%%%%%%%%%%%%%%%%%%%%%%%%%%%%%%%%%%%%%%%%%%%%%%%%%%%%%%%%%%%%%%%%%%%%%%%%%%%%%%%%%%%%%%%%%%%%%%%%%%%%%%%%%%%%%%%%%%%%%%%%%%%%%%%%%%%%%%%%%%%%%%%%%%%%%%%%%%%%%%%%%%%%%%%%%%%%%%%%%%%%%%%%%%%%%%%%%%%%%%%%%%%%%%%%%%%%%%%%%%%%%%%%%%%%%%%%%%%%%%%%%%%%%%%%%%%%%%%%%%%%%%%%%%%%%%%%%%%%%%%%%%%%%%%%%%%%%%%%%%%%%%%%%%%%%%%%%%%%%%%%%%%%%%%%%%%%%%%%%%%%%%%%%%%%%%%%%%%%%%%%%%%%%%%%%%%%%%%%%%%%%%%%%%%

\section*{Acknowledgements}
R.K.S. acknowledges funding from the National Quantum Mission, an initiative of the Department of Science and Technology, Govt of India and support provided by the Foundation for QC Innovation (FQCI), DST-NQM T-Hub at IISc Bengaluru. S.S. acknowledges support from the National Natural Science Fund of China (Grant No. W2533013). A.K.P. acknowledges support from the grant SG160 of IIT Hyderabad.

\emph{Declaration of the use of AI Technologies.--} All primary analytical derivations and calculations were performed independently by the authors. Large language models (Claude, ChatGPT and DeepSeek) were used solely to cross-check selected analytical results and assist with auxiliary code development. The majority of the code was written by the authors. All AI-assisted outputs were critically verified by the authors, who take full responsibility for the accuracy and integrity of the work.

%\textit{Note Added}: We became aware of some recent developments in \cite{Liu2026, Sun2026} while writing the manuscript. In \cite{Sun2026}, some properties of the dual $\mathcal{Q}^*$ were calculated, like the dual faces have the dimension of at most 2, and explicit calculation of dual face for some specific quantum extremal correlations. On the other hand \cite{Liu2026}, also proves a similar result that dual face of an quantum extrema has dimension of at most two, and all Tsirelson inequalities with quantum advatage have unique maximisers. They have also explicitly calculated the dual faces of a single parameter family of extremal correlations; parametrised by the state parameter. In a private communication with Ravi Ramanathan, we came to know that they have proposed a new method to calculate the dual of the quantum extremal correlations and have presented explicit dual faces corresponding to the parametrised family in \cite{Wooltorton2022}, which is a subset of extremal quantum correlations we have considered in this work. Hence, our work presents explicit dual faces of a large family of exposed extremal points which contain results of Ramanathan's worked out example as it's subset, we also explicitly calculated dual faces of two parameter family of non-exposed extremal points. 

\emph{Note Added.--} During the preparation of this manuscript, we became aware of related developments in \cite{Liu2026, Sun2026}, establishing that the dual faces associated with nonlocal extremal quantum behaviours have dimension at most two and that Bell functionals exhibiting a quantum advantage admit unique quantum maximisers in the minimal Bell scenario. These works also provide explicit characterisations of dual faces for specific extremal behaviours and parametrised families. Furthermore, through private communication with R. Ramanathan, we became aware of a general method for constructing the normal cones of nonlocal extremal quantum behaviours, subsequently presented in \cite{Ramanathan2026, Wu2026}, with an explicit application to the one parameter family. Our investigation encompasses the complete two parameter family of exposed MR extremal behaviours, including this illustrative family as a special case, and additionally characterises the dual faces of non-exposed extremal behaviours satisfying the K and MR-K constraints.

 %%%%%%%%%%%%%%%%%%%%%%%%%%%%%%%%%%%%%%%%%%%%%%%%%%%%%%%%%%%%%%%%%%%%%%%%%%%%%%%%%%%%%%%%%%%%%%%%%%%%%%%%%%%%%%%%%%%%%%%%%%%%%%%%%%%%%%%%%%%%%%%%%%%%%%%%%%%%%%%%%%%%%%%%%%%%%%%%%%%%%%%%%%%%%%%%%%%%%%%%%%%%%%%%%%%%%%%%

%\section*{References}
%\bibliographystyle{JHEP}
\bibliography{references}

%%%%%%%%%%%%%%%%%%%%%%%%%%%%%%%%%%%%%%%%%%%%%%%%%%%%%%%%%%%%%%%%%%%%%%%%%%%%%%%%%%%%%%%%%%%%%%%%%%%%%%%%%%%%%%%%%%%%%%%%%%%%%%%%%%%%%%%%%%%%%%%%%%%%%%%%%%%%%%%%%%%%%%%%%%%%%%%%%%%%%%%%%%%%%%%%%%%%%%%%%%%%%%%%%%%%%%%%%%%%%%%%%%%%%%%%%%%%%%%%%%%%%%%%%%%%%%%%%%%%%%%%%%%%%%%%%%%%%%%%%%%%%%%%%%%%%%%%%%%%%%%%%%%%%%%%%%%%%%%%%%%%%%%%%%%%%%%%%%%

%\newpage
 
\appendix
\onecolumngrid

\section{Extremal structure of the constrained NS polytopes - Detailed proof of Theorem~\ref{thm_NS_Ext}} \label{ap_nsmrkpol}

We derive the complete vertex enumerations and locality classifications of the constrained NS polytopes considered in Sec.~\ref{sec_gcnsc}. We further establish the affine isomorphism between the MR-NS and K-NS polytopes and characterise the geometrical structures arising from the simultaneous imposition of both constraints.

\subsection{Construction of the constrained polytopes} 

In the correlation representation introduced in Eq.~\eqref{genbehcor}, normalisation and NS are incorporated into the eight-dimensional correlation vector $\mathbf C$. Consequently, the NS set is completely characterised by the positivity conditions
\begin{equation}\label{apnspc}
 \forall a,b\in\{0,1\}; \ i,j\in\{1,2\}; \quad 1+(-1)^a\expval{A_i} +(-1)^b\expval{B_j} +(-1)^{a+b}C_{ij} \geq 0  \ \equiv \ -1+\abs{\expval{A_i}+\expval{B_j}} \leq C_{ij} \leq 1-\abs{\expval{A_i} - \expval{B_j}}.
\end{equation}
For notational convenience in this section, we define
\begin{equation}\label{defmnabmar}
    m_i:=\langle A_i\rangle, \qquad n_j:=\langle B_j\rangle, \quad \forall i,j\in\{1,2\}.
\end{equation}
The constrained polytopes are obtained by imposing the corresponding MR and K constraints, defined in Sec.~\ref{sec_tfocs}, on these positivity conditions. To classify their vertices according to locality, we define the maximum CHSH value of a behaviour $\mathbf C$ as
\begin{equation}\label{apmaxchshp}
\mathcal{I}^{\max}(\mathbf C)=\max_{\substack{\eta_{ij}\in\{-1,1\} \\ \prod_{i,j}\eta_{ij}=-1}} \sum_{i,j}\eta_{ij}C_{ij}.
\end{equation}
In the minimal Bell scenario, an NS behaviour is local if and only if $\mathcal{I}^{\max}(\mathbf C)\leq2$. Moreover, since each CHSH functional is linear in the correlation vector, the maximum attainable CHSH value over a constrained polytope is attained at one of its vertices.

%%%%%%%%%%%%%%%%%%%%%%%%%%%%%%%%%%%%%%%%%%%%%%%%%%%%%%%%%%%%%%%%%%%%%%%%%%%%%%%%%%%%%%%%%%%%%%%%%%%%%%%%%%%%%%%%%%%%%%%%%%%%%%%%%%%%%%%%%%%%%

\subsection{Extremal structure of the MR-NS polytope} \label{ap_subsec:mrnsp}

Imposing the MR constraint on the measurement pair $(1,1)$, the corresponding correlation vector takes the form (cf. Eq.~\ref{conscorset})
\begin{equation}\label{apbehsetmr}
\mathbf C_{\mathrm{MR-NS}}= \qty(0,m_2,0,n_2,0,C_{12},C_{21},C_{22}).
\end{equation}
Substituting Eq.~\eqref{apbehsetmr} into the positivity conditions in Eq.~\eqref{apnspc}, we obtain
\begin{equation}\label{apmrpos}
\abs{m_2}+\abs{C_{21}} \leq 1, \quad \abs{n_2}+\abs{C_{12}} \leq 1, \quad -1+\abs{m_2+n_2} \leq C_{22} \leq 1-\abs{m_2-n_2}.
\end{equation}
These inequalities define a five-dimensional polytope, denoted by $\mathcal P_5$. Its dimensionality follows from the existence of points satisfying all the above inequalities strictly in the five-dimensional space of free coordinates.

\emph{Vertex enumeration.--} For fixed marginal expectations $m_2$ and $n_2$, the admissible correlators are independently restricted to the following intervals
\begin{equation} \label{apboundabc}
    -1+\abs{n_2} \leq C_{21} \leq 1-\abs{n_2}, \quad -1+\abs{m_2} \leq C_{12} \leq 1-\abs{m_2}, \quad -1+\abs{m_2+n_2} \leq C_{22} \leq 1-\abs{m_2-n_2}.
\end{equation}
The marginal domain $(m_2,n_2)\in[-1,1]^2$ is partitioned into eight triangular regions by the lines 
\begin{equation}\label{trianreg}
    m_2=0, \quad n_2=0, \quad m_2=n_2, \quad m_2=-n_2.
\end{equation}
Within each region, the lower and upper bounds in Eq.~\eqref{apboundabc} are affine functions of $m_2$ and $n_2$. every admissible behaviour in such a region can be expressed as a convex combination of behaviours obtained by evaluating these endpoints at the vertices of the corresponding triangle. The union of the vertices of the eight triangular regions is $(m_2,n_2)\in \{-1,0,1\}^2$. 

Evaluating the admissible endpoints of $C_{ij}$ at these points yields four families of candidate vertices according to the values of the marginal expectations $m_2$ and $n_2$. When both marginals attain unit absolute value, positivity uniquely determines $C_{21}=C_{12}=0$ and $C_{22}=m_2n_2$. When only one marginal attains unit absolute value and the other vanishes, positivity fixes two of the remaining parameters to zero, whilst the third attains either of its extremal values. Finally, when both marginals vanish, the parameters $(C_{21},C_{12},C_{22})$ independently take their extremal values $\pm1$. To express these families compactly, we introduce the independent sign variables $\varepsilon_1,\varepsilon_2,\varepsilon_3\in\{-1,1\}$. The complete vertex enumeration is summarised in Table~\ref{tab_vmrp}, where the multiplicity of each family denotes the number of distinct vertices generated by the independent choices of these signs.
\begin{center}
\begin{table}[t]
\centering
\renewcommand{\arraystretch}{1.8}  % Increases vertical gap/height inside cells
\setlength{\tabcolsep}{14pt}       % Increases horizontal gap/width between columns
\begin{tabular}{ |c|c|c|c| } 
	\hline
\textbf{Family} & $(m_2,n_2,C_{21},C_{12},C_{22})$ & \textbf{Multiplicity}  &\textbf{Locality} \\
\hline\hline
I & $(\varepsilon_1,\varepsilon_2,0,0,\varepsilon_1\varepsilon_2)$ & $4$ & Local \\ \hline
II & $(\varepsilon_1,0,0,\varepsilon_2,0)$ & $4$ & Local \\ \hline
III & $(0,\varepsilon_1,0,\varepsilon_2,0)$ & $4$  & Local \\ \hline
IV & $(0,0,\varepsilon_1,\varepsilon_2,\varepsilon_3)$ & $8$ & Nonlocal \\ \hline
	\end{tabular}
    \caption{Vertices of the MR-NS polytope with MR imposed on $(1,1)$, expressed in the five free coordinates of the correlation vector. Here, $m_2$ and $n_2$ are given by Eq.~\eqref{defmnabmar}. The auxiliary signs $\varepsilon_1,\varepsilon_2,\varepsilon_3\in\{-1,1\}$ are independently chosen, and the multiplicity denotes the number of distinct vertices generated by these choices. Locality is determined by the maximum CHSH value over all equivalent CHSH functionals, yielding $\mathcal I_{\mathrm{MR-NS}}^{\max}=3$.}
\label{tab_vmrp}
\end{table}
\end{center}

\emph{Extremality.--} To establish that every candidate listed in Table~\ref{tab_vmrp} is a vertex, we examine the saturation of the positivity constraints. When a marginal expectation attains unit absolute value, it must retain the same value in every constituent behaviour of any convex decomposition. Similarly, saturation of $|C_{21}|=1$ or $|C_{12}|=1$ fixes both the respective correlator and its associated marginal expectation through Eq.~\eqref{apmrpos}. 

For Family I in Table~\ref{tab_vmrp}, the saturation of both marginal expectations uniquely determines the remaining three correlators. For Families II and III, saturation of one marginal expectation and one correlator uniquely determines all five free coordinates. Finally, for Family IV, the saturation of the three correlators, together with the positivity constraints, fixes both marginal expectations to zero. Thus, every candidate admits only a trivial convex decomposition within $\mathcal P_5$, establishing its extremality. The enumeration is therefore complete, yielding $N_{\mathrm{vert}}(\mathcal{MR}-\mathcal{NS})=4+4+4+8=20$.

Evaluating the maximum CHSH value at these vertices establishes that Families I-III are local, whereas every vertex of Family IV attains $\mathcal I^{\max}=3$. Hence, the MR-NS polytope comprises 12 local and 8 nonlocal vertices.

%%%%%%%%%%%%%%%%%%%%%%%%%%%%%%%%%%%%%%%%%%%%%%%%%%%%%%%%%%%%%%%%%%%%%%%%%%%%%%%%%%%%%%%%%%%%%%%%%%%%%%%%%%%%%%%%%%%%%%%%%%%%%%%%%%%%%%%%%%%%%%%%%%%%%%%%%%%%%%%%%%%%%%%%%%%%%%%%%%%%%%%%%%%%%%%%%%%%%%%%%%%%%

\subsection{Extremal structure of the K-NS polytope}

Imposing the K constraint on the measurement pair $(1,2)$, the correlation vector takes the form (cf. Eq.~\ref{conscorset})
\begin{equation}\label{apbehsetk}
\mathbf C_{\mathrm{K-NS}}= \qty(0,m_2,n_1,0,C_{11},C_{12},C_{21},C_{22})
\end{equation}
Substitution into Eq.~\eqref{apnspc} yields the corresponding positivity conditions as
\begin{equation}\label{apbehsetk1}
\abs{m_2}+\abs{C_{22}} \leq 1, \quad \abs{n_1}+\abs{C_{11}} \leq 1, \quad -1+\abs{m_2+n_1} \leq C_{21} \leq 1-\abs{m_2-n_1}.
\end{equation}
These conditions are identical to those defining $\mathcal P_5$ under the coordinate correspondence
\begin{equation}\label{corcorpm}
\qty(m_2,n_2,C_{12},C_{21},C_{22})_{\mathrm{MR-NS}}\ \longleftrightarrow
 \ \qty(m_2,n_1,C{11},C_{22},C_{21})_{\mathrm{K-NS}}.
\end{equation}
Thus, the MR-NS and K-NS polytopes are affinely isomorphic. In particular,
\begin{equation}
\dim\qty(\mathcal K-\mathcal{NS})=\dim(\mathcal{MR}-\mathcal{NS})=5, \quad \text{and } N_{\mathrm{vert}}(\mathcal K\text{-}\mathcal{NS})=20.
\end{equation}
The complete vertex enumeration follows directly from Table~\ref{tab_vmrp} through the above coordinate correspondence in Eq.~\ref{corcorpm}. However, the eight vertices corresponding to Family IV of the MR-NS polytope now separate into two families with distinct locality properties, as shown in Table~\ref{tab_vkp}.
\begin{center}
\begin{table}[t]
\centering
\renewcommand{\arraystretch}{1.8}  % Increases vertical gap/height inside cells
\setlength{\tabcolsep}{14pt}       % Increases horizontal gap/width between columns
\begin{tabular}{ |c|c|c|c| } 
	\hline
\textbf{Family} & $(m_2,n_1,C_{11},C_{21},C_{22})$ & \textbf{Multiplicity} & \textbf{Locality}  \\
\hline\hline
I & $(\varepsilon_1,\varepsilon_2,0,\varepsilon_1\varepsilon_2,0)$ & $4$ & Local \\ \hline
II & $(\varepsilon_1,0,\varepsilon_2,0,0)$ & $4$ & Local \\ \hline
III & $(0,\varepsilon_1,0,0,\varepsilon_2)$ & $4$ & Local \\ \hline
IVa & $(0,0,\varepsilon_1,\varepsilon_1\varepsilon_2,\varepsilon_2)$ & $4$ & Local \\ \hline
IVb & $(0,0,\varepsilon_1,-\varepsilon_1\varepsilon_2,\varepsilon_2)$ & $4$ & Nonlocal (PR) \\ \hline
	\end{tabular}
    \caption{Vertices of the K-NS polytope with K imposed on $(1,2)$, expressed in the five free coordinates of the correlation vector. Here, $m_2$ and $n_2$ are given by Eq.~\eqref{defmnabmar}. The auxiliary signs $\varepsilon_1,\varepsilon_2\in\{-1,1\}$ are independently chosen, and the multiplicity denotes the number of distinct vertices generated by these choices. Families IVa and IVb are distinguished by the product of their four joint correlators, which equals $+1$ and $-1$, respectively.}
\label{tab_vkp}
\end{table}
\end{center}
The vertices belonging to Families I-III satisfy all CHSH inequalities and are therefore local. The remaining eight vertices have vanishing marginal expectations and satisfy $|C_{ij}|=1$ for all $i,j$. Their locality classification is determined by the product of the four joint correlators, $\prod_{i,j=1}^{2}C_{ij}=C_{11}C_{21}C_{22}$, where we have used $C_{12}=1$. The four vertices with a positive product (Family IVa) attain $\mathcal I^{\max}=2$ and are local, whereas those with a negative product (Family IVb) are PR behaviours attaining $\mathcal I^{\max}_{\rm K-NS}=4$. Consequently, the K-NS polytope comprises 16 local and 4 nonlocal vertices. The affine isomorphism therefore preserves the intrinsic polytope geometry but not the locality classification of its vertices.

%%%%%%%%%%%%%%%%%%%%%%%%%%%%%%%%%%%%%%%%%%%%%%%%%%%%%%%%%%%%%%%%%%%%%%%%%%%%%%%%%%%%%%%%%%%%%%%%%%%%%%%%%%%%%%%%%%%%%%%%%%%%%%%%%%%%%%%%%%%%%%%%%%%%%%%%%%%%%%%%%%%%%%%%%%%%%%%

\subsection{Extremal structure of the MR-K-NS polytopes}

We now impose the MR and K constraints simultaneously (cf. Eq.~\ref{def_mrkns}). Up to input relabellings and interchange of the parties, two inequivalent configurations arise, distinguished by whether the randomness- and key-generation settings share a local measurement.

\paragraph{Shared local measurement setting.--} Imposing MR on $(1,1)$ and  K on $(1,2)$,  the correlation vector takes the form
\begin{equation}\label{apbehsetmrk}
\mathbf{C}_{\rm MR-K-NS}=(0,m_2,0,0,0,1,C_{21},C_{22}).
\end{equation}
The positivity conditions of Eq.~\eqref{apnspc} reduce to
\begin{equation}\label{apbehsetmrk1}
\abs{m_2}+\abs{C_{21}} \leq 1, \quad \abs{m_2}+\abs{C_{22}} \leq 1 \implies \abs{m_2}+\max\qty{\abs{C_{21}},\abs{C_{22}}} \leq 1.
\end{equation}
For a fixed value of $m_2$, the admissible region in the $(C_{21},C_{22})$-plane is the square, $(C_{21},C_{22}) \in [-(1-\abs{m_2}),1-\abs{m_2}]^2$. The square attains its maximum size at $m_2=0$ and contracts to a single point at $m_2=\pm1$. Equivalently, the constrained polytope is the convex hull of the square at $m_2=0$ and the two points $(m_2,C_{21},C_{22})=(\pm1,0,0)$. It therefore forms a three-dimensional square bipyramid with the six vertices listed in Table~\ref{tab_vmrkp}.
\begin{center}
\begin{table}[t]
\centering
\renewcommand{\arraystretch}{1.8}  % Increases vertical gap/height inside cells
\setlength{\tabcolsep}{14pt}       % Increases horizontal gap/width between columns
\begin{tabular}{ |c|c|c|c| } 
	\hline
\textbf{Family} & $(m_2,C_{21},C_{22})$ & \textbf{Multiplicity} & \textbf{Locality}  \\
\hline\hline
I & $(\varepsilon_1,0,0)$ & $2$ & Local \\ \hline
II & $(0,\varepsilon_1,\varepsilon_2)$ & $4$ & Nonlocal \\ \hline
	\end{tabular}
    \caption{Vertices of the MR-K-NS polytope with MR imposed on $(1,1)$ and K on $(1,2)$. The three free coordinates are given by Eq.~\eqref{defmnabmar}. The auxiliary signs $\varepsilon_1,\varepsilon_2\in\{-1,1\}$ are independently chosen. Family I comprises the two local apices of the bipyramid, whereas Family II comprises the four nonlocal vertices of its equatorial square. The vertices belonging to Family I attain $\mathcal I^{\max}=1$, whereas every vertex of Family II attains $\mathcal I^{\max}=3$.}
\label{tab_vmrkp}
\end{table}
\end{center}
$2$ vertices belonging to Family I are local, whereas the remaining $4$ vertices are nonlocal with $\mathcal I_{\mathrm{MR-K-NS}}^{\max}=3$. The same geometrical structure follows directly from $\mathcal P_5$ by imposing $n_2=0$ and $C_{12}=1$ in Eq.\eqref{apbehsetmr}, corresponding to the additional K constraint on the MR-NS polytope. 

\paragraph{Disjoint measurement settings.--} Imposing MR on $(1,1)$ and K on $(2,2)$, the correlation vector takes the form
\begin{equation}\label{apxonsmrkns2}
\mathbf{C}_{\rm MR-K-NS}=\qty(0,0,0,0,0,C_{12},C_{21},1).
\end{equation}
The positivity conditions of Eq.~\eqref{apnspc} reduce to $C_{12},C_{21}\in[-1,1]$. Hence, the constrained polytope forms a two-dimensional square with $4$ vertices, parametrised by $(C_{12},C_{21})=(\varepsilon_1,\varepsilon_2), \varepsilon_1,\varepsilon_2 \in \{-1,1\}$. For an arbitrary behaviour in this polytope, the maximum CHSH value is $\mathcal I_{\mathrm{MR-K-NS}}=1+|C_{12}|+|C_{21}|$. Hence, every vertex attains $I_{\mathrm{MR-K-NS}}^{\max}=3$ and is therefore supraquantum. 

Nevertheless, the polytope contains local behaviours, which are characterised by $|C_{12}|+|C_{21}|\leq1$. The local subset thus forms a square inscribed within the constrained NS polytope. Geometrically, the disjoint-setting polytope is affinely equivalent to the equatorial section $m_2=0$ of the square bipyramid obtained for the shared-setting configuration, although the two polytopes occupy distinct affine subspaces of the full NS correlation space.

The analytical vertex enumerations derived above were independently verified using polymake \cite{Joswig2000}. For this purpose, the constrained NS polytopes were constructed in probability space from the positivity $p(a,b|i,j)\geq0 \ \forall a,b,i,j$, normalisation $\sum_{a,b}p(a,b|i,j)=1 \ \forall i,j$ and the NS conditions $\sum_b p(a,b|i,1)=\sum_b p(a,b|i,2) \ \forall a,i$, $\sum_a p(a,b|1,j)=\sum_a p(a,b|2,j) \ \forall b,j$, together with the respective MR and K constraints. Their vertices were subsequently obtained from the corresponding equality and inequality representations and expressed in the correlation representation of Eq.~\eqref{genbehcor}. The computational implementation and complete vertex lists in both probability and correlation representations are provided in the accompanying repository \cite{riteshcode2026}.

%%%%%%%%%%%%%%%%%%%%%%%%%%%%%%%%%%%%%%%%%%%%%%%%%%%%%%%%%%%%%%%%%%%%%%%%%%%%%%%%%%%%%%%%%%%%%%%%%%%%%%%%%%%%%%%%%%%%%%%%%%%%%%%%%%%%%%%%%%%%%%%%%%%%%%%%%%%%%%%%%%%%%%%%%%%%%%%%%%%%%%%%%%%%%%%%%%%%%%%%%%%%%%%%%%%%%%%%%%%%%%%%%%%%%%%%%%%%%%%%%%%%%%%%%%%%%%%%%%%%%%%%%%%%%%%%%%%%%%%%%%%%%%%%%%%%%%%%%%%%%%%%%%%%%%%%%%%%%%%%%%%%%%%%%%%%%%%%%%%%%%%%%%%%%%

\section{Extremal structure of the constrained quantum behaviours}\label{ap_MR-Q-Ext}

We provide the detailed derivations of Theorem~\ref{thm_extmrk}, including the restrictions on the marginal expectations, the admissible parameter domains of the extremal families and their maximum CHSH values.

\subsection{Marginal constraints from quantum extremality}

Before imposing the MR and K constraints explicitly, we establish a structural property common to both extremal families. Consider a nonlocal extremal quantum behaviour satisfying $\langle A_i\rangle=\langle B_j\rangle=0$ for some measurement pair $(i,j)$, without imposing any restriction on the corresponding correlator $C_{ij}$. We show that quantum extremality necessarily forces the remaining marginal expectations to vanish. 

Under these conditions, the modified correlators reduce to
\begin{equation}\label{apmodcor}
\tilde C_{ij}^{s_i}=C_{ij}, \quad \tilde C_{i\bar j}^{s_i}=C_{i\bar j}+s_i\langle B_{\bar j}\rangle,\quad \tilde C_{\bar i j}^{s_{\bar i}} = \frac{C_{\bar i j}}{1+s_{\bar i}\langle A_{\bar i}\rangle},\quad \tilde C_{\bar i\bar j}^{s_{\bar i}} =\frac{C_{\bar i\bar j} +s_{\bar i}\langle B_{\bar j}\rangle}{1+s_{\bar i}\langle A_{\bar i}\rangle},\quad \bar i=3-i, \ \bar j=3-j.
\end{equation}
Substituting the modified correlators into the extremality relation in Eq.~\eqref{bextrel}, and evaluating for $s_{\bar i}=+1$ and the two choices $s_i=\pm1$, we obtain
\begin{equation}\label{apbextrel}
\begin{aligned}
    \eta_{ij}\sin^{-1} C_{ij} +\eta_{i\bar j}\sin^{-1}\widetilde C_{i\bar j}^{+1}+\eta_{\bar i j}\sin^{-1}\tilde C_{\bar i j}^{+1}+\eta_{\bar i\bar j}\sin^{-1}\widetilde C_{\bar i\bar j}^{+1}&=\pi, \\
    \eta_{ij}\sin^{-1} C_{ij}+\eta_{i\bar j}\sin^{-1}\widetilde C_{i\bar j}^{-1}+\eta_{\bar i j}\sin^{-1}\widetilde C_{\bar i j}^{+1}+\eta_{\bar i\bar j}\sin^{-1}\tilde C_{\bar i\bar j}^{+1}&=\pi.
\end{aligned}
\end{equation}
Subtracting these two equalities and using $\eta_{i\bar j}\in\{-1,1\}$, we obtain $\sin^{-1}\tilde C_{i\bar j}^{+1}=\sin^{-1}\tilde C_{i\bar j}^{-1}$. Since the principal branch of the arcsine function is injective on $[-1,1]$, this implies $\tilde C_{i\bar j}^{+1}=\tilde C_{i\bar j}^{-1}$. Substituting the corresponding expressions from Eq.~\eqref{apmodcor}, viz. $\tilde C_{i\bar j}^{+1}=\tilde C_{i\bar j}+\langle B_{\bar j}\rangle$, and $\tilde C_{i\bar j}^{-1}=\tilde C_{i\bar j}-\langle B_{\bar j}\rangle$, we obtain $\langle B_{\bar j}\rangle=0$. Thus, quantum extremality, together with the initial condition $\langle A_i\rangle=\langle B_j\rangle=0$ for some $(i,j)$, forces both of Bob's marginal expectations to vanish, independently of the value of $C_{ij}$.

Substituting $\langle B_{\bar j}\rangle=0$ into Eq.~\eqref{apmodcor}, the modified correlators associated with Alice's $\bar i$-th measurement simplify to
\begin{equation}\label{reducedExtremal}
    \tilde C_{\bar i k}^{s_{\bar i}}=\frac{C_{\bar i k}}{1+s_{\bar i}\expval{A_{\bar i}}} \ \ \forall k \in \{1,2\}, \ s_{\bar i}\in \{-1,1\} \implies \tilde C_{\bar i k}^{-1}=r \tilde C_{\bar i k}^{+1} \ \ \forall k \in \{1,2\}, \ \ r:=\frac{1+\expval{A_{\bar i}}}{1-\expval{A_{\bar i}}}.
\end{equation}
Note that $r>0$, since nonlocality requires $\abs{\langle A_{\bar i}\rangle}<1$. For notational convenience, we define
\begin{equation}
u:=\eta_{\bar i1}\widetilde C_{\bar i1}^{+1}, \quad v:=-\eta_{\bar i2}\widetilde C_{\bar i2}^{+1}.
\end{equation}
Evaluating the extremality relation for $s_{\bar i}=\pm1$, whilst keeping $s_i$ fixed, and subtracting the resulting equalities yields
\begin{equation}\label{apeqsin}
\sin^{-1} u-\sin^{-1} v=\sin^{-1}(ru)-\sin^{-1}(rv).
\end{equation}
To determine the admissible solutions of Eq.~\eqref{apeqsin}, we establish the following lemma.
\begin{Lemma}\label{frinjec}
For fixed $u,v\in[-1,1]$, with $u \neq v$, the function $f(r):=\sin^{-1}(ru)-\sin^{-1}(rv)$ is injective on its admissible domain $\mathcal D_{u,v}:={r>0:|ru|\leq1,\ |rv|\leq1}$.
\end{Lemma}

\begin{proof}

In the interior of $\mathcal D_{u,v}$
    \begin{equation}
   f'(r)= \dv{f(r)}{r} = \frac{u}{\sqrt{1-r^2u^2}}-\frac{v}{\sqrt{1-r^2v^2}}.
    \end{equation}
Suppose that $f'(r)=0$ for some admissible value of $r$ in the interior of $\mathcal D_{u,v}$. Then
    \begin{equation}
  \frac{u}{\sqrt{1-r^2 u^2}}= \frac{v}{\sqrt{1-r^2 v^2}} \implies u =\pm v.     
    \end{equation}
However, since both denominators in the original equality are strictly positive, $u$ and $v$ must have the same sign. Hence, $u=v$, contradicting the premise of the lemma (since $u=v$ in Eq.~\eqref{reducedExtremal} would reduce to $\sin^{-1}x=\pi$, impossible for $x\in[-1,1]$).

Thus, $f'(r)\neq0$ throughout the interior of $\mathcal D_{u,v}$. Since $f'(r)$ is continuous on this connected interval, its sign cannot change. Hence, $f(r)$ is strictly monotonic in the interior of its admissible domain and, by continuity at the admissible endpoint, injective on $\mathcal D_{u,v}$. 
\end{proof}

Now, Eq~\eqref{apeqsin} can now be expressed as $f(r)=f(1)$. Since the modified correlators have absolute values not exceeding unity, both $r$ and $1$ belong to $\mathcal D_{u,v}$. By Lemma~\ref{frinjec}, this equality requires $r=1$, which, together with Eq.~\eqref{reducedExtremal}, yields $\langle A_{\bar i}\rangle=0$. We therefore establish that, for a nonlocal extremal quantum behaviour,
\begin{equation}\label{struimpextq}
\vec P\in\operatorname{Ext}(\mathcal Q)\setminus\mathcal L, \qquad \langle A_i\rangle=\langle B_j\rangle=0 \ \text{for some }(i,j) \implies \langle A_k\rangle=\langle B_l\rangle=0 \ \ \forall k,l\in\{1,2\}.
\end{equation}
Since both the MR and K constraints satisfy the premise of this implication, all marginal expectations necessarily vanish for every behaviour belonging to $\mathcal E_{\mathrm{MR}}^{\mathcal Q}\cup\mathcal E_{\mathrm K}^{\mathcal Q}$, completing the first part of Theorem 2.

%%%%%%%%%%%%%%%%%%%%%%%%%%%%%%%%%%%%%%%%%%%%%%%%%%%%%%%%%%%%%%%%%%%%%%%%%%%%%%%%%%%%%%%%%%%%%%%%%%%%%%%%%%%%%%%%%%%%%%%%%%%%%%%%%%%%%%%%%%%%%%%%%%%%%%%%%%%%%%%%%%%%%%%%%%%%%%%%%%%%%%%%%%%%%%%%%%%%%%%%%

\subsection{Characterisation of the extremal MR-Q family: proof of Theorem~\ref{thm_extmrk} (i)}

We impose the MR constraint on the measurement pair $(1,1)$. Since all marginal expectations vanish, the modified correlators coincide with the ordinary correlators. Up to outcome relabellings preserving the MR constraint and introducing $x:=C_{12}$, $y:=C_{21}$ and $z:=C_{22}$, the extremality condition can be written as (cf. Eq.~\ref{apbextrel})
\begin{equation}\label{xyRedExtr}
   \sin^{-1}z =  \sin^{-1} x + \sin^{-1}y-\pi, \quad x,y,z \in [-1,1].
\end{equation}
Because $x,y,z\in[-1,1]$, the above relation implies $z\leq 0$. Moreover, since $\sin^{-1}z\geq-\pi/2$, we find $\sin^{-1}x+\sin^{-1}y\geq\frac{\pi}{2}$, which requires $x,y \geq 0$. Taking the $\sine$ of Eq.~\eqref{xyRedExtr} yields
\begin{equation}\label{xyExtremCond1}
    \begin{aligned}
        \sin(\sin^{-1}z) =  \sin(\sin^{-1} x + \sin^{-1}y-\pi) \implies z &= -\sin(\sin^{-1} x + \sin^{-1}y)\\
        &= -\sin(\sin^{-1}x)\cos(\sin^{-1}y)-\sin(\sin^{-1}y)\cos(\sin^{-1}x)\\
        &= -x\sqrt{1-y^2}-y\sqrt{1-x^2},
    \end{aligned}
\end{equation}
where we have used expansion of $\sin(x+y)$ in third line and $\cos x = \sqrt{1-\sin^2 x}$ in last line for simplification. Similarly, the $\cos$ of Eq.~\eqref{xyRedExtr} gives
\begin{equation}
    \cos(\sin^{-1}z) = -\sqrt{1-x^2}\sqrt{1-y^2}+xy.
\end{equation}
Since $z\leq0$, the left-hand side is non-negative, i.e. $\cos(\sin^{-1}z) \geq 0$, which requires 
\begin{equation}
    xy\geq\sqrt{1-x^2}\sqrt{1-y^2} \implies x^2+y^2\geq 1.
\end{equation}
We therefore obtain the complete parametrisation of extremal MR-Q extremal behaviours given by 
\begin{equation}\label{mrq_ext_fam_apx}
    \mathbf C=\qty(0,x,y,-x\sqrt{1-y^2}-y\sqrt{1-x^2}), \ \ \text{with }  x^2+y^2\geq 1, \ \ \text{and }  x,y\in [0,1],
\end{equation}
which is Eq.~\eqref{mrkallparammr} in the main text.

To establish quantum realisability and determine the nonlocal parameter domain, it is convenient to express Eq.~\eqref{mrq_ext_fam_apx} in terms of the relative measurement angles introduced in Sec.~\ref{sec_grqcmrpk} of the main text. For the maximally entangled state $\ket{\phi^+}$, the correlator vector is 
\begin{equation}\label{cvme}
\mathbf C = \qty(\cos\delta_1,\cos\delta_2,\cos\delta_3,\cos(\delta_2+\delta_3-\delta_1)).
\end{equation}
The MR constraint requires $\cos\delta_1=0$, giving $\delta_1=\pi/2$ or $3\pi/2$, modulo $2\pi$. These two branches are related by simultaneous reflection of the measurement directions, $(\delta_1,\delta_2,\delta_3)\mapsto(-\delta_1,-\delta_2,-\delta_3)$, which leaves all correlators invariant. We therefore choose the representative branch $\delta_1=3\pi/2$. Setting $x=\cos\delta_2$ and $y=\cos\delta_3$, with $\delta_2,\delta_3\in[0,\pi/2]$, Eq.~\eqref{mrq_ext_fam_apx} gives
\begin{equation}\label{mrq_ext_fam_apx1}
    \mathbf C=\qty(0,\cos\delta_2,\cos\delta_3,-\sin(\delta_2+\delta_3)); \quad \cos^2\delta_2+\cos^2\delta_3\geq1 \implies \delta_2+\delta_3\leq\frac{\pi}{2}.
\end{equation}
Consequently, the corresponding angular domain is
\begin{equation}\label{angdommr}
    \delta_1=\frac{3\pi}{2},\qquad \delta_2,\delta_3\geq0,\qquad \delta_2+\delta_3\leq\frac{\pi}{2}.
\end{equation}
Every behaviour in this domain admits an explicit maximally entangled two-qubit realisation, given by the observables in Sec.~\ref{sec_grqcmrpk}. It therefore remains to exclude the local behaviours. For the family in Eq.~\eqref{mrq_ext_fam_apx1}, the value of the CHSH functional is
\begin{equation}\label{chshvalqmr}
\mathcal I_{\mathrm{MR-Q}} = \cos\delta_2+\cos\delta_3+\sin(\delta_2+\delta_3).
\end{equation}
The points $(\delta_2,\delta_3)=(0,0)$, $(\pi/2,0)$, and $(0,\pi/2)$ saturate the local CHSH bound. These points correspond to $(x,y)=(1,1)$, $(0,1)$ and $(1,0)$, respectively, and are excluded from the extremal family. For all remaining points, the explicit quantum realisation, nonlocality and saturation of Eq.~\eqref{bextrel} establish extremality in $\mathcal Q$. Thus, Eq.~\eqref{mrq_ext_fam_apx}, together with the stated parameter restrictions, completely characterises $\mathcal E_{\mathrm{MR}}^{\mathcal Q}$ up to relabellings.

Furthermore, applying Jensen's inequality to Eq.~\eqref{chshvalqmr} and writing $\delta_4:=\frac{\pi}{2}-\delta_2-\delta_3$, gives
\begin{equation}\label{chshvalqmr1}
  \mathcal I_{\mathrm{MR-Q}} \leq 3 \cos\qty(\frac{\delta_2+\delta_3\delta_4}{3}) = \frac{3\sqrt3}{2}.
\end{equation}
with equality if and only if $\delta_2=\delta_3=\delta_4=\pi/6$, as claimed in Theorem~\ref{thm_extmrk} (i). This maximum is consistent with the maximal-randomness certification bound established in \cite{Wooltorton2022}.

%%%%%%%%%%%%%%%%%%%%%%%%%%%%%%%%%%%%%%%%%%%%%%%%%%%%%%%%%%%%%%%%%%%%%%%%%%%%%%%%%%%%%%%%%%%%%%%%%%%%%%%%%%%%%%%%%%%%%%%%%%%%%%%%%%%%%%%%%%%%%%%%%%%%%%%%%%%%%%%%%%%%%%%%%%%%%%%%%%%%%%%%%%%%%%%%%%%%%%%%%

\subsection{Characterisation of the extremal K-Q family: proof of Theorem~\ref{thm_extmrk} (ii)} \label{ap_sK-Q-Ext}

We next impose the K constraint on the measurement pair $(1,2)$, i.e. $\langle A_1\rangle=\langle B_2\rangle=0, C_{12}=1$. By Eq.~\eqref{struimpextq}, all marginal expectations vanish. Consequently, the extremality condition again reduces to saturation of an ordinary arcsine relation.

Since $C_{12}=1$, the coefficient of $\arcsin C_{12}$ in the saturated relation must be positive for a nonlocal behaviour. Otherwise, saturation would require all the remaining signed arcsine terms to equal $\pi/2$, yielding a local behaviour. The remaining signs can be brought to the representative CHSH configuration by outcome relabellings preserving $C_{12}=1$. Introducing $x:=C_{11}$, $y:=C_{21}$ and $z:=C_{22}$, we thus obtain
\begin{equation}
  \sin^{-1}z = \sin^{-1} x + \sin^{-1}y - \frac{\pi}{2}, \ x,y,z \in [-1,1].
\end{equation}
Taking the $\cos$ of both sides and using $\cos{\sin^{-1}x}=\sqrt{1-x^2}$, gives
\begin{equation}\label{ap_k_imp}
z = xy-\sqrt{(1-x^2)(1-y^2)}.
\end{equation}
The principal-branch restriction additionally requires $\arcsin x+\arcsin y\geq0$ or, equivalently, $x+y\geq0$. Therefore, the complete extremal K-Q extremal family is given by
\begin{equation}\label{k_ext_fam_apx}
 \mathbf C=\qty(x,1,y,xy-\sqrt{(1-x^2)(1-y^2)}), \quad x+y\geq0,
\end{equation}
which is Eq.~\eqref{mrkallparamk} in the main-text.

Comparing Eq.~\eqref{k_ext_fam_apx} with Eq.~\eqref{cvme}, the perfect-correlation constraint requires $\delta_2=0$, modulo $2\pi$. Hence, $ \mathbf C=\qty(\cos\delta_1,1,\cos\delta_3,\cos(\delta_3-\delta_1))$. Consistency with Eq.~\eqref{ap_k_imp} requires $\sin\delta_1\sin\delta_3 =-|\sin\delta_1||\sin\delta_3|$. The two relative angles therefore have opposite signs whenever neither sine function vanishes. Since simultaneous reflection leaves the correlators invariant, we choose $\delta_1\in[0,\pi]$ and $\delta_3\in[-\pi,0]$. Within this domain, the principal-branch restriction $x+y\geq0$ is equivalent to $\delta_1-\delta_3\leq\pi$.

For the family in Eq.~\eqref{k_ext_fam_apx}, the value of the CHSH functional is
\begin{equation}
\mathcal I_{\mathrm{K-Q}}=1+x+y-xy+\sqrt{(1-x^2)(1-y^2)}.
\end{equation}
Therefore, nonlocality $(\mathcal I_{\mathrm{K-Q}}>2)$ requires 
\begin{equation}
\sqrt{1-x^2}\sqrt{1-y^2} >(1-x)(1-y), \quad x,y\in[-1,1] \implies x,y\neq 1.
\end{equation}
squaring both sides and dividing by the strictly positive factor $(1-x)(1-y)$ gives $ x+y >0$. Therefore, the complete nonlocal angular domain is
\begin{equation}\label{cangdomk}
\delta_2=0,\qquad 0<\delta_1<\pi,\qquad \delta_1-\pi<\delta_3<0.
\end{equation}
Every behaviour in this domain is quantum-realisable through Eq.~\eqref{cvme}, nonlocal and satisfies the extremality criterion in Eq.~\eqref{bextrel}. Accordingly, Eq.~\eqref{k_ext_fam_apx}, with $x,y\in(-1,1)$ and $x+y>0$, completely characterises $\mathcal E_{\mathrm K}^{\mathcal Q}$ up to relabellings.

To determine the maximum CHSH value, we write $d_{\pm}:=(\delta_1\pm \delta_3)$ and obtain  
\begin{equation}
\mathcal I_{\mathrm{K-Q}}=1+2\cos d_{-}\cos d_{+}-\cos(2d_{-}) \leq 1+2\cos d_{-}-\cos(2d_{-})=\frac52-2\qty(\cos d_{-}-\frac12)^2 \leq \frac52.   
\end{equation}
Equality holds if and only if $d_{+}=0$ and $d_{-}=\pi/3$, corresponding to $(\delta_1,\delta_3)=(\pi/3,-\pi/3)$, as claimed in Theorem~\ref{thm_extmrk} (ii) . This value agrees with the perfect-key construction established in \cite{Wooltorton2024}.

%%%%%%%%%%%%%%%%%%%%%%%%%%%%%%%%%%%%%%%%%%%%%%%%%%%%%%%%%%%%%%%%%%%%%%%%%%%%%%%%%%%%%%%%%%%%%%%%%%%%%%%%%%%%%%%%%%%%%%%%%%%%%%%%%%%%%%%%%%%%%%%%%%%%%%%%%%%%%%%%%%%%%%%%%%%%%%%%%%%%%%%%%%%%%%%%%%%%%%%%%%%%%%%%%%%%%%%%%%%%%%

\subsection{Characterisation of the extremal MR-K-Q family: proof of Theorem~\ref{thm_extmrk} (iii)} \label{ap_sMR-K-Q-Ext}

We finally impose the MR and K constraints simultaneously. As in the NS analysis, two inequivalent configurations arise, depending on whether the randomness- and key-generation measurement pairs share a common local measurement setting.

\paragraph{Shared local measurement setting.--} We impose the MR constraint on $(1,1)$ and the K constraint on $(1,2)$. The corresponding extremal family follows directly from Eq.~\eqref{mrq_ext_fam_apx} by fixing $x=1$, or equivalently from Eq.~\eqref{mrq_ext_fam_apx1} by fixing $x=0$. Thus,
\begin{equation}
    \mathbf C=\qty(0,1,y,-\sqrt{1-y^2}), \quad y\in(0,1),
\end{equation}
which is Eq.~\eqref{mrkallparammrk} in the main-text.

In the angular representation of the MR family, this corresponds to fixing $\delta_2=0$, giving
\begin{equation}
\delta_1=\frac{3\pi}{2},\qquad \delta_2=0,\qquad 0<\delta_3<\frac{\pi}{2}.
\end{equation}
Equivalently, in the angular representation of the K family $\delta_1=\pi/2$, $\delta_2=0$ and $-\pi/2<\delta_3<0$. These two parametrisations are related by reflection and reproduce the same family of behaviours. The corresponding CHSH value is
\begin{equation}
\mathcal I_{\mathrm{MR-K-Q}} = 1 + y + \sqrt{1-y^2} \leq 1+\sqrt{2} \ \ (\text{using the Cauchy-Schwarz inequality}),
\end{equation}
with equality if and only if $y=1/\sqrt{2}$ as claimed in Theorem~\ref{thm_extmrk} (iii). The endpoints $y=0$ and $y=1$ saturate the local CHSH bound and are therefore excluded from $\mathcal E_{\mathrm{MR-K}}^{\mathcal Q}$.

\paragraph{Disjoint measurement settings.--} We next impose the MR constraint on $(1,1)$ and the K constraint on $(2,2)$. The corresponding extremal behaviours have vanishing marginal expectations and satisfy $C_{11}=0$ and $C_{22}=1$. Up to relabellings preserving these constraints, the extremality condition becomes $\arcsin C_{12}+\arcsin C_{21}=\pi/2$. Therefore, the complete nonlocal extremal family is given by
\begin{equation}\label{extfamqmrk2}
\mathbf C= \qty(0,y,\sqrt{1-y^2},1), \qquad y\in(0,1).
\end{equation}
A representative angular realisation is obtained by choosing 
\begin{equation}
\delta_1=\frac{\pi}{2},\qquad \delta_2,\delta_3\in(0,\pi/2),\qquad \delta_2+\delta_3=\frac{\pi}{2}.
\end{equation}
Substitution into Eq.~\eqref{cvme} reproduces Eq.~\eqref{extfamqmrk2}, thereby establishing its quantum realisability. For this family, the equivalent CHSH functional
\begin{equation}
\mathcal I'_{\mathrm{MR-K-Q}}=-C_{11}+C_{12}+C_{21}+C_{22}=1+y+\sqrt{1-y^2} \leq 1+\sqrt2.
\end{equation}
Equality holds if and only if $y=1/\sqrt{2}$, as claimed in Theorem~\ref{thm_extmrk} (iii).  Although the two configurations are inequivalent under relabellings preserving their respective measurement-pair structures, their extremal families admit the same maximum CHSH value.

%%%%%%%%%%%%%%%%%%%%%%%%%%%%%%%%%%%%%%%%%%%%%%%%%%%%%%%%%%%%%%%%%%%%%%%%%%%%%%%%%%%%%%%%%%%%%%%%%%%%%%%%%%%%%%%%%%%%%%%%%%%%%%%%%%%%%%%%%%%%%%%%%%%%%%%%%%%%%%%%%%%%%%%%%%%%%%%%%%%%%%%%%%%%%%%%%%%%%%%%%%%%%%%%%%%%%%%%%%

\section{Construction and certification of the dual faces of constrained extremal behaviours (derivation of Eq.~\eqref{dualfmrex} and Theorems~\ref{thm_mrdzo} and \ref{thm_nrbfallmr})} \label{ap_MR_dualan}

We provide the detailed construction of the dual faces associated with extremal quantum behaviours satisfying the MR, K and MR-K constraints. We first develop a common variational framework for deriving the necessary optimality conditions at a prescribed target realisation, thereby determining the affine space of candidate Bell functionals. We then apply this framework to the individual constrained extremal families, establishing the global quantum validity of the candidate functionals, characterising the geometry of the associated dual faces, and identifying the conditions under which a supporting Bell functional uniquely identifies the target behaviour.

\subsection{General framework for constructing dual faces}\label{ap_ss_gfcdf}

In the minimal Bell scenario, a general Bell functional is specified by eight real coefficients, $\vec{\mathcal S}=(s_1,\ldots,s_8)$, and can be represented as a formal noncommutative polynomial \cite{Barizien2024,Barizien2024q}, as given in Eq.~\eqref{bellop}, where the algebraic variables satisfy 
\begin{equation}\label{obsconddsat}
A_i^\dagger=A_i, \quad B_j^\dagger=B_j, \quad A_i^2=B_j^2=\openone \quad \text{and} \quad [A_i,B_j]=0. 
\end{equation}
For a physical realisation, the polynomial $\mathcal S$ is represented by the Hermitian Bell operator $\widehat{\mathcal S}$, whose expectation value reproduces the Bell value associated with the corresponding behaviour, and the optimal bound over a correlation set $\mathcal C$ is defined as
\begin{equation}\label{apbelelxpopt}
\beta_{\mathcal C}=\expval{\widehat{\mathcal S}}_{\mathcal C} =\Tr[\rho\widehat{\mathcal S}] =\vec{\mathcal S}\cdot\vec P, \qquad \beta_{\mathcal C}^{\mathrm{opt}}(\vec{\mathcal S}):= \max_{\vec P\in\mathcal C} \vec{\mathcal S}\cdot\vec P.
\end{equation}
Recall that the dual dual quantum set and the dual face associated with a fixed extremal quantum behaviour $\vec P^\star$ are defined in Eqs.~\eqref{dualq} and \eqref{dualfacedef}. The construction of this dual face involves two principal steps. First, we impose necessary optimality conditions at the target realisation to constrain the Bell coefficients. Secondly, we determine the admissible region of the remaining free parameters by imposing global quantum optimality. The resulting region characterises the complete dual face.

\paragraph*{Necessary optimality conditions at the target realisation.--}

Consider a target quantum behaviour $\vec P^\star$ realised by a pure state $\ket{\psi^\star}$ and local observables $\{A_i^\star,B_j^\star\}$. Suppose that $\vec{\mathcal S}\in\mathcal D(\vec P^\star)$. Since the optimal quantum bound is unity and is attained by the target realisation,
\begin{equation}
\widehat{\mathcal S}^{\star}\preceq\openone, \qquad
\ev{\widehat{\mathcal S}^{\star}}{\psi^\star}=1.
\end{equation}
Since the target realisation attains the global quantum bound of unity, and the Bell operator $\widehat{\mathcal{S}}$ is Hermitian, its largest eigenvalue to be at most one, implying that the target state attains this eigenvalue. Hence, $\widehat{\mathcal S}^{\star}\ket{\psi^\star}=\ket{\psi^\star}$, which imposes a set of linear constraints on the Bell coefficients. For subsequent calculations, it is convenient to decompose the Bell functional into its marginal and
marginal-free contributions,
\begin{equation}\label{genbelfunc}
 \widehat{\mathcal S}=\widehat{\mathcal S}_m+\widehat{\mathcal S}_f; \qquad \widehat{\mathcal S}_m:=s_1 A_1+s_2 A_2+s_3 B_1+s_4 B_2, \quad \widehat{\mathcal S}_f:=s_5 A_1B_1 + s_6 A_1B_2+s_7A_2B_1+s_8A_2B_2.   
\end{equation}
In addition to the eigenvalue condition, global optimality requires stationarity of the Bell value under infinitesimal variations of the state and measurement parameters at the target realisation. Recall that, for the purpose of optimising Bell functionals in the minimal scenario, nontrivial two-qubit
realisations can be represented using real pure states and planar projective observables \cite{Masanes2006,Barizien2025}. Such a realisation can be parametrised by the state and observables
\begin{equation}\label{gensobs}
\ket{\psi_{\theta}}=\cos\theta\ket{00}+\sin\theta\ket{11}; \quad A_i=M(\alpha_i), \quad B_j=M(\beta_j); \qquad M(\varphi):=\cos\varphi \sigma_x+\sin\varphi \sigma_z.
\end{equation}
The corresponding marginal expectations and joint correlators are
\begin{equation}\label{corgen}
\langle A_i\rangle =\cos(2\theta)\sin\alpha_i, \quad \langle B_j\rangle = \cos(2\theta)\sin\beta_j, \quad C_{ij} =\sin\alpha_i\sin\beta_j +\sin(2\theta)\cos\alpha_i\cos\beta_j.
\end{equation}
The Bell value is therefore a function of the five realisation parameters $\mathcal{S}=\mathcal{S}(\theta,\alpha_1,\alpha_2,\beta_1,\beta_2)$. Allowing these parameters to vary smoothly around the target realisation, a necessary condition for global optimality is
\begin{equation}\label{ncgpb}
\left.\frac{\partial\mathcal S}{\partial\theta}\right|_\star=\left.\frac{\partial\mathcal S}{\partial\alpha_i}\right|_\star =\left.\frac{\partial\mathcal S}{\partial\beta_j}\right|_\star=0 \ \ \forall i,j \in \{1,2\}.
\end{equation}
Together, $\widehat{\mathcal S}^{\star}\ket{\psi^\star}=\ket{\psi^\star}$ and \eqref{ncgpb} provide the necessary eigenvalue and first-order stationarity conditions. Since these conditions are linear in the Bell coefficients, their solutions define an affine space containing the associated dual face.

\paragraph*{Specialisation to maximally entangled two-qubit realisations.--} The constrained nonlocal extremal families characterised in the main text admit realisations using the maximally entangled state $\ket{\phi^+}$ and planar local observables. For such realisations, the necessary optimality conditions admit further simplifications, which we establish below independently of the particular cryptographic constraint.

Using the maximally entangled state identity $(X\otimes\openone)\ket{\phi^+}=(\openone\otimes X^T)\ket{\phi^+}$, and noting that the target observables are real and symmetric, the actions of the marginal and amrginal-free contributions on the target state can be expressed as
\begin{equation}\label{mfacobsq}
\begin{aligned}
    \widehat{\mathcal S}_m^\star \ket{\phi^+}&=\qty[\qty(s_1 A_1^\star+s_2 A_2^\star+s_3 B_1^\star+s_4 B_2^\star)\otimes\openone]\ket{\phi^+}, \\ \widehat{\mathcal S}_f^\star \ket{\phi^+}&=\qty[\qty(s_5 A_1^\star B_1^\star+s_6 A_1^\star B_2^\star+s_7 A_2^\star B_1^\star+s_8 A_2^\star B_2^\star)\otimes\openone]\ket{\phi^+},
\end{aligned}
\end{equation}
where the observables appearing on the right-hand sides denote their single-qubit matrix representations. Since every planar observable belongs to the real linear span of $\sigma_x$ and $\sigma_z$, whereas the product of two planar observables belongs to the real linear span of $\openone$ and $\iota\sigma_y$, we have
\begin{equation}\label{mfacobsq1}
 \widehat{\mathcal S}_m^\star \ket{\phi^+} \in \operatorname{span}\qty{\qty(\sigma_x\otimes\openone)\ket{\phi^+},\qty
(\sigma_z\otimes\openone)\ket{\phi^+}}, \qquad   \widehat{\mathcal S}_f^\star \ket{\phi^+} \in \operatorname{span}\qty{\ket{\phi^+}, \qty(\iota \sigma_y\otimes\openone)\ket{\phi^+}}. 
\end{equation}
These subspaces are mutually orthogonal owing to the Hilbert-Schmidt orthogonality of the Pauli matrices and the identity $\langle \phi^+|(X^\dagger Y\otimes \openone)|\phi^+\rangle=\Tr[X^\dagger Y]/2$. Since the target state belongs entirely to the second subspace, the eigenvalue condition $\widehat{\mathcal S}^{\star}\ket{\phi^+}=\ket{\phi^+}$ requires 
\begin{equation}\label{twoconds}
 \text(i) \ \  \widehat{\mathcal S}^{\star}_m\ket{\phi^+}=0; \qquad (ii) \ \ \widehat{\mathcal S}^{\star}\ket{\phi^+}_f=\ket{\phi^+}.
\end{equation}
Thus, the eigenvalue conditions governing the marginal and correlator coefficients can be treated independently.

Using the full Schmidt rank of $|\phi^+\rangle$, the condition~(i) in Eq.~\eqref{twoconds} is equivalent to
\begin{equation}\label{siastar1}
    s_1 A_1^\star+s_2 A_2^\star+s_3 B_1^\star+s_4 B_2^\star=0.
\end{equation}
Comparing the coefficients of $\sigma_x$ and $\sigma_z$ yields
\begin{equation}\label{siastar2}
s_1\cos\alpha_1^\star+s_2\cos\alpha_2^\star+s_3\cos\beta_1^\star +s_4\cos\beta_2^\star=0,\quad s_1\sin\alpha_1^\star +s_2\sin\alpha_2^\star +s_3\sin\beta_1^\star +s_4\sin\beta_2^\star=0.
\end{equation}
These relations constrain the marginal coefficients independently of the correlator coefficients. To analyse the  condition (ii) in Eq.~\eqref{twoconds}, recall that the planar observables satisfy 
\begin{equation}
M(\alpha)M(\beta) = \cos(\beta-\alpha)\openone -\iota \sin(\beta-\alpha)\sigma_y; \qquad \delta_1=\beta_1-\alpha_1, \ \ \delta_2=\beta_2-\alpha_1, \ \  \delta_3=\beta_1-\alpha_2, \ \  \text{such that } \beta_2-\alpha_2=\delta_2+\delta_3-\delta_1.
\end{equation}
Subsequently, the correlator eigenvalue condition gives
\begin{equation}\label{corcondsf}
\begin{aligned}
s_5\cos\delta_1+s_6\cos\delta_2+s_7\cos\delta_3+s_8\cos(\delta_2+\delta_3-\delta_1)&=1, \\
    s_5\sin\delta_1+s_6\sin\delta_2 +s_7\sin\delta_3 +s_8\sin(\delta_2+\delta_3-\delta_1)&=0,
\end{aligned}
\end{equation}
where the relative angles are evaluated at the target realisation $\vec P^\star$.

We next examine the stationarity conditions in Eq.~\eqref{ncgpb}. At $\theta=\pi/4$, all marginal expectations vanish independently of the measurement directions. Consequently, the Bell value reduces to
\begin{equation}\label{bvrdt}
\mathcal S=s_5\cos\delta_1+s_6\cos\delta_2 +s_7\cos\delta_3 +s_8\cos(\delta_2+\delta_3-\delta_1).
\end{equation}
Since this expression depends only on three independent relative measurement angles, the four measurement-angle stationarity conditions reduce to $\partial \mathcal{S}/\partial\delta_k=0, \ \forall k\in\{1,2,3\}$. Evaluating these derivatives gives
\begin{equation}\label{anocond}
s_5\sin\delta_1=s_8\sin(\delta_2+\delta_3-\delta_1),\quad s_6\sin\delta_2=-s_8\sin(\delta_2+\delta_3-\delta_1),\quad s_7\sin\delta_3 =-s_8\sin(\delta_2+\delta_3-\delta_1).
\end{equation}
These stationarity relations automatically imply the second equation in Eq.~\eqref{corcondsf}, whilst the first equation provides the normalisation condition.

Finally, stationarity with respect to the Schmidt parameter gives
\begin{equation}
\left.
\frac{\partial\mathcal S}{\partial\theta}
\right|_\star =-2\qty(s_1\sin\alpha_1^\star+s_2\sin\alpha_2^\star +s_3\sin\beta_1^\star+s_4\sin\beta_2^\star).
\end{equation}
The expression within the parentheses vanishes by Eq.~\eqref{siastar2}. Thus, stationarity with respect to the Schmidt parameter introduces no additional independent constraint.

Thus, for a maximally entangled state and planar observables, the necessary eigenvalue and first-order stationarity conditions are fully captured by Eqs.~\eqref{siastar2} and \eqref{anocond} and the normalisation condition in Eq.~\eqref{corcondsf}. These relations provide a common framework for constructing candidate Bell functionals associated with the MR, K and MR-K extremal families. Their solutions determine the corresponding affine spaces, within which global quantum optimality must subsequently be established.

%%%%%%%%%%%%%%%%%%%%%%%%%%%%%%%%%%%%%%%%%%%%%%%%%%%%%%%%%%%%%%%%%%%%%%%%%%%%%%%%%%%%%%%%%%%%%%%%%%%%%%%%%%%%%%%%%%%%%%%%%%%%%%%%%%%%%%%%%%%%%%%%%%%%%%%%%%%%%%%%%%%%%%%%%%%%%%%%%%%%%%%%%%%%%%%%%%%%%%%%%%%%%%%%%%%%%%%%%%

\subsection{Dual faces of exposed extremal MR quantum behaviours: detailed derivation of Eq.~\eqref{dualfmrex} of the main-text} \label{ap_subsec_bellfmr}

We consider the exposed members of $\mathcal E_{\mathrm{MR}}^{\mathcal Q}$, corresponding to the interior of the triangular angular domain given by Eq.~\eqref{angdommr}. The target behaviour is given by Eq.~\eqref{mrq_ext_fam_apx1}. Recall (Sec.~\ref{sec_grqcmrpk}) that these behaviours admit a quantum realisation comprising the maximally entangled state $\ket{\phi^+}$ and local observables (cf. Eq.~\ref{finconqumrk0})
\begin{equation}\label{apfinconqumrk0}
A_1^\star=\sigma_x, \quad A_2^\star=M\qty(\frac{3\pi}{2}-\delta_3)=-\sin\delta_3\sigma_x-\cos\delta_3\sigma_z, \quad B_1^\star = M\qty(\frac{3\pi}{2})=-\sigma_z, \quad B_2^\star=M(\delta_2)=\cos \delta_2\sigma_x+\sin \delta_2\sigma_z,
\end{equation}
Substituting these observables into Eq.~\eqref{siastar2} yields
\begin{equation}\label{siastar}
s_1-s_2\sin\delta_3+s_4\cos\delta_2=0,\quad -s_2\cos\delta_3-s_3 + s_4 \sin\delta_2 = 0.
\end{equation}
Solving these equations, we obtain
\begin{equation}\label{coeffchremrqbellf0}
    s_3 = -s_1 \tan{\delta_2} - s_2 \sec{\delta_2} \cos{(\delta_2+\delta_3)}, \qquad s_4 = -\sec{\delta_2}\qty(s_1 - s_2 \sin{\delta_3}).
\end{equation}
Thus, Bob's marginal coefficients are completely determined by Alice's marginal coefficients.

Similarly, substituting $\delta_1=3\pi/2$ into the general measurement-angle stationarity conditions in Eq.~\eqref{anocond} gives
\begin{equation}
 s_5=s_6 \sin\delta_2=s_7\sin\delta_3=-s_8\cos(\delta_2+\delta_3).   
\end{equation}
The remaining multiplicative factor is fixed by the normalisation condition in Eq.~\eqref{corcondsf}, yielding
\begin{equation}\label{s5678}
    s_5=\frac1N, \quad s_6=\frac{1}{N \sin\delta_2}, \quad s_7=\frac{1}{N \sin\delta_3}, \quad s_8=-\frac{1}{N\cos(\delta_2+\delta_3)}; \qquad N:=\cot\delta_2+\cot\delta_3 +\tan(\delta_2+\delta_3).
\end{equation}
Combining Eqs.~\eqref{coeffchremrqbellf0} and \eqref{s5678}, we find that six of the eight Bell coefficients are determined by the target behaviour and the two independent parameters $s_1$ and $s_2$. Writing $\vec s=(s_1,s_2)^T$, the resulting Bell functional takes the form given by Eq.~\eqref{dualfmrex} of the main text.

By construction, every member of this two-dimensional affine family satisfies the necessary eigenvalue and stationarity conditions and attains unity at the target behaviour. The admissible region of $\vec s$ for which these functionals attain their global quantum bound at $\vec P^\star$ is determined below.

\subsection{Dual faces of exposed extremal MR quantum behaviours: proof of Theorem~\ref{thm_mrdzo}} \label{ap:proofthm3} 

The proof proceeds in two parts: (I) establishing the geometrical and combinatorial properties of the candidate region determined by the local deterministic (LD) constraints; and (II) establishing its global quantum validity, thereby identifying it with the quantum dual face.

\subsubsection*{\textbf{(I)} Deterministic constraints and combinatorial structure} 

Let $\vec L_\lambda$ denote a LD behaviour, indexed by $\lambda=(i,j,k,l)\in\{-1,1\}^4$, specifying the deterministic assignment of the outcomes of $A_1$, $A_2$, $B_1$, $B_2$, respectively. Evaluating the Bell functional (cf. Eq.~\ref{dualfmrex}) on these deterministic behaviours gives
\begin{equation}\label{dualfmrex1}
\mathcal{S}_{\lambda}(\vec s):=\vec{\mathcal S}(\vec s)\cdot\vec L_\lambda =1-c_\lambda+\vec n_\lambda\cdot\vec s,
\end{equation}
where 
\begin{equation}\label{nlamb}
\vec n_\lambda=
\begin{pmatrix}
i-l\sec\delta_2-k\tan\delta_2 \\
j+l\sin\delta_3\sec\delta_2
-k\cos(\delta_2+\delta_3)\sec\delta_2
\end{pmatrix}, \qquad c_\lambda :=1-\vec{\mathcal S}(\vec s)\cdot\vec L_\lambda.
\end{equation}
These coefficients determine the geometry of the associated dual face. Since $\mathcal{L}\subset \mathcal{Q}$, every supporting Bell functional must satisfy $\vec n_\lambda \cdot \vec s \leq c_\lambda$ for all sixteen deterministic
assignments. Furthermore, under simultaneous reversal of all four outcomes, $\lambda \mapsto -\lambda$, we have $\vec n_{-\lambda}=-\vec n_\lambda$ and $c_{-\lambda}=c_\lambda$. The local-bound constraints yield inequalities, occurring in opposite pairs, thus defining the candidate region
 \begin{equation}\label{defcandreg}
\mathcal{P}_{\rm MR}(\delta_2,\delta_3):= \qty{\vec s\in\mathbb R^2:\abs{\vec n_\lambda\cdot\vec s} \leq c_\lambda \ \forall\lambda}.
 \end{equation}
Identifying the dual face with its coordinate representation in the two-dimensional affine space of candidate Bell functionals, we have therefore established the inclusion 
\begin{equation}\label{dubdpmrin}
    \mathcal D(\vec P^\star)\subseteq \mathcal{P}_{\rm MR}(\delta_2,\delta_3).
\end{equation}
Establishing the reverse inclusion requires global quantum optimality of every Bell functional belonging to $\mathcal{P}_{\rm MR}(\delta_2,\delta_3)$.

As established in the subsequent subsection on global quantum optimality, the marginal-free central functional $\vec{\mathcal S}_f$ uniquely identifies the nonlocal target behaviour at its maximal quantum value of unity. Accordingly, its optimal local bound satisfies $\beta{\mathcal L}^{\mathrm{opt}}(\vec{\mathcal S}_f)<1$, implying $c_\lambda>0$ for every deterministic assignment. Hence, the origin satisfies all inequalities defining $\mathcal P_{\mathrm{MR}}(\delta_2,\delta_3)$ (cf. Eq.~\ref{defcandreg}) strictly and is therefore an interior point of the candidate region.

Furthermore, for fixed deterministic outcomes of Bob, independently reversing Alice's outcomes gives
\begin{equation}\label{c1cadr12}
\vec n_{+1,j,k,l}-\vec n_{-1,j,k,l}=(2,0)^T, \quad \vec n_{i,+1,k,l}-\vec n_{i,-1,k,l} =(0,2)^T.
\end{equation}
Thus, the normal vectors span $\mathbb R^2$. Together with its central symmetry and nonempty interior, this establishes that $\mathcal P_{\mathrm{MR}}(a,b)$ is a bounded, two-dimensional centrally symmetric polygon, and therefore a zonogon centred at the origin.

Although the candidate region in Eq.~\eqref{defcandreg} is initially comprises eight pairs of inequalities, we now show that four pairs suffice to characterise the candidate polygon.

For this purpose, it is convenient to express the family of candidate Bell functionals (cf. Eq.~\ref{dualfmrex}) as
\begin{equation}\label{ap_dualfmrex}
\mathcal S(\vec s) =\mathcal S_f+\sum_{i=1}^{2} s_i(A_i-D_i), \quad \mathcal S_f=\sum_{i=1}^{2}p_iA_iD_i,
\end{equation}
where
\begin{equation}\label{pidiall}
D_1:=\tan\delta_2 B_1+\sec\delta_2 B_2,\quad D_2:=\frac{\cos(\delta_2+\delta_3)}{\cos\delta_2}B_1 -\frac{\sin\delta_3}{\cos\delta_2}B_2; \qquad p_1:=\frac{\cot\delta_2}{N}, \quad p_2:=\frac{\cot\delta_3+\tan(\delta_2+\delta_3)}{N}.
\end{equation}
Throughout the exposed MR parameter domain, these weights satisfy $p_1,p_2>0$ and $p_1+p_2=1$. 

\begin{proposition}\label{pro_mrdzo}
For every exposed extremal MR behaviour, the candidate polygon $\mathcal P_{\mathrm{MR}}(\delta_2,\delta_3)$ is determined by at most four pairs of inequalities and is therefore a parallelogram, a hexagon or an octagon. Moreover, every point $\vec s\in\mathcal P_{\mathrm{MR}}$ satisfies $|s_i|<p_i \ \forall i\in\{1,2\}$.
\end{proposition}

\begin{proof}
Introduce the linear functions
\begin{equation}\label{dikldef}
d_1(k,l)=k\tan\delta_2+l\sec\delta_2,\quad  d_2(k,l)=\frac{k\cos(\delta_2+\delta_3)-l\sin\delta_3}{\cos\delta_2},
\end{equation}
which give the deterministic values of $D_i$ when $k,l\in\{-1,1\}$.

Denoting Alice's deterministic outcomes by $\epsilon_1,\epsilon_2\in\{-1,1\}$, the corresponding Bell value is
\begin{equation}\label{addcbs}
\mathcal{S}_{\lambda}(\vec s)= \sum_{i=1}^{2}\qty[p_i\epsilon_i d_i(k,l)+s_i\qty(\epsilon_i-d_i(k,l))], \quad \lambda=(\epsilon_1,\epsilon_2,k,l).
\end{equation}
Owing to simultaneous outcome-reversal symmetry, it suffices to consider the two representative assignments $(k,l)=(1,1)$ and $(1,-1)$, together with their reversals. Introducing $h:=\sec\delta_2+\tan\delta_2>1$, we obtain
\begin{equation}
\begin{array}{c|c|c}
& (k,l)=(1,1)&(k,l)=(1,-1)\\
\hline
d_1&h&-h^{-1}\\
\hline
d_2&\cos\delta_3-h\sin\delta_3&
\cos\delta_3+h^{-1}\sin\delta_3
\end{array} \ .
\end{equation}
Throughout the exposed MR parameter domain, these values satisfy
\begin{equation}\label{d1d2all}
d_1(1,1)>1, \quad \abs{d_2(1,1)}<1, \quad \abs{d_1(1,-1)}<1, \quad d_2(1,-1)>1.
\end{equation}
Indeed, for fixed $\delta_2$, the function $\cos\delta_3-h\sin\delta_3$ decreases strictly from $1$ to $-1$ as $\delta_3$ varies from $0$ to $\pi/2-\delta_2$. On the other hand, $\cos\delta_3+h^{-1}\sin\delta_3$ is strictly concave over this interval and equals unity at both endpoints. 

For fixed Bob outcomes, maximising Eq.~\eqref{addcbs} over Alice's deterministic outcomes gives
\begin{equation}
    \epsilon_i^{\rm opt}=\operatorname{sgn}\qty[p_id_i(k,l)+s_i],
\end{equation}
where either outcome is optimal if the argument vanishes. Eq.~\eqref{d1d2all} suggests that one of Alice's outcomes may be fixed for each Bob assignment, provided that the marginal coefficient cannot reverse the outcome favoured by the correlator contribution. In particular, the restriction $|s_i|<p_i \ \forall i\in\{1,2\}$ ensures that 
\begin{equation}\label{d1d2all1}
\abs{d_i(k,l)}>1 \implies \epsilon_i^{\rm opt}=\operatorname{sgn}\qty[d_i(k,l)].
\end{equation}
Motivated by this observation, we retain only the inequalities associated with the assignments
\begin{equation}\label{retdetin}
\begin{array}{c|cc}
(k,l)&\epsilon_1&\epsilon_2 \\
\hline
(1,1)&1&\pm1 \\
\hline
(1,-1)&\pm1&1
\end{array} \ .
\end{equation}
and their simultaneous outcome reversals. We show that these retained inequalities imply themselves imply $\abs{s_i}<p_i$. 

Suppose that $\abs{s_1}\geq p_1$. Choosing $\epsilon_1=\operatorname{sgn}(s_1)$, the contribution associated with Alice's first measurement becomes
\begin{equation}\label{expp1}
    p_1\epsilon_1d_1+s_1(\epsilon_1-d_1)=p_1+ \qty(\abs{s_1}-p_1)\qty(1-\epsilon_1d_1).
\end{equation}
Consider Bob's assignments $(k,l)=(1,-1)$ and $(-1,1)$, for which $\abs{d_1}<1$. Since $\abs{s_1}-p_1\geq 0$, the expression in Eq.~\eqref{expp1} is at least $p_1$.

For these assignments, the retained values of Alice's second outcome are $\epsilon_2=1$ and $-1$, respectively. Since $d_2(1,-1)>1$, we may choose between the two assignments such that $\epsilon_2 d_2=|d_2|>1$, $s_2\epsilon_2\leq0$. The corresponding contribution associated with Alice's second measurement then satisfies 
\begin{equation}
p_2\epsilon_2d_2+s_2(\epsilon_2-d_2)=p_2\abs{d_2}+s_2\epsilon_2(1-\abs{d_2}) \geq p_2\abs{d_2}>p_2.
\end{equation}
Hence, at least one of the retained deterministic assignments attains $\mathcal S_\lambda(\vec s)>p_1+p_2=1$, contradicting the corresponding deterministic inequality. Thus, $\abs{s_1}\geq p_1$ is excluded. An analogous argument using Bob's assignments $(1,1)$ and$(-1,-1)$ excludes $\abs{s_2}\geq p_2$. Hence, the retained inequalities necessarily imply $\abs{s_i}<p_i \ \forall i \in \{1,2\}$.

It now follows from Eqs.~\eqref{d1d2all} and \eqref{d1d2all1} that, for every point satisfying the retained inequalities, a maximising deterministic assignment necessarily has $\epsilon_1=1$ when $(k,l)=(1,1)$ and $\epsilon_2=1$ when $(k,l)=(1,-1)$, with the corresponding reversed outcomes for the opposite Bob assignments.

These maximising assignments are precisely among those retained in Eq.~\eqref{retdetin}. Accordingly, the remaining  inequalities are redundant. The candidate polygon is therefore determined by at most four pairs of supporting lines and has at most eight vertices. Since it is a bounded, two-dimensional, centrally symmetric polygon, its number of vertices is even and no smaller than four. Thus, $\abs{\operatorname{Ext}\qty(\mathcal P_{\mathrm{MR}})} \in\{4,6,8\}$. This completes the proof. 
\end{proof}

The preceding proposition establishes the possible combinatorial structures of the candidate dual faces independently of numerical sampling. It remains to establish that the local-bound constraints are also sufficient for global quantum optimality.

\subsubsection*{(II) Global quantum optimality of the candidate Bell functionals}

To establish the reverse inclusion in Eq.~\eqref{dubdpmrin}, we must show that no Bell functional belonging to $\mathcal P_{\mathrm{MR}}$ can attain a quantum value exceeding unity. We first establish this property analytically for the central functional and subsequently investigate global quantum optimality for arbitrary members of the candidate polygon.

\paragraph*{Analytical SOS certificate for the central functional} At $\vec s=0$, Eq.~\eqref{ap_dualfmrex} reduces to the marginal-free central functional
\begin{equation}
    \mathcal{S}_f=\sum_{i=1}^2 p_i A_iD_i.
\end{equation}
From Eq.~\eqref{pidiall}, direct substitution of the expressions for $p_i$ and $D_i$, together with the algebraic relations $B_j^2=\openone$, yields $ \sum_{i=1}^2 p_iD_i^2=\openone$. Using $A_i^2=\openone$, $[A_i,D_i]=0$, and $p_1+p_2=1$, we obtain the algebraic identity
\begin{equation}\label{soscb0}
\openone-\mathcal{S}_f=\frac12\sum_{i=1}^{2}p_i\qty(A_i-D_i)^2.
\end{equation}
Since $p_i>0$, Eq.~\eqref{soscb0} constitutes a dimension-independent SOS certificate of the quantum upper bound of unity. Furthermore, this bound is attained by the target behaviour by construction, establishing $\beta_{\mathcal Q}^{\mathrm{opt}} (\vec{\mathcal S}_f)=1$. To establish that the central functional exposes the target behaviour, we examine the saturation conditions of Eq.~\eqref{soscb0}. For any maximising state $\ket{\psi}$, these conditions read $(A_i-D_i)\ket{\psi}=0, \ \forall i\in\{1,2\}$. Since $A_i^2=\openone$ and $[A_i,D_i]=0$, these relations further imply $D_i^2\ket{\psi}=\ket{\psi}$. 

By Jordan's lemma, Bob's observables admit a decomposition into invariant subspaces of dimension at most two. Within each such subspace, ${B_1,B_2}=2 t\openone$, $t [-1,1]$. Projecting $D_i^2\ket{\psi}=\ket{\psi}$ onto any occupied block and substituting the expression for $D_1$ gives
\begin{equation}
    \tan^2\delta_2+\sec^2\delta_2 +2t\tan\delta_2\sec\delta_2=1.
\end{equation}
Thus, the measurement overlap on every occupied block is uniquely determined as $t=-\sin\delta_2$. Since $0<\delta_2<\pi/2$, this excludes one-dimensional blocks from the support of a maximising state. Within each remaining two-dimensional block, $D_1$ and $D_2$ are noncommuting projective observables. $(A_i-D_i)\ket{\psi}=0$ implies that Bob's reduced state within each occupied block is invariant under conjugation by both $D_1$ and $D_2$. Since these are noncommuting qubit observables, their common commutant consists only of scalar multiples of the identity. Hence, the normalised reduced state within each block is maximally mixed.

Hence, Bob's marginal expectations vanish, whilst $(A_i-D_i)\ket{\psi}=0$ gives $\langle A_i\rangle=\langle D_i\rangle=0$, establishing that Alice's marginal expectations also vanish. Moreover, using $(A_i-D_i)\ket{\psi}=0$ yields $C_{ij}=\langle D_iB_j\rangle$. Substituting the expressions for $D_1,D_2$ and the measurement overlap in $t=-\sin\delta_2$, we obtain
\begin{equation}\label{cijcenb}
\begin{aligned}
C_{11} &=\tan\delta_2+t\sec\delta_2=0,\quad C_{12} =t\tan\delta_2+\sec\delta_2
=\cos\delta_2, \\
\quad C_{21} &=\frac{\cos(\delta_2+\delta_3)-t\sin\delta_3}
{\cos\delta_2} =\cos\delta_3,\quad C_{22} =\frac{t\cos(\delta_2+\delta_3)-\sin\delta_3}{\cos\delta_2} =-\sin(\delta_2+\delta_3).
\end{aligned}
\end{equation}
Thus, every occupied block reproduces the target correlator vector
\begin{equation}\label{cijcenbcorr}
\mathbf C^\star=\qty(0,\cos\delta_2,\cos\delta_3,-\sin(\delta_2+\delta_3)),
\end{equation}
together with vanishing marginal expectations. The same therefore holds for any maximising realisation, including convex mixtures. Hence, the central functional uniquely identifies $\vec P^\star$ and therefore exposes the target behaviour.

In particular, since the unique quantum maximiser is nonlocal, we have $\beta_{\mathcal L}^{\mathrm{opt}}(\vec{\mathcal S}_f)<1$. This establishes the strict positivity of the coefficients $c_\lambda$ appearing in the local-bound constraints, as required in the preceding geometrical analysis.

\paragraph*{Reduction to a polynomial positivity problem.--} We now consider global quantum optimality for arbitrary Bell functionals belonging to the candidate polygon. By Jordan's lemma, maximisation of a Bell functional in the minimal Bell scenario reduces to optimisation over local Hilbert spaces of dimension at most two \cite{Masanes2006, Barizien2025}. Blocks involving one-dimensional local system give rise to local behaviours, whose Bell values are already bounded by the local-bound constraints.

For the remaining two-qubit realisations, we use the real state and planar observables given by Eq.~\eqref{gensobs}. Using Eq.~\eqref{ap_dualfmrex}, together with the linear functions $d_i$ defined in Eq.~\eqref{dikldef}, the corresponding Bell value can be expressed as
\begin{equation}\label{ap_dualfmrexnew}
\mathcal S(\vec s) =U+V\sin(2\theta)+W\cos(2\theta),
\end{equation}
where
\begin{equation}\label{uvwdef}
U:=\sum_i p_i\sin\alpha_i,
d_i(\sin\beta_1,\sin\beta_2),\quad  V:=\sum_i p_i\cos\alpha_i,
d_i(\cos\beta_1,\cos\beta_2),\quad W:=\sum_i s_i \qty[\sin\alpha_i-d_i(\sin\beta_1,\sin\beta_2)].
\end{equation}
Allowing the state parameter $\theta$ to range over real values, which does not enlarge the set of physical behaviours, the optimisation over the state can be performed exactly for fixed measurement angles
\begin{equation}
\max_{\theta} \ \mathcal{S}(\vec s) = U+\sqrt{V^2+W^2}.
\end{equation}
For a functional satisfying the local-bound constraints, its global quantum bound is at most unity if and only if $U+\sqrt{V^2+W^2}\leq1$ for all measurement directions. Since $U$ is the value of the central functional evaluated on product expectations, it satisfies $U\leq\beta_{\mathcal L}^{\mathrm{opt}} (\vec{\mathcal S}_f)<1$. The quantum-bound condition is therefore equivalent to
\begin{equation} \label{gqbuvw}
(1-U)^2-V^2-W^2\geq0.
\end{equation}
Introducing the variables
\begin{equation}\label{varxyuw}
  x_i:=\cos\alpha_i, \quad y_i:=\sin\alpha_i,\quad u_j:=\cos\beta_j, \quad w_j:=\sin\beta_j, \text{ subject to } x_i^2+y_i^2=1, \ u_j^2+w_j^2=1,
\end{equation}
the left-hand side of Eq.~\eqref{gqbuvw} becomes the polynomial
\begin{equation}\label{gqbuvwlhs}
F(\vec s):=\qty[1-\sum_i p_i y_i d_i(w_1,w_2)]^2-\qty[\sum_i p_i x_i d_i(u_1,u_2)]^2-\qty[\sum_i s_i \qty(y_i-d_i(w_1,w_2))]^2.   
\end{equation}
Thus, establishing the inclusion $\mathcal P_{\mathrm{MR}}\subseteq\mathcal D(\vec P^\star)$ is equivalent to establishing the non-negativity of the fourth-degree polynomial $F(\vec s)$, subject to Eq.~\eqref{gqbuvw}, for every $\vec s\in\mathcal P_{\mathrm{MR}}$.

Importantly, for fixed measurement directions, $U,V$ are independent of $\vec s$, whereas $W$ is linear in $\vec s$. Hence, $F(\vec s)$ is concave in $\vec s$, and its minimum over the candidate polygon is attained at a vertex 
\begin{equation}\label{versoscert}
\min_{\vec s \in \mathcal{P}_{\rm MR}}F(\vec s)=\min_{\vec e\in\operatorname{Ext}(\mathcal P_{\mathrm{MR}})} F(\vec e).
\end{equation}
Therefore, to establish global quantum optimality throughout the candidate polygon, it suffices to verify the polynomial positivity condition at its vertices. By Proposition~\ref{pro_mrdzo}, this requires certifying at most eight Bell functionals for each target behaviour.

Obtaining a universal analytical positivity certificate for Eq.~\eqref{gqbuvwlhs} remains nontrivial, since both the Bell coefficients and the vertices of the candidate polygon vary continuously with the target parameters $\delta_2,\delta_3$. We therefore investigate global quantum optimality through an alternative numerical approach based on noncommutative SOS decompositions.

\paragraph*{Numerical SOS certification.--} Consider the unital noncommutative $C^*$-algebra $\mathfrak A$ generated by the self-adjoint variables $A_i,B_j$, subject to the relations $A_i^2=B_j^2=\openone$, $[A_i,B_j]=0$ for $i,j\in \{1,2\}$. A sufficient certificate of the global quantum upper bound of unity for a Bell functional $\mathcal S$ is an algebraic SOS decomposition
\begin{equation}\label{sosbellfuncnum}
    \openone-\mathcal S =\sum_r O_r^\dagger O_r, \qquad O_r\in\mathfrak A.
\end{equation}
Such a decomposition establishes the operator inequality $\widehat{\mathcal S}\preceq\openone$, independently of the Hilbert space dimension. Since the functional attains unity at the target behaviour, the existence of this decomposition establishes its optimal quantum bound.

Following the SOS framework associated with the NPA hierarchy \cite{Navascues2007, Navascues2008}, we restrict the constituent polynomials to a finite-dimensional subspace $\mathcal V_{\mathcal T}:=\operatorname{span}\mathcal T$, where $\mathcal T$ denotes a finite collection of reduced noncommutative monomials. Furthermore, since the target realisation saturates the Bell functional, every constituent polynomial appearing in Eq.~\eqref{sosbellfuncnum} must satisfy
\begin{equation} \label{numsos}
\widehat O_r^\star\ket{\phi^+}=0.
\end{equation}
This allows us to restrict the search to the nullifier subspace 
\begin{equation}\label{numsos1}
\mathcal N_{\mathcal T}:=\qty{O\in\mathcal V_{\mathcal T}:\widehat O^\star\ket{\phi^+}=0}.
\end{equation}
Let $\{N_1,\ldots,N_d\}$ be a basis of this subspace and let $\mathbf N=(N_1,\ldots,N_d)^T$. Expanding each constituent polynomial as $O_r=\sum_v w_{rv}N_v$, Eq.~\eqref{sosbellfuncnum} becomes
\begin{equation}\label{numsos37}
\openone-\mathcal S =\mathbf N^\dagger W \mathbf N, \qquad W_{uv}:=\sum_r w_{ru}^*w_{rv},
\end{equation}
where $W$ is a  positive semidefinite Gram matrix with entries $W_{uv}$. The SOS search therefore reduces to the semidefinite feasibility problem
\begin{equation}\label{sosfeas}
\text{find}\quad W\succeq0,\quad \text{subject to} \quad \openone-\mathcal S = \mathbf N^\dagger W\mathbf N.
\end{equation}
The polynomial equality in Eq.~\eqref{sosfeas} is imposed by reducing both sides according to the algebraic relations in Eq.~\eqref{obsconddsat} and equating the coefficients of the independent reduced monomials. 

Importantly, the target two-qubit realisation is employed only to construct the nullifier basis. The resulting SOS identity is imposed in the abstract noncommutative algebra and provides a dimension-independent certificate of the quantum bound.

We investigate two polynomial spaces distinguished by their constituent monomials. We first consider the restricted monomial set
\begin{equation}\label{resmonset}
\mathcal T_{\mathrm{res}}=\mathcal{T}_{1+A+B+AB+ABB'+AA'B+AA'BB'} = \qty{\openone, A_i, B_j, A_i B_j, A_i B_j B_l, A_i A_k B_j, A_i A_k B_j B_l},
\end{equation}
where all measurement indices belong to $\{1,2\}$. This set comprises $17$ distinct reduced monomials, including selected monomials of degree three. We subsequently enlarge the polynomial space to $\mathcal T_{res}^\prime$ given as follows
\begin{equation}\label{resmonset1}
\mathcal T_{res}^\prime=\mathcal T_{\mathrm{res}}\cup\qty{A_iA_j,B_kB_l}.
\end{equation}
The enlarged set comprises $21$ distinct reduced monomials. To construct the corresponding nullifier bases,  recall that the target measurement angles are
\begin{equation}\label{albetdelr}
\alpha_1^\star=0, \quad \alpha_2^\star=\frac{3\pi}{2}-\delta_3, \quad \beta_1^\star=\frac{3\pi}{2}, \quad \beta_2^\star=\delta_2.
\end{equation}
For compactness, introduce the linear polynomial
\begin{equation}\label{rvarlp}
R(\varphi):=\frac{\cos(\varphi+\delta_3)A_1-\sin\varphi A_2}{\cos\delta_3},
\end{equation}
whose single-qubit matrix representation at the target realisation coincides with $R(\varphi)$ coincides with $M(\varphi)$. In particular,
\begin{equation}\label{rvarlllp1}
L_1:=R\qty(\frac{3\pi}{2})=\frac{\sin\delta_3,A_1+A_2}{\cos\delta_3}, \quad L_2:=R(\delta_2) =\frac{\cos(\delta_2+\delta_3)A_1-\sin\delta_2,A_2}{\cos\delta_3},
\end{equation}
reproduce the single-qubit matrix representations of Bob's target observables. Using the maximally entangled state identity, together with the saturation condition $(A_i-D_i)\ket{\psi}=0, \ \forall i\in\{1,2\}$, we obtain five nullifiers of degree at most two
\begin{equation}\label{n1ton5}
N_1=L_1-B_1,\quad N_2=L_2-B_2,\quad N_3=\openone-L_1B_1,\quad N_4=\openone-L_2B_2,\quad N_5=\openone-A_1D_1,
\end{equation}
where $D_1$ is given by Eq.~\eqref{pidiall}. The nullifiers involving cubic monomials follow from the identities
\begin{equation}\label{idennul}
M(u)M(v)M(w)=M(u-v+w), \quad (X\otimes Y)\ket{\phi^+} =(XY^T\otimes\openone)\ket{\phi^+}.
\end{equation}
In particular, the eight cubic nullifiers associated with the mixed monomials in $\mathcal T_{\mathrm{res}}$ are
\begin{equation}\label{idennulrt}
\forall j \neq k, N_{i;jk}^{(ABB)}=A_iB_jB_k-R(\alpha_i^\star-\beta_k^\star+\beta_j^\star),\qquad \forall i \neq k, N_{ik;j}^{(AAB)}=A_iA_kB_j-R(\alpha_i^\star-\alpha_k^\star+\beta_j^\star),
\end{equation}
Together, Eqs.~\eqref{n1ton5} and \eqref{idennulrt} provide thirteen linearly independent polynomials annihilating the target state.

To extend this construction to $\mathcal T_3$, we introduce four additional quadratic nullifiers
\begin{equation}\label{quanull}
N_{ij}^{(AA)}=A_iA_j-\cos(\alpha_j^\star-\alpha_i^\star)\openone+\sin(\alpha_j^\star-\alpha_i^\star)A_1B_1, \qquad N_{ij}^{(BB)}=B_iB_j-\cos(\beta_i^\star-\beta_j^\star)\openone+\sin(\beta_i^\star-\beta_j^\star)A_1B_1 \ \  \forall i\neq j,
\end{equation}
and four additional cubic nullifiers,
\begin{equation}\label{cubnull}
N_{ij}^{(AAA)}=A_iA_jA_i-R(2\alpha_i^\star-\alpha_j^\star), \qquad N_{ij}^{(BBB)}
=B_iB_jB_i -R(2\beta_i^\star-\beta_j^\star) \ \ i\neq j.
\end{equation}
The quadratic nullifiers follow from the planar Pauli multiplication identity and the relation $A_1^\star B_1^\star \ket{\phi^+}=\qty(\iota\sigma_y\otimes\openone)\ket{\phi^+}$, where the product on the left denotes the bipartite operator. The cubic nullifiers follow from the same identities used in Eq.~\eqref{idennulrt}. 

To establish completeness of the respective nullifier bases, consider the linear map 
\begin{equation}
    \mathscr F:\mathcal V_{\mathcal T} \rightarrow\mathbb C^4, O\mapsto\widehat O^\star\ket{\phi^+}.
\end{equation}
For either choice of the monomial set, the images of $\openone,A_1,A_2,A_1B_1$ are linearly independent throughout the exposed MR parameter domain. since their corresponding single-qubit matrix representations span the space generated by $\openone,\sigma_x,\sigma_z,\mathrm i\sigma_y$. Hence, $\rank\mathscr F=4$, and the rank-nullity theorem yields
$\dim\mathcal N_{\mathcal T_{\mathrm{res}}}=17-4=13$ and $\dim\mathcal N_{\mathcal T_3}=25-4=21$. 

The nullifiers involving the additional monomials are linearly independent owing to their distinct leading monomials. Together with the five independent lower-degree nullifiers in Eq.~\eqref{n1ton5}, they form complete bases of their respective nullifier subspaces.

We now use these nullifier bases to investigate the global quantum validity of the candidate polygons. For a fixed target behaviour, let $\operatorname{Ext}(\mathcal P_{\mathrm{MR}})={\vec e_1,\ldots,\vec e_m}$, where $m\in{4,6,8}$. Each vertex determines a candidate Bell functional $\mathcal S_\nu:=\mathcal S(\vec e_\nu)$. As established before, it suffices to certify global quantum optimality at these vertices. Suppose that each vertex admits an SOS decomposition
\begin{equation}\label{sosnpar}
    \openone-\mathcal S_\nu =\mathbf N^\dagger G_\nu\mathbf N, \qquad G_\nu\succeq0.
\end{equation}
Since any member of the candidate polygon can be expressed as a convex combination of its vertices
\begin{equation}\label{sosnpar1}
\mathcal S=\sum_{\nu=1}^{m}\omega_\nu\mathcal S_\nu, \qquad \omega_\nu\geq0,\qquad
\sum_\nu\omega_\nu=1,
\end{equation}
we obtain
\begin{equation}\label{sosnpar2}
\openone-\mathcal{S}=\mathbf N^\dagger\qty(\sum_{\nu=1}^{m}\omega_\nu G_\nu)
\mathbf N.
\end{equation}
Since a convex combination of positive semidefinite matrices remains positive semidefinite, Eq.~\eqref{sosnpar2} provides an SOS certificate for every Bell functional belonging to the corresponding candidate polygon. Thus, for each target behaviour, certification of the entire candidate polygon reduces to solving at most eight semidefinite feasibility problems.

For our numerical investigation, we generate approximately $10^6$ exposed MR extremal behaviours by uniformly sampling the angular parameters over the triangular domain $\delta_2,\delta_3>0$, $\delta_2+\delta_3<\pi/2$. For each sampled behaviour, we construct the candidate polygon from the inequalities in Eq.~\eqref{eqzonogon}, enumerate its vertices, construct the corresponding nullifier basis and solve the semidefinite feasibility problem in Eq.~\eqref{sosfeas} for each vertex.

The noncommutative polynomial reductions are implemented using the NCAlgebra package for Mathematica \cite{NCAlgebra}. The numerical implementation and associated data are provided in \cite{riteshcode2026}.

Among the sampled candidate polygons, approximately $32.10\%$, $58.66\%$ and
$9.24\%$ are parallelograms, hexagons and octagons, respectively. These frequencies quantify the relative occurrence of the three combinatorial structures established analytically in Proposition 1 under uniform sampling of the angular parameter domain.

We initially perform the SOS searches using the restricted monomial set $\mathcal T_{\mathrm{res}}$ given by Eq.~\eqref{resmonset}, for which the corresponding Gram matrices are of dimension $13\times13$. At this relaxation level, the searches succeed at every vertex of approximately $98.8\%$, within the adopted numerical tolerances, of the sampled candidate polygons.

We subsequently enlarge the monomial set to $\mathcal T_{res}^\prime$ given by Eq.~\eqref{resmonset1}, resulting in Gram matrices of dimension $21\times21$. At this relaxation level, the numerical SOS searches succeed at every vertex of all sampled candidate polygons, yielding a success rate of $100\%$ within the adopted numerical tolerances. The unsuccessful searches at the restricted relaxation level do not indicate a failure of the proposed quantum-bound condition, since the corresponding functionals are numerically certified upon enlarging the polynomial space.

By convexity, the successful SOS searches at all vertices provide numerical evidence for the global quantum validity of every sampled candidate polygon. These results therefore support the proposed equality in Eq.~\eqref{zonothm} of main-text, i.e. $\mathcal D(\vec P^\star)\simeq\mathcal P_{\mathrm{MR}}$ throughout the exposed MR parameter domain. This completes the proof of Theorem~\ref{thm_mrdzo}.

%%%%%%%%%%%%%%%%%%%%%%%%%%%%%%%%%%%%%%%%%%%%%%%%%%%%%%%%%%%%%%%%%%%%%%%%%%%%%%%%%%%%%%%%%%%%%%%%%%%%%%%%%%%%%%%%%%%%%%%%%%%%%%%%%%%%%%%%%%%%%%%%%%%%%%%%%%%%%%%%%%%%%%%%%%%%%%%%%%%%%%%%%%%%%%%%%%%%%%%%%%%%%%%%%%%%%%%%%%

\subsection{Optimal nonlocality witnesses within the MR dual faces} \label{ap_subsec_opnwmr}

\subsubsection{\textbf{Proof of Lemma~\ref{lem_optwmr} of the main-text}}

\begin{proof}
Recall that the Bell value associated with a deterministic behaviour $\vec L_\lambda$ is given by Eq.~\eqref{dualfmrex1}. Using the simultaneous outcome-reversal symmetry, the optimal local bound can be expressed as
\begin{equation}\label{opteqwmr0}
\beta_{\mathcal{L}}^{\rm opt}\qty(\vec{\mathcal{S}}(\vec s))=\max_\lambda
\qty(1-c_\lambda+\abs{\vec n_\lambda\cdot\vec s}).
\end{equation}
Since the optimal quantum bound is unity throughout the dual face, the quantum-to-local separation is given by
\begin{equation}\label{delnssvec}
\Delta_{\rm NL}(\vec s) := \beta_{\mathcal{Q}}^{\rm opt}\qty(\vec{\mathcal{S}}(\vec s))-\beta_{\mathcal{L}}^{\rm opt}\qty(\vec{\mathcal{S}}(\vec s))=\min_\lambda \qty(c_\lambda- \abs{\vec n_\lambda \cdot \vec s})\leq \min_\lambda c_\lambda=\Delta_{\rm NL}(\vec 0).
\end{equation}
Thus, the central functional $\vec{\mathcal{S}}_f=\vec{\mathcal{S}}(\vec 0))$ maximises the quantum-to-local separation, or equivalently,
minimises the optimal local bound over the dual face. 

To determine the corresponding local bound, recall that the central functional is given by Eq.~\eqref{dualfmrexbellop}. For any deterministic assignment, the four correlator values satisfy $(A_1B_1)(A_1B_2)(A_2B_1)(A_2B_2)=1$. Since the product of the signs of the four correlator coefficients in $\mathcal S_f$ is negative, at least one deterministic correlator must have a sign opposite to that of its corresponding coefficient. The optimal local bound is therefore obtained by reversing the preferred sign associated with the coefficient of smallest absolute magnitude.

Throughout the exposed MR parameter domain
\begin{equation}
  \csc\delta_2>1,\quad \csc\delta_3>1,\quad \sec(\delta_2+\delta_3)>1.  
\end{equation}
Hence, the coefficient of $A_1B_1$ is uniquely the smallest in absolute magnitude. The optimal local bound is attained by the deterministic correlator assignment
\begin{equation}
    (C_{11},C_{12},C_{21},C_{22})=(-1,1,1,-1) \implies \beta_{\mathcal{L}}^{\rm opt}\qty(\vec{\mathcal S}_f)=\frac{\csc\delta_2+\csc\delta_3 + \sec(\delta_2+\delta_3)-1}{\cot\delta_2+\cot\delta_3+\tan(\delta_2+\delta_3)}.
\end{equation}
This establishes the first part of the lemma.

We next characterise all Bell functionals attaining the same optimal local bound. The condition $\Delta_{\mathrm{NL}}(\vec s)=\Delta_{\mathrm{NL}}(\vec 0)$ holds if and only if
\begin{equation}
\abs{\vec n_\lambda\cdot\vec s}\leq c_\lambda-\min_{\lambda'}c_{\lambda'}
\quad\forall\lambda.
\end{equation}
Therefore, the complete set of optimal witnesses, expressed in the two-dimensional coordinate representation of the dual face, is given by
\begin{equation}
\arg \min_{\vec s\in\mathcal P{\mathrm{MR}}} \beta_{\mathcal L}^{\mathrm{opt}}\qty(\vec{\mathcal S}(\vec s))=\qty{ \vec s\in\mathbb R^2:\abs{\vec n_\lambda\cdot\vec s} \leq c_\lambda-\min_{\lambda'}c_{\lambda'}, \ \forall\lambda}.
\end{equation}
As established above, the central functional admits a unique maximising deterministic correlator assignment. This correlator assignment corresponds to precisely two deterministic behaviours related by simultaneous outcome reversal, viz. $\lambda^\star=(1,-1,-1,1)$ and $-\lambda^\star$. Hence, $c_{\lambda^\star}=c_{-\lambda^\star}=\min_\lambda c_\lambda$, whereas $c_\lambda>c_{\lambda^\star} \ \forall\lambda\notin{\lambda^\star,-\lambda^\star}$. The optimality condition associated with $\lambda^\star$ therefore reduces to $\vec n_{\lambda^\star}\cdot\vec s=0$. Substituting the explicit expression for ($\vec n_{\lambda^\star}$, this condition becomes
\begin{equation}
(1-\sec\delta_2+\tan\delta_2)s_1+\qty[\frac{\cos(\delta_2+\delta_3)+\sin\delta_3}
{\cos\delta_2}-1]s_2=0.
\end{equation}
Both coefficients are strictly positive throughout the exposed MR parameter domain, as follows from the properties of $d_i(k,l)$ established in the preceding analysis. Hence, this equation defines a one-dimensional linear subspace passing through the origin.

Furthermore, all the remaining optimality inequalities have strictly positive right-hand sides. Accordingly, a nonzero neighbourhood of the origin within this linear subspace satisfies all the inequalities. Since their intersection is bounded, convex and centrally symmetric, the resulting optimal region constitutes a non-degenerate line segment centred at the origin. Finally, since $\beta_{\mathcal L}^{\mathrm{opt}}(\vec{\mathcal S}_f)<1$, every functional belonging to this line segment has a strictly positive quantum-to-local separation. By the characterisation of the boundary of the dual face established above, no such functional can belong to its boundary. The entire optimal line segment therefore lies within the relative interior of the dual face. This completes the proof. 
\end{proof}

\subsubsection{\textbf{Proof the Theorem~\ref{thm_nrbfallmr} of the main-text}}

\begin{proof}
By the preceding lemma, the marginal-free central functional minimises the optimal local bound within each dual face. Consequently, it suffices to minimise Eq.~\eqref{opteqwmr} over the exposed MR angular domain. 

Introducing $\gamma:=\pi/2-\delta_2-\delta_3>0$, Eq.~\eqref{opteqwmr} can be written as
\begin{equation}\label{opteqwmrsp}
\beta_{\mathcal L}\qty(\vec{\mathcal{S}}_f)=\frac{\csc\delta_2+\csc\delta_3+\csc\gamma-1}{\cot\delta_2+\cot\delta_3+\cot\gamma}, \quad \delta_2+\delta_3+\gamma=\frac{\pi}{2}.
\end{equation}
Consider the function
\begin{equation}
f(x):=\csc x-\frac{5}{3\sqrt3}\cot x.
\end{equation}
Throughout $x\in(0,\pi/2)$, its second derivative satisfies
\begin{equation}
f''(x)=\frac{1+\cos^2x-\frac{10}{3\sqrt3}\cos x}{\sin^3x}=\frac{\qty(\cos x-\frac{5}{3\sqrt3})^2+\frac{2}{27}}{\sin^3x}>0.
\end{equation}
Thus, $f$ is strictly convex. Applying Jensen's inequality gives
\begin{equation}
f(\delta_2)+f(\delta_3)+f(\gamma)\geq 3f\qty(\frac{\delta_2+\delta_3+\gamma}{3})=3f\left(\frac{\pi}{6}\right)=1 \implies \frac{\csc\delta_2+\csc\delta_3+\csc\gamma-1}{\cot\delta_2+\cot\delta_3+\cot\gamma
}\geq\frac{5}{3\sqrt3}.
\end{equation}
$f$ is strictly convex, equality holds if and only if $\delta_2=\delta_3=\gamma=\pi/6$. Thus, the minimum local bound over the entire exposed MR family is $5/3\sqrt3$, establishing the maximal quantum-to-local bound ratio of $3\sqrt3/5$.

We next determine the complete set of Bell functionals attaining this global optimum. For $\delta_2=\delta_3=\pi/6$, the central functional reduces to
\begin{equation}
\mathcal{S}_f=\frac{1}{3\sqrt 3}\qty(A_1B_1+2A_1B_2+2A_2B_1-2A_2B_2),
\end{equation}
and the corresponding target correlator vector is
\begin{equation}
\mathbf{C^\star}=\qty(0,\frac{\sqrt3}{2},\frac{\sqrt3}{2},-\frac{\sqrt3}{2}).
\end{equation}
As established in the preceding lemma~\ref{lem_optwmr}, every Bell functional attaining the same local bound as the central functional must satisfy $\vec n_{\lambda^\star}\cdot\vec s=0$, where $\lambda^\star=(1,-1,-1,1)$. For the present angular configuration, this condition becomes
\begin{equation}
\qty(1-\frac1{\sqrt3})s_1 +\qty(\frac2{\sqrt3}-1)s_2=0 \implies s_2=-(1+\sqrt3)s_1.
\end{equation}
To determine the admissible interval of $s_1$, we impose the remaining local-bound constraints at $5/(3\sqrt3)$.

Recall that the four pairs of inequalities in Eq.~\eqref{d1d2all} identified in the geometrical analysis suffice to characterise the candidate polygon. Along the line $s_2=-(1+\sqrt3)s_1$, the maximum Bell values within these four pairs are

\begin{equation}
\begin{array}{c|cc|c}
(k,l)&\epsilon_1&\epsilon_2&
\text{Maximum over the pair}\\
\hline
(1,1)&1&1&
\displaystyle\frac1{\sqrt3}+2\sqrt3\abs{s_1}\\
(1,1)&1&-1&
\displaystyle\frac1{\sqrt3}+2\abs{s_1}\\
(1,-1)&1&1&
\displaystyle\frac1{\sqrt3}+2\abs{s_1}\\
(1,-1)&-1&1&
\displaystyle\frac5{3\sqrt3}
\end{array}.
\end{equation}
Therefore, the optimal local bound along this line within the dual face is
\begin{equation}
\beta_{\mathcal L}\qty(\vec{\mathcal{S}}(\vec s))=\max\qty{\frac5{3\sqrt3},\frac1{\sqrt3}+2\sqrt3\abs{s_1}}.
\end{equation}
Requiring this bound to equal $5/(3\sqrt3)$ gives
\begin{equation}
\frac1{\sqrt3}+2\sqrt3\abs{s_1} \leq\frac5{3\sqrt3} \implies \abs{s_1}\leq\frac19.
\end{equation}
Conversely, every point satisfying this restriction obeys all four pairs of retained inequalities with a Bell value no greater than $5/(3\sqrt3)<1$. Hence, it belongs to the candidate polygon and, by the established dual characterisation, to the quantum dual face.

Thus, the complete set of globally optimal Bell functionals is parametrised by the line segment
\begin{equation}
\qty{\begin{pmatrix}
s_1 \ -(1+\sqrt3)s_1
\end{pmatrix} : \abs{s_1}\leq\frac19}.
\end{equation}
Substituting these parameters into the general family of MR-supporting Bell functionals yields the expression stated in the lemma.

Since every member of this family has a local bound strictly smaller than unity, the entire segment lies within the relative interior of the corresponding dual face. Hence, every member uniquely identifies the target MR behaviour at its maximal quantum value.     
\end{proof}

The marginal-free member of this globally optimal family, corresponding to $s_1=0$, recovers the Bell functional introduced in \cite{Wooltorton2022} at $\delta=\pi/6$, up to normalisation. More generally, our central functionals recover the two parameter MR-certifying family considered in \cite{Wooltorton2024}, up to normalisation and measurement relabelling.

Our dual characterisation thus establishes that these previously known central functionals occupy the centres of the associated dual zonogons and minimise the local bound within their respective dual faces. However, this optimality is not exclusive to the central functionals: a continuous one-dimensional family of exposing Bell functionals attains the same quantum-to-local separation for each prescribed exposed MR behaviour.

Finally, the globally optimal quantum-to-local bound ratio determines the smallest critical visibility attainable by Bell functionals exposing extremal MR behaviours under uniform white noise,$\frac5{3\sqrt3}\approx0.96225$. All members of the globally optimal family attain this critical visibility.  $\square$

\subsubsection{\textbf{Proof of Corollary~\ref{cor_wn} of main-text}}

Consider an exposed extremal MR behaviour subjected to uniform white noise,
\begin{equation}
    \vec P_v=v\vec P^\star+(1-v)\vec P_{\mathrm{WN}}, \ v\in[0,1].
\end{equation}
where $v$ denotes the visibility and $\vec P_{\mathrm{WN}}$ is the uniform behaviour. Since all marginal expectations and correlators vanish for the uniform behaviour $\vec P_{\mathrm{WN}}$, every Bell functional in the dual face $\mathcal D(\vec P^\star)$ satisfies
\begin{equation}
    \vec{\mathcal S}(\vec s)\cdot\vec P_v=v.
\end{equation}
The corresponding Bell inequality is violated whenever $v>\beta_{\mathcal L}^{\mathrm{opt}}(\vec{\mathcal S}(\vec s))$. The minimum critical visibility attainable using Bell functionals belonging to the dual face is therefore
\begin{equation}
 v^{\rm opt}_{\rm crit} = \frac{\csc\delta_2+\csc\delta_3+\sec(\delta_2+\delta_3)-1
}{N}.
\end{equation}
Every functional belonging to the optimal line segment achieves this critical visibility and is therefore equally robust against uniform white noise for witnessing nonlocality of the target behaviour.

\subsubsection*{\textbf{Characterisation of the maximising behaviours}}
Although no member of the K dual face exposes the target behaviour, the sets of maximising behaviours associated with its relative interior and endpoints are different. Using the probability representation of the marginal expectations and correlators, we obtain
\begin{equation}\label{sprobk}
1-\vec{\mathcal S}(s_1)\cdot\vec P=2(1+s_1)p(1,0|1,2)+2(1-s_1)p(0,1|1,2).
\end{equation}
For $s_1\in(-1,1)$, both coefficients on the right-hand side are strictly positive. Consequently, saturation of the Bell functional is equivalent to $p(1,0|1,2)=p(0,1|1,2)=0$ or, equivalently, $C_{12}=1$. Hence,
\begin{equation}
\arg \max_{\vec P\in\mathcal Q} \vec{\mathcal S}(s_1)\cdot\vec P=\qty{\vec P\in\mathcal Q:C_{12}=1} \quad \forall s_1\in(-1,1).
\end{equation}
At the endpoints of the dual face, saturation requires only one of the two probabilities in Eq.~\eqref{sprobk} to vanish. Specifically, 
\begin{equation}
s_1=1:\quad p(1,0|1,2)=0, \qquad s_1=-1:\quad p(0,1|1,2)=0.
\end{equation}
Thus, the sets of maximising behaviours associated with the endpoints strictly contain those associated with the relative interior.

Therefore, whilst the maximal Bell value of an interior functional certifies perfect correlation between Alice's and Bob's outcomes in the key-generation setting, it does not certify their uniformity or independence from Eve's side information. The endpoint functionals do not, in general, certify even perfect correlation. Neither class of functionals can therefore certify a perfect secret key from its maximal Bell value alone.

%%%%%%%%%%%%%%%%%%%%%%%%%%%%%%%%%%%%%%%%%%%%%%%%%%%%%%%%%%%%%%%%%%%%%%%%%%%%%%%%%%%%%%%%%%%%%%%%%%%%%%%%%%%%%%%%%%%%%%%%%%%%%%%%%%%%%%%%%%%%%%%%%%%%%%%%%%%%%%%%%%%%%%%%%%%%%%%%%%%%%%%%%%%%%%%%%%%%%%%%%%%%%%%%%%%%%%%%%%

\section{Dual faces of extremal K quantum behaviours: Proof of theorem~\ref{thm_extkdual}} \label{ap_subsec_bellfk}

\begin{proof}
We apply the general framework developed in the preceding subsection~\ref{ap_ss_gfcdf} to characterise the dual faces associated with the nonlocal members of $\mathcal E_{\mathrm K}^{\mathcal Q}$. The proof proceeds in three parts.
\paragraph*{(I) Construction of the candidate Bell functionals.--}  Recall that the nonlocal extremal K behaviours admit a quantum realisation comprising the maximally entangled state $\ket{\phi^+}$ and planar local observables (refer to Corollary~\ref{cor_stmaxobs}). Following Eq.~\eqref{finconqumrk}, the target observables can be written as
\begin{equation}\label{obsfork}
A_1^\star=\sigma_x, \quad A_2^\star=M(\delta_1-\delta_3),\quad B_1^\star=M(\delta_1),\quad  B_2^\star=\sigma_x.
\end{equation}
Substituting $\delta_2=0$ into the normalisation condition of Eq.~\eqref{corcondsf} and the general measurement-angle stationarity conditions given by Eq.~\eqref{anocond} yield
\begin{equation}\label{anocondk}
s_5\sin\delta_1=s_7\sin\delta_3=s_8\sin(\delta_3-\delta_1)=0 \implies s_5=s_6=s_7=0; \quad s_6=1,
\end{equation}
as throughout the nonlocal extremal K parameter domain, the three sine factors in Eq.~\eqref{anocondk} are nonzero. Similarly, substituting the target observables in Eq.~\eqref{obsfork} into the general marginal eigenvalue conditions in Eq.~\eqref{siastar2} gives
\begin{equation}\label{siastar2k}
s_1+s_2\cos(\delta_1-\delta_3)+s_3\cos\delta_1+s_4=0, \quad s_2\sin(\delta_1-\delta_3) +s_3\sin\delta_1=0.
\end{equation}
Solving these equations, we obtain
\begin{equation}\label{finalobsk}
s_3= s_2\frac{\sin(\delta_3-\delta_1)}{\sin\delta_1},\quad s_4=-s_1-s_2\frac{\sin\delta_3}{\sin\delta_1}.
\end{equation}
Thus, as in the MR case, the necessary eigenvalue and stationarity conditions restrict the eight Bell coefficients to a two-dimensional affine space parametrised by $\vec s=(s_1,s_2)^T$. The corresponding Bell operator is
\begin{equation}\label{bellopk}
\widehat{\mathcal S}(\vec s) =A_1B_2+s_1(A_1-B_2)+s_2\qty[A_2+\frac{\sin(\delta_3-\delta_1)}{\sin\delta_1}B_1-\frac{\sin\delta_3}{\sin\delta_1}B_2].
\end{equation}
By construction, every member of this affine family attains unity at the target behaviour. We next determine the admissible region of $\vec s$ by imposing the LD constraints.

\paragraph*{(II) Deterministic constraints and geometrical characterisation.--} Evaluating Eq.~\eqref{bellopk} on the LD behaviours $\vec L_\lambda$, gives
\begin{equation}\label{bellopkld}
\mathcal S_\lambda(\vec s)=il+(i-l)s_1+s_2\qty[j+k\frac{\sin(\delta_3-\delta_1)}{\sin\delta_1}-l\frac{\sin\delta_3}{\sin\delta_1}].
\end{equation}
In accordance with the notation introduced for the MR family, this expression can be written as
\begin{equation}\label{bellopkld1}
\mathcal S_\lambda(\vec s) =1-c_\lambda+\vec n_\lambda\cdot\vec s,\qquad \vec n_\lambda= \begin{pmatrix}
i-l \\
j+k\dfrac{\sin(\delta_3-\delta_1)}{\sin\delta_1}-l\dfrac{\sin\delta_3}{\sin\delta_1}
\end{pmatrix}, \quad c_\lambda=1-il.
\end{equation}
Under simultaneous reversal of all four deterministic outcomes, we have $\vec n_{-\lambda}=-\vec n_\lambda$ and $c_{-\lambda}=c_\lambda$. Consequently, the local-bound constraints reduce to
\begin{equation}\label{detconsk}
\abs{\vec n_\lambda\cdot\vec s} \leq c_\lambda, \quad \forall\lambda.
\end{equation}
Unlike the MR case, where $c_\lambda>0$ for every deterministic assignment, here $c_\lambda=0$ whenever $i=l$. For these assignments, Eq.~\eqref{detconsk} requires
\begin{equation}\label{detconsk1}
s_2\qty[j+k\frac{\sin(\delta_3-\delta_1)}{\sin\delta_1}-l\frac{\sin\delta_3}{\sin\delta_1}]=0.
\end{equation}
Keeping $(i,k,l)$ fixed and independently choosing $j=1$ and $j=-1$, subtraction of the corresponding equations gives $s_2=0$. The remaining local-bound constraints therefore reduce to $|s_1(i-l)|\leq1-il$. For $i=l$, this condition is trivially satisfied, whereas for $i=-l$, it gives $|s_1|\leq1$. Consequently, the candidate region is the one-dimensional line segment
\begin{equation}\label{candregk}
\mathcal{P}_K=\qty{(s_1,0)^T: s_1\in[-1,1]}.
\end{equation}
Identifying the dual face with its coordinate representation in the affine space defined by Eq.~\eqref{bellopk}, we have established 
\begin{equation}\label{candregk1}
\mathcal D(\vec P^\star)\subseteq \mathcal P_{\mathrm K}.
\end{equation}
Importantly, the candidate region is independent of the angular parameters characterising the target K behaviour.

\paragraph*{(III) Global quantum optimality and certification properties.--} To establish the reverse inclusion in Eq.~\eqref{candregk1}, we derive an analytical SOS certificate for every member of the candidate line segment. Setting $s_2=0$ in Eq.~\eqref{bellopk} gives
\begin{equation}\label{bellopkfi}
\widehat{\mathcal S}(s_1) =A_1B_2+s_1(A_1-B_2).
\end{equation}
Using the algebraic relations $A_i^2=B_j^2=\openone$ and $[A_i,B_j]=0$, we obtain
\begin{equation}\label{bellopkfisos}
\openone-\widehat{\mathcal S}(s_1)=\frac{1+s_1}{8}\qty[(\openone-A_1)(\openone+B_2)]^2+\frac{1-s_1}{8} \qty[(\openone+A_1)(\openone-B_2)]^2.
\end{equation}
Since both coefficients are non-negative for $s_1\in[-1,1]$, Eq.~\eqref{bellopkfisos} constitutes a dimension-independent SOS certificate of the quantum upper bound of unity. Furthermore, every target K behaviour attains this bound, since $\langle A_1\rangle=\langle B_2\rangle=0$ and $C_{12}=1$. Consequently,
\begin{equation}\label{betacertk}
\beta_{\mathcal Q}^{\mathrm{opt}}\qty(\vec{\mathcal S}(s_1))=1, \quad \forall s_1\in[-1,1].
\end{equation}
This establishes the reverse inclusion and hence
\begin{equation}\label{revinck}
\mathcal D(\vec P^\star)=\mathcal P_{\mathrm K}.
\end{equation}
We finally examine the certification properties of these supporting Bell functionals. Every member of the dual face admits a LD maximiser, since any deterministic assignment satisfying $i=l$ yields
\begin{equation}\label{bellldijkl}
\mathcal S_\lambda(s_1) =il+s_1(i-l)=1 \implies \beta_{\mathcal L}^{\mathrm{opt}}
\qty(\vec{\mathcal S}(s_1))=\beta_{\mathcal Q}^{\mathrm{opt}}\qty(\vec{\mathcal S}(s_1))=1.
\end{equation}
Hence, no member of the associated dual face uniquely identifies a nonlocal extremal K behaviour. This establishes that every nonlocal extremal K behaviour is non-exposed and completes the proof. 

\end{proof}

\subsubsection*{\textbf{Characterisation of the maximising behaviours}}

Although no member of the K dual face exposes the target behaviour, the sets of maximising behaviours associated with its relative interior and endpoints are different. Using the probability representation of the marginal expectations and correlators, we obtain
\begin{equation}\label{sprobk}
1-\vec{\mathcal S}(s_1)\cdot\vec P=2(1+s_1)p(1,0|1,2)+2(1-s_1)p(0,1|1,2).
\end{equation}
For $s_1\in(-1,1)$, both coefficients on the right-hand side are strictly positive. Consequently, saturation of the Bell functional is equivalent to $p(1,0|1,2)=p(0,1|1,2)=0$ or, equivalently, $C_{12}=1$. Hence,
\begin{equation}
\arg \max_{\vec P\in\mathcal Q} \vec{\mathcal S}(s_1)\cdot\vec P=\qty{\vec P\in\mathcal Q:C_{12}=1} \quad \forall s_1\in(-1,1).
\end{equation}
At the endpoints of the dual face, saturation requires only one of the two probabilities in Eq.~\eqref{sprobk} to vanish. Specifically, 
\begin{equation}
s_1=1:\quad p(1,0|1,2)=0, \qquad s_1=-1:\quad p(0,1|1,2)=0.
\end{equation}
Thus, the sets of maximising behaviours associated with the endpoints strictly contain those associated with the relative interior.

Therefore, whilst the maximal Bell value of an interior functional certifies perfect correlation between Alice's and Bob's outcomes in the key-generation setting, it does not certify their uniformity or independence from Eve's side information. The endpoint functionals do not, in general, certify even perfect correlation. Neither class of functionals can therefore certify a perfect secret key from its maximal Bell value alone.

\end{document}